\documentclass[aps,reprint,superscriptaddress,nofootinbib,amsmath,amssymb,prd]{revtex4-2}

\usepackage{graphicx}    
\usepackage[caption=false]{subfig}
\usepackage{booktabs}
\usepackage[hidelinks,colorlinks=true,linktoc=page,citecolor=blue,filecolor=blue,urlcolor=blue,linkcolor=blue]{hyperref} 
\usepackage{multirow}
\usepackage[normalem]{ulem}
\usepackage{xcolor}
\usepackage{adjustbox}
\usepackage{physics}
\usepackage{url}
\usepackage{orcidlink}
\usepackage{makecell}
\usepackage{array} 
\usepackage[nameinlink,noabbrev]{cleveref}

\crefname{equation}{Eq.}{Eqs.}
\crefname{section}{\S}{\S}
\crefname{figure}{Figure}{Figures}
\crefname{table}{Table}{Tables}
\crefname{appendix}{Appendix}{Appendices}
\Crefname{figure}{Figure}{Figures}
\Crefname{section}{Section}{Sections}
\Crefname{table}{Table}{Tables}

\newcommand{\fnl}[0]{f_{\rm NL}^{\rm loc}}

\newcommand{\Ups}{\Upsilon}

\usepackage{xspace}

\newcommand{\bgslogmstar}{\texttt{BGS\_\allowbreak ANY\_\allowbreak LOGMSTAR-\allowbreak 10.5}\xspace}
\newcommand{\bgsbright}{\texttt{BGS\_\allowbreak BRIGHT-\allowbreak 20.2}\xspace}
\newcommand{\bgsbrightbao}{\texttt{BGS\_\allowbreak BRIGHT-\allowbreak 21.35}\xspace}

\begin{document} 
\title{Employing realistic baryonic feedback and adding cross-boundary pairs for primordial non-Gaussianity measurements using kinematic Sunyaev-Zel'dovich tomography with DESI DR2 and ACT DR6}


\author{Xinyi~Chen\orcidlink{0000-0003-3456-0957}}
\email{xinyi.mm.chen@gmail.com}
\affiliation{Center for Cosmology and AstroParticle Physics, The Ohio State University, 191 West Woodruff Avenue, Columbus, OH 43210, USA}
\affiliation{Department of Physics, The Ohio State University, 191 West Woodruff Avenue, Columbus, OH 43210, USA}
\affiliation{Department of Astronomy, The Ohio State University, 4055 McPherson Laboratory, 140 W 18th Avenue, Columbus, OH 43210, USA}

\author{Edmond~Chaussidon\orcidlink{0000-0001-8996-4874}}
\affiliation{Lawrence Berkeley National Laboratory, 1 Cyclotron Road, Berkeley, CA 94720, USA}

\author{Selim C.~Hotinli\orcidlink{0000-0003-0061-8188}}
\affiliation{Perimeter Institute for Theoretical Physics, 31 Caroline St. North, Waterloo, ON N2L 2Y5, Canada}

\author{Hanyu~Zhang\orcidlink{0000-0001-6847-5254}}
\affiliation{Department of Physics and Astronomy, University of Waterloo, 200 University Ave W, Waterloo, ON N2L 3G1, Canada}
\affiliation{Waterloo Centre for Astrophysics, University of Waterloo, 200 University Ave W, Waterloo, ON N2L 3G1, Canada}

\author{Simone~Ferraro\orcidlink{0000-0003-4992-7854}}
\affiliation{Lawrence Berkeley National Laboratory, 1 Cyclotron Road, Berkeley, CA 94720, USA}
\affiliation{University of California, Berkeley, 110 Sproul Hall \#5800 Berkeley, CA 94720, USA}

\author{Ashley J.~Ross\orcidlink{0000-0002-7522-9083}}
\affiliation{Center for Cosmology and AstroParticle Physics, The Ohio State University, 191 West Woodruff Avenue, Columbus, OH 43210, USA}
\affiliation{Department of Astronomy, The Ohio State University, 4055 McPherson Laboratory, 140 W 18th Avenue, Columbus, OH 43210, USA}
\affiliation{The Ohio State University, Columbus, 43210 OH, USA}

\author{Michael~Rashkovetskyi\orcidlink{0000-0001-7144-2349}}
\affiliation{Center for Cosmology and AstroParticle Physics, The Ohio State University, 191 West Woodruff Avenue, Columbus, OH 43210, USA}
\affiliation{Department of Physics, The Ohio State University, 191 West Woodruff Avenue, Columbus, OH 43210, USA}
\affiliation{The Ohio State University, Columbus, 43210 OH, USA}

\author{Jessica Nicole~Aguilar}
\affiliation{Lawrence Berkeley National Laboratory, 1 Cyclotron Road, Berkeley, CA 94720, USA}

\author{Steven~Ahlen\orcidlink{0000-0001-6098-7247}}
\affiliation{Department of Physics, Boston University, 590 Commonwealth Avenue, Boston, MA 02215 USA}

\author{Uendert~Andrade\orcidlink{0000-0002-4118-8236}}
\affiliation{Leinweber Center for Theoretical Physics, University of Michigan, 450 Church Street, Ann Arbor, Michigan 48109-1040, USA}
\affiliation{University of Michigan, 500 S. State Street, Ann Arbor, MI 48109, USA}

\author{Alejandro~Aviles\orcidlink{0000-0001-5998-3986}}
\affiliation{Instituto Avanzado de Cosmolog\'{\i}a A.~C., San Marcos 11 - Atenas 202. Magdalena Contreras. Ciudad de M\'{e}xico C.~P.~10720, M\'{e}xico}
\affiliation{Instituto de Ciencias F\'{\i}sicas, Universidad Nacional Aut\'onoma de M\'exico, Av. Universidad s/n, Cuernavaca, Morelos, C.~P.~62210, M\'exico}

\author{Florian~Beutler\orcidlink{0000-0003-0467-5438}}
\affiliation{Institute for Astronomy, University of Edinburgh, Royal Observatory, Blackford Hill, Edinburgh EH9 3HJ, UK}

\author{Davide~Bianchi\orcidlink{0000-0001-9712-0006}}
\affiliation{Dipartimento di Fisica ``Aldo Pontremoli'', Universit\`a degli Studi di Milano, Via Celoria 16, I-20133 Milano, Italy}
\affiliation{INAF-Osservatorio Astronomico di Brera, Via Brera 28, 20122 Milano, Italy}

\author{David~Brooks}
\affiliation{Department of Physics \& Astronomy, University College London, Gower Street, London, WC1E 6BT, UK}

\author{Aurelio~Carnero Rosell\orcidlink{0000-0003-3044-5150}}
\affiliation{Departamento de Astrof\'{\i}sica, Universidad de La Laguna (ULL), E-38206, La Laguna, Tenerife, Spain}
\affiliation{Instituto de Astrof\'{\i}sica de Canarias, C/ V\'{\i}a L\'{a}ctea, s/n, E-38205 La Laguna, Tenerife, Spain}

\author{Todd~Claybaugh}
\affiliation{Lawrence Berkeley National Laboratory, 1 Cyclotron Road, Berkeley, CA 94720, USA}

\author{Andrei~Cuceu\orcidlink{0000-0002-2169-0595}}
\affiliation{Lawrence Berkeley National Laboratory, 1 Cyclotron Road, Berkeley, CA 94720, USA}

\author{Axel~de la Macorra\orcidlink{0000-0002-1769-1640}}
\affiliation{Instituto de F\'{\i}sica, Universidad Nacional Aut\'{o}noma de M\'{e}xico,  Circuito de la Investigaci\'{o}n Cient\'{\i}fica, Ciudad Universitaria, Cd. de M\'{e}xico  C.~P.~04510,  M\'{e}xico}

\author{Peter~Doel}
\affiliation{Department of Physics \& Astronomy, University College London, Gower Street, London, WC1E 6BT, UK}

\author{Andreu~Font-Ribera\orcidlink{0000-0002-3033-7312}}
\affiliation{Instituci\'{o} Catalana de Recerca i Estudis Avan\c{c}ats, Passeig de Llu\'{\i}s Companys, 23, 08010 Barcelona, Spain}
\affiliation{Institut de F\'{i}sica d’Altes Energies (IFAE), The Barcelona Institute of Science and Technology, Edifici Cn, Campus UAB, 08193 Bellaterra (Barcelona), Spain}

\author{Jaime E.~Forero-Romero\orcidlink{0000-0002-2890-3725}}
\affiliation{Departamento de F\'isica, Universidad de los Andes, Cra. 1 No. 18A-10, Edificio Ip, CP 111711, Bogot\'a, Colombia}
\affiliation{Observatorio Astron\'omico, Universidad de los Andes, Cra. 1 No. 18A-10, Edificio H, CP 111711 Bogot\'a, Colombia}

\author{Enrique~Gaztañaga\orcidlink{0000-0001-9632-0815}}
\affiliation{Institut d'Estudis Espacials de Catalunya (IEEC), c/ Esteve Terradas 1, Edifici RDIT, Campus PMT-UPC, 08860 Castelldefels, Spain}
\affiliation{Institute of Cosmology and Gravitation, University of Portsmouth, Dennis Sciama Building, Portsmouth, PO1 3FX, UK}
\affiliation{Institute of Space Sciences, ICE-CSIC, Campus UAB, Carrer de Can Magrans s/n, 08913 Bellaterra, Barcelona, Spain}

\author{Satya~Gontcho A Gontcho\orcidlink{0000-0003-3142-233X}}
\affiliation{University of Virginia, Department of Astronomy, Charlottesville, VA 22904, USA}

\author{Gaston~Gutierrez}
\affiliation{Fermi National Accelerator Laboratory, PO Box 500, Batavia, IL 60510, USA}

\author{Boryana~Hadzhiyska\orcidlink{0000-0002-2312-3121}}
\affiliation{Institute of Astronomy, University of Cambridge, Madingley Road, Cambridge CB3 0HA, UK}
\affiliation{University of California, Berkeley, 110 Sproul Hall \#5800 Berkeley, CA 94720, USA}

\author{Hiram K.~Herrera-Alcantar\orcidlink{0000-0002-9136-9609}}
\affiliation{Institut d'Astrophysique de Paris. 98 bis boulevard Arago. 75014 Paris, France}
\affiliation{Center for Cosmology and AstroParticle Physics, The Ohio State University, 191 West Woodruff Avenue, Columbus, OH 43210, USA}
\affiliation{Department of Astronomy, The Ohio State University, 4055 McPherson Laboratory, 140 W 18th Avenue, Columbus, OH 43210, USA}
\affiliation{IRFU, CEA, Universit\'{e} Paris-Saclay, F-91191 Gif-sur-Yvette, France}
\affiliation{The Ohio State University, Columbus, 43210 OH, USA}

\author{Klaus~Honscheid\orcidlink{0000-0002-6550-2023}}
\affiliation{Center for Cosmology and AstroParticle Physics, The Ohio State University, 191 West Woodruff Avenue, Columbus, OH 43210, USA}
\affiliation{Department of Physics, The Ohio State University, 191 West Woodruff Avenue, Columbus, OH 43210, USA}
\affiliation{The Ohio State University, Columbus, 43210 OH, USA}

\author{Mustapha~Ishak\orcidlink{0000-0002-6024-466X}}
\affiliation{Department of Physics, The University of Texas at Dallas, 800 W. Campbell Rd., Richardson, TX 75080, USA}

\author{Stephanie~Juneau\orcidlink{0000-0002-0000-2394}}
\affiliation{NSF NOIRLab, 950 N. Cherry Ave., Tucson, AZ 85719, USA}

\author{Tanveer~Karim\orcidlink{0000-0002-5652-8870}}
\affiliation{Department of Astronomy \& Astrophysics, University of Toronto, Toronto, ON M5S 3H4, Canada}

\author{Robert~Kehoe}
\affiliation{Department of Physics, Southern Methodist University, 3215 Daniel Avenue, Dallas, TX 75275, USA}

\author{David~Kirkby\orcidlink{0000-0002-8828-5463}}
\affiliation{Department of Physics and Astronomy, University of California, Irvine, 92697, USA}

\author{Anthony~Kremin\orcidlink{0000-0001-6356-7424}}
\affiliation{Lawrence Berkeley National Laboratory, 1 Cyclotron Road, Berkeley, CA 94720, USA}

\author{Claire~Lamman\orcidlink{0000-0002-6731-9329}}
\affiliation{The Ohio State University, Columbus, 43210 OH, USA}

\author{Martin~Landriau\orcidlink{0000-0003-1838-8528}}
\affiliation{Lawrence Berkeley National Laboratory, 1 Cyclotron Road, Berkeley, CA 94720, USA}

\author{Laurent~Le Guillou\orcidlink{0000-0001-7178-8868}}
\affiliation{Sorbonne Universit\'{e}, CNRS/IN2P3, Laboratoire de Physique Nucl\'{e}aire et de Hautes Energies (LPNHE), FR-75005 Paris, France}

\author{Michael~Levi\orcidlink{0000-0003-1887-1018}}
\affiliation{Lawrence Berkeley National Laboratory, 1 Cyclotron Road, Berkeley, CA 94720, USA}

\author{Marc~Manera\orcidlink{0000-0003-4962-8934}}
\affiliation{Departament de F\'{i}sica, Serra H\'{u}nter, Universitat Aut\`{o}noma de Barcelona, 08193 Bellaterra (Barcelona), Spain}
\affiliation{Institut de F\'{i}sica d’Altes Energies (IFAE), The Barcelona Institute of Science and Technology, Edifici Cn, Campus UAB, 08193 Bellaterra (Barcelona), Spain}

\author{Aaron~Meisner\orcidlink{0000-0002-1125-7384}}
\affiliation{NSF NOIRLab, 950 N. Cherry Ave., Tucson, AZ 85719, USA}

\author{Ramon~Miquel\orcidlink{0000-0002-6610-4836}}
\affiliation{Instituci\'{o} Catalana de Recerca i Estudis Avan\c{c}ats, Passeig de Llu\'{\i}s Companys, 23, 08010 Barcelona, Spain}
\affiliation{Institut de F\'{i}sica d’Altes Energies (IFAE), The Barcelona Institute of Science and Technology, Edifici Cn, Campus UAB, 08193 Bellaterra (Barcelona), Spain}

\author{Seshadri~Nadathur\orcidlink{0000-0001-9070-3102}}
\affiliation{Institute of Cosmology and Gravitation, University of Portsmouth, Dennis Sciama Building, Portsmouth, PO1 3FX, UK}

\author{Enrique~Paillas\orcidlink{0000-0002-4637-2868}}
\affiliation{Instituto de Estudios Astrof\'isicos, Facultad de Ingenier\'ia y Ciencias, Universidad Diego Portales, Av. Ej\'ercito Libertador 441, Santiago, Chile}

\author{Nathalie~Palanque-Delabrouille\orcidlink{0000-0003-3188-784X}}
\affiliation{IRFU, CEA, Universit\'{e} Paris-Saclay, F-91191 Gif-sur-Yvette, France}
\affiliation{Lawrence Berkeley National Laboratory, 1 Cyclotron Road, Berkeley, CA 94720, USA}

\author{Will~Percival\orcidlink{0000-0002-0644-5727}}
\affiliation{Department of Physics and Astronomy, University of Waterloo, 200 University Ave W, Waterloo, ON N2L 3G1, Canada}
\affiliation{Perimeter Institute for Theoretical Physics, 31 Caroline St. North, Waterloo, ON N2L 2Y5, Canada}
\affiliation{Waterloo Centre for Astrophysics, University of Waterloo, 200 University Ave W, Waterloo, ON N2L 3G1, Canada}

\author{Francisco~Prada\orcidlink{0000-0001-7145-8674}}
\affiliation{Instituto de Astrof\'{i}sica de Andaluc\'{i}a (CSIC), Glorieta de la Astronom\'{i}a, s/n, E-18008 Granada, Spain}

\author{Ignasi~Pérez-Ràfols\orcidlink{0000-0001-6979-0125}}
\affiliation{Departament de F\'isica, EEBE, Universitat Polit\`ecnica de Catalunya, c/Eduard Maristany 10, 08930 Barcelona, Spain}

\author{Corentin~Ravoux\orcidlink{0000-0002-3500-6635}}
\affiliation{Universit\'{e} Clermont-Auvergne, CNRS, LPCA, 63000 Clermont-Ferrand, France}

\author{Graziano~Rossi}
\affiliation{Department of Physics and Astronomy, Sejong University, 209 Neungdong-ro, Gwangjin-gu, Seoul 05006, Republic of Korea}

\author{Rossana~Ruggeri\orcidlink{0000-0002-0394-0896}}
\affiliation{Queensland University of Technology,  School of Chemistry \& Physics, George St, Brisbane 4001, Australia}

\author{Lado~Samushia\orcidlink{0000-0002-1609-5687}}
\affiliation{Abastumani Astrophysical Observatory, Tbilisi, GE-0179, Georgia}
\affiliation{Department of Physics, Kansas State University, 116 Cardwell Hall, Manhattan, KS 66506, USA}

\author{Eusebio~Sanchez\orcidlink{0000-0002-9646-8198}}
\affiliation{CIEMAT, Avenida Complutense 40, E-28040 Madrid, Spain}

\author{Christoph~Saulder\orcidlink{0000-0002-0408-5633}}
\affiliation{Max Planck Institute for Extraterrestrial Physics, Gie\ss enbachstra\ss e 1, 85748 Garching, Germany}

\author{David~Schlegel}
\affiliation{Lawrence Berkeley National Laboratory, 1 Cyclotron Road, Berkeley, CA 94720, USA}

\author{Małgorzata~Siudek\orcidlink{0000-0002-2949-2155}}
\affiliation{Institute of Space Sciences, ICE-CSIC, Campus UAB, Carrer de Can Magrans s/n, 08913 Bellaterra, Barcelona, Spain}
\affiliation{Instituto de Astrof\'{\i}sica de Canarias, C/ V\'{\i}a L\'{a}ctea, s/n, E-38205 La Laguna, Tenerife, Spain}

\author{Gregory~Tarlé\orcidlink{0000-0003-1704-0781}}
\affiliation{University of Michigan, 500 S. State Street, Ann Arbor, MI 48109, USA}

\author{Benjamin Alan~Weaver}
\affiliation{NSF NOIRLab, 950 N. Cherry Ave., Tucson, AZ 85719, USA}

\collaboration{DESI Collaboration}

\begin{abstract}
Recent measurements of local primordial non-Gaussianity (PNG), $\fnl$, using the galaxy-velocity power spectrum, $P_{gv}$, via kinematic Sunyaev-Zel'dovich (kSZ) tomography have shown degraded results compared to forecasts. The major hindrance is the low velocity reconstruction bias, $b_v$, which is most likely due to
strong baryonic feedback compared with standard assumptions. In this work, we attempt to improve the kSZ $\fnl$ analysis in two ways. First, we optimize the $\fnl$ measurement by employing realistic feedback modeling from fitting the kSZ stacking estimator, rather than using a fiducial gas profile coming from a weaker-feedback model, together with fitting halo occupation distributions (HOD) to the real galaxy clustering, to obtain a realistic filter for the $\fnl$ measurement.  
Second, we include cross-boundary pairs, formed by galaxies from outside the cosmic microwave background (CMB) footprint cross-correlated with reconstructed velocities inside the CMB footprint, to add more $\fnl$ information, which has not been done in past measurements. 
In this analysis, we use DESI DR2 Luminous Red Galaxy (LRG) and Bright Galaxy Survey (BGS) samples and temperature maps from ACT DR6. We find consistent results between $b_v$ and the stacking estimator measurements for both LRG and BGS. We find lower $b_v$ for BGS than LRG relative to a Battaglia gas profile. We find no improvement in $\fnl$ precision using a realistic fiducial gas profile over the previously used weaker profile, due to statistical fluctuations under a non-Gaussian posterior and a large $\sigma(\fnl)$. We show theoretically that a small improvement is expected.  A more optimal measurement therefore does not yield material improvement in $\fnl$ precision, although this also shows that the $\fnl$ measurement is relatively robust against astrophysics mis-specification. Our analysis of the impact of including cross-boundary pairs shows that it increases $\fnl$ measurement precision by a modest 8\% in LRG and 6\% in BGS in this realization. 
The mild improvements shown in this work would not relieve the degradation due to strong feedback that kSZ tomography faces, so measurements with the current generation of surveys remain challenging, although future CMB and LSS surveys can yield more promising $\fnl$ results.

\end{abstract}

\maketitle

\tableofcontents

\section{Introduction}
The kinematic Sunyaev-Zel'dovich (kSZ) effect measured from cosmic microwave background (CMB) experiments has emerged as a promising avenue to study both cosmology and astrophysics. The kSZ effect induced temperature fluctuation in a single-object simplification can be approximated as a product of velocity and optical depth in the radial direction
\begin{equation}
    \frac{\Delta{T_{\rm kSZ}(\mathbf{\hat{n}})}}{T_{\rm CMB}} = -\tau \frac{\mathbf{v}_e\cdot \mathbf{\hat{n}}}{c},
\end{equation}
where $\Delta{T_{\rm kSZ}}$ is the kSZ temperature fluctuation, $T_{\rm CMB}$ is the average background CMB temperature, $\tau$ is the Thomson-scattering optical depth and $\mathbf{v}_e$ is the free electron velocity. This product represents the degeneracy between the optical depth and velocity, which is known as the optical depth degeneracy. Intuitively, if one has knowledge about one quantity, one can infer the other quantity, using the kSZ measurement. Current CMB experiments have detected kSZ at high significance \cite[e.g.][]{Qu26,Hadzhiyska26}; near-future experiments, such as Simons Observatory \cite[SO][]{SO}, will offer even better measurements of CMB secondary anisotropies, hence more opportunities for both cosmology and baryonic feedback studies.

KSZ tomography \cite{Smith2018} is the practice of cross-correlating the CMB temperature with a galaxy survey to reconstruct the velocity from kSZ, then cross-correlating the reconstructed velocity with the galaxy survey. The cross-correlation statistic is thus a bispectrum in the form of two powers of the galaxy field and one power of the CMB, $\langle Tgg\rangle$. This kSZ tomography statistic is proportional to the galaxy-velocity power spectrum on large scales, $P_{gv}(k_L)$, and the galaxy-electron power spectrum on small scales, $P_{ge}(k_S)$, with an overall amplitude factor that keeps the product of the two power spectra invariant, due to the aforementioned optical depth degeneracy \cite{Smith2018}. In this paper, we use $P_{gv}(k_L)$ to constrain local primordial non-Gaussianity (PNG), parameterized through $\fnl$, focusing on studying the effect of baryonic feedback, encompassed in $P_{ge}(k_S)$, on these measurements.

The velocity component of $P_{gv}(k_L)$ sources from kSZ reconstructed velocity, which comes with a bias parameter due to uncertainty in $P_{ge}(k_S)$: 
\begin{equation}
\langle\hat{v}_r\rangle=b_v v_{r}^{\rm true}, 
\end{equation}
where $b_v$ is given by
\begin{equation}
    b_v(\chi)=\frac{\int d^2\ell\, b_{\ell}\,F_{\ell}\, P_{ge}^{\rm true}(\ell/\chi)}{\int d^2 \ell\, b_{\ell}\,F_{\ell}\,P_{ge}^{\rm fid}(\ell/\chi)}.
\end{equation}
In the above, $F_{\ell}$ is an optimal filter applied to CMB map and galaxy field in velocity reconstruction and is dependent on $P_{ge}^{\rm fid}$. In practice, it is evaluated at the effective comoving distance $\chi_{\rm eff}$,
\begin{equation}\label{eq:Fl}
    F_{\ell}=\frac{P_{ge}^{\rm fid}(\ell/\chi_{\rm eff})}{P_{gg}^{\rm fid}(\ell/\chi_{\rm eff})}\frac{b_{\ell}}{C_{\ell}^{\rm tot}},
\end{equation}
where $b_{\ell}$ is the CMB beam. $b_v$ is constant with $k$ in the squeezed limit, i.e. sufficiently large scales \cite{Giri2022}. For $\fnl$ analysis, this is a good approximation. In redshift, or comoving distance $\chi$, $b_v$ in principle is not constant and instead evolves with redshift. In this study, we approximate it as redshift independent and we analyze samples at effective redshift. As an overall amplitude factor, the velocity reconstruction bias directly affects the signal-to-noise ratio (SNR) of the $\fnl$ measurement. 

The kSZ tomography approach to constrain $\fnl$ has been applied to data recently and most studies have found a low $b_v$. Ref.~\cite{Krywonos2024} cross-correlates {\it Planck} PR3 and unWISE blue sample and marginalizes over $b_v$ with a flat prior $0.5<b_v<1.1$ from earlier modeling work \cite{Bloch2024}, although no constraint on $b_v$ is reported. Ref.~\cite{Lague2024} cross-correlates ACT DR5 in combination with {\it Planck} and the Sloan Digital Sky Survey Baryon Oscillation Spectroscopic Survey (SDSS BOSS) DR12 and finds the best-fit $b_v\sim 1$. They use an adjusted Battaglia electron profile \cite{Battaglia16} as the fiducial profile.  Ref.~\cite{Hotinli2025} cross-correlates DESI Legacy Survey luminous red galaxy (LRG) sample with ACT DR5 and finds $b_v=0.45_{-0.05}^{+0.06}$, using the Battaglia AGN profile \cite{Battaglia16}. Ref.~\cite{Lai2025} cross-correlates DESI Legacy Survey LRG sample with ACT DR6 and finds $b_v=0.39\pm0.04$, also using the Battaglia AGN profile. Ref.~\cite{McCarthy2025} cross-correlates ACT DR6 with DESI Legacy Survey and measures the kSZ-reconstructed velocity-continuity equation reconstructed velocity power spectrum, $C_{\ell}^{v^{\rm kSZ}v^{\rm cont}}$, rather than the galaxy-velocity power spectrum used in other studies ($\fnl$ information from $v^{\rm cont}$ vs from galaxy over-density). They find $b_v=0.339\pm0.034$ from the cross-spectrum and $b_v=0.26_{-0.05}^{+0.11}$ from the auto-power spectrum, with a fiducial electron profile from the IllustrisTNG simulations. Ref.~\cite{Hotinli2026spt} cross-correlates the DESI Legacy Survey LRG sample with SPT-3G and finds $b_v = 0.255^{+0.033}_{-0.035}$, also using the Battaglia AGN profile. Our companion paper~\cite{Chaussidon26} cross-correlates DESI DR2 tracers and ACT DR6 and finds $b_v= 0.226\pm 0.022$ for LRG, $b_v=0.254\pm0.053$ for quasars (QSO), and $b_v=0.114\pm 0.026$ for emission line galaxies (ELG), for the 90 GHz channel measurements.  Because the fiducial galaxy-electron power spectrum varies among different studies, these measurements of $b_v$ are not directly comparable (a few of the studies listed above do use the same gas profile assumption, so those can be compared together). 

However, the common theme is that the $P_{ge}^{\rm true}$ is more suppressed than expected, i.e. feedback is stronger than previously assumed (from pre e-ROSITA X-ray observations \cite[e.g.][]{Sun09,Lovisari15,Vikhlinin06,Pratt09} and most hydrodynamical simulation prescriptions that are calibrated to X-ray gas fractions \cite[e.g.][]{Pillepich18}). Low $b_v$ generally agrees with recent measurements of strong feedback using kSZ stacking \cite{Hadzhiyska24,Ried25,Qu26,Hadzhiyska26}, thermal Sunyaev-Zel'dovich (tSZ) effect \cite{Dalal25}, and multi-probes, such as weak lensing combined with kSZ \cite{Bigwood24}, X-ray and kSZ \cite{Schneider21,Kovac25}, among others.

Because the original forecast studies also used the same profile assumption \cite{Munchmeyer2019,Smith2018}, the Battaglia AGN profile, measurements around or below $b_v=0.25$ from most recent measurements with DESI DR2 and ACT DR6 suggest that the SNR is at least 4$\times$ lower than expected. Therefore, strong feedback is a major obstacle for the measurement of $\fnl$ using kSZ tomography.

While using a more realistic fiducial $P_{ge}$, hence obtaining $b_v\sim 1$, does not change the feedback level in reality, it is expected to return a more optimal $\fnl$ measurement, because it affects how different scales are weighted in the optimal filter in \cref{eq:Fl}. This paper presents an approach to obtain realistic fiducial $P_{ge}$ input and analyzes the differences in the $\fnl$ measurements by inputting a realistic $P_{ge}^{\rm fid}$ vs inputting the previously used unrealistic $P_{ge}^{\rm fid}$ from the Battaglia AGN profile. 

We use the real measurement of baryonic feedback, also through kSZ measurement, as our guideline for realistic feedback level. These feedback measurements can be obtained given knowledge of large-scale velocities. The kSZ stacking technique has proven to do so effectively \cite{Schaan21,Hadzhiyska24,Ried25}, with recent measurements cross-correlating ACT DR6 and DESI data achieving significance at $13\sigma$ \cite[with DESI Legacy Survey DR9 and DR10 photometric LRG sample,][]{Hadzhiyska24} and at $10\sigma$ \cite[with DESI DR1 spectroscopic LRG sample,][]{Ried25}. Around the same time, a study cross-correlating ACT DR5 and DESI photometric Bright Galaxy Survey (BGS) sample achieved significance at 7$\sigma$ \cite[][]{Hadzhiyska2025b}. Most recently, measurements cross-correlating ACT DR6 and DESI DR2 data achieved significance at 18$\sigma$ \cite[with DESI DR2 spectroscopic LRG sample,][]{Qu26}, and at 9$\sigma$ and 7$\sigma$ \cite[with DESI DR2 BGS and ELG,][]{Hadzhiyska26}. This technique adds up kSZ signals in galaxies to increase significance and switches signs according to whether the velocity points away from us or towards us to avoid canceling out the signals. The first studies utilize the velocities reconstructed from galaxy fields alone by Wiener filtering \cite{Schaan21}. The recent analyses with DESI obtain galaxy field reconstructed velocities by solving the linearized continuity equation in redshift space (see \cite[][]{Chen24} for a recent review of reconstruction in the context of baryon acoustic oscillations (BAO)). The feedback information, probed as an integral of $P_{ge}(k_S)$, can then be inferred from the kSZ stacking measurements. We derive how the stacking estimator can be expressed as an integral of $P_{ge}(k_S)$ in this work. The main systematic uncertainty in these stacking measurements is in the estimation of the cross-correlation coefficient between reconstructed radial velocity and the true velocity, which affects the amplitude of the measurement at $\sim 10\%$ level \cite{Qu26,Hadzhiyska26}.

For this part of the analysis, we first compare the $b_v$ value obtained in the process of constraining $\fnl$ with the kSZ stacking measurement of feedback. We show how one can assess consistency between these two measurements. We then use the kSZ stacking measurement to inform the fiducial galaxy-electron power spectrum, $P_{ge}^{\rm fid}$. We fit for the halo occupation distribution (HOD) and use realistic contribution of the galaxy part in the fiducial galaxy-electron cross-power. We then fit the generalized NFW (GNFW) model and use a halo model to obtain $P_{ge}(k)$.  We then use the closer-to-reality $P_{ge}^{\rm fid}$ in our pipeline to refit $\fnl$ and compare the result from using the Battaglia AGN profile used in the past. Constraining gas profiles from the stacking measurements to inform $\fnl$ measurements is not circular, precisely because of separation of scales; $P_{ge}(k)$ is measured on small scales and $P_{gv}(k)$ is measured on large scales.

We use DESI DR2 spectroscopic LRG and BGS samples to cross-correlate ACT DR6 to conduct our analysis. We use DESI DR2 stacking estimator measurement for LRG. We study three BGS samples, using the available BGS stacking estimator measurements from DESI DR2, DR1 and DESI Legacy Survey.

In addition to using realistic feedback in the pipeline, we also study the impact of including cross-boundary pairs when computing $P_{gv}(k)$ used to measure $\fnl$. The past studies all use galaxy-velocity pairs in the CMB and galaxy survey overlap region. This, however, does not have to be the case. Galaxies need to lie along the lines of sight of the CMB observation to reconstruct the velocity from kSZ, but the galaxies to be cross-correlated with the reconstructed velocity can be from outside the CMB footprint. These galaxies outside the CMB footprint also contain $\fnl$ information, therefore it is useful to include them.

These are the purposes of this paper, i.e. we attempt to improve the kSZ $\fnl$ measurement through these two approaches and study whether these can help alleviate the challenge of the kSZ $\fnl$ method caused by strong feedback.

We have two companion papers. Ref.~\cite{Chaussidon26} presents $\fnl$ constraints from ACT DR6 cross-correlated with DESI DR2 LRG, ELG and QSO samples (without using a realistic $P_{ge}^{\rm fid}$). Ref.~\cite{Hotinli2026} explores synergies between the spectroscopic and photometric LRG samples, including the impact of photometric-redshift errors and a detailed comparison between the DESI spectroscopic \cite{Chaussidon26} and the DESI Legacy Survey \cite{Hotinli2025} analyses, showing agreement between the two.

The structure of this paper is the following. \cref{sec:theory_methods} details the methods. \cref{sec:derivation} derives how $b_v$ is connected to the kSZ stacking estimator. We also introduce an approach to compare $b_v$ and the stacking estimator measurements. \cref{sec:fit_realistic} describes how we use the stacking estimator measurements to obtain realistic $P_{ge}(k)$. \cref{sec:fnl_pipeline} details our $\fnl$ measurement pipeline. \cref{sec:data} presents the DESI DR2 and ACT DR6 data that we use in this study. \cref{sec:results_fitting_stacking} shows results of HOD fits as well as the stacking estimator fits and $P_{ge}(k)$. \cref{sec:fnl_bv_measurements} shows results of fitting $b_v$ and $\fnl$ with the realistic profile. We discuss several aspects of the results in \cref{sec:discussion} and conclude in \cref{sec:conclusion}. \cref{sec:Mvir_to_M200c} describes how we convert virial mass to $M_{200c}$. \cref{sec:BGS_plots} shows more BGS figures, including HOD fits for BGS, $P_{gv}(k)$ measurements of three BGS samples, and $\fnl$ constraints for two BGS samples.  \cref{appx:hmvec} details the HOD model and the Battaglia profile used in the \texttt{hmvec} pipeline that previous $\fnl$ measurements use. \cref{appx:Pgg_Pgv} tests whether combining $P_{gg}$ and $P_{gv}$ achieves sample variance cancellation. \cref{appx:velocity_slope} shows a derivation of the bias in the stacking estimator and $b_v$ when the bias in the galaxy field reconstructed velocity depends on galaxy samples.
\section{Theory and Methods}\label{sec:theory_methods}
\subsection{Review of kSZ tomography for measuring $\fnl$}\label{sec:review_kSZ_tomography}

The local type primordial non-Gaussianity is one of the easiest inflationary scenarios to measure with galaxy surveys, because the signal can appear in the two-point statistics of a biased tracer. Depending on the galaxy sample, the two-point statistics signal can be stronger than that in higher-point statistics, which PNG measurements usually require. This advantage shows as a scale-dependent linear bias of a biased tracer of the underlying dark matter field \cite{Dalal2008,Slosar2008},
\begin{equation}
    \Delta b(k,z)=\frac{b_{\Phi}\fnl}{\alpha(k,z)},
\end{equation}
where $b_{\Phi}$ is the response of the tracer number density to a long-wavelength primordial potential perturbation $\Phi$, $b_{\Phi}=\partial \ln n_g/\partial \Phi$, where $n_g$ is the tracer number density. It is degenerate with $\fnl$ and can be computed as $b_{\Phi}=2\partial \ln n_{g}/\partial \ln\sigma_8$, through the way local PNG couples small and large scales. Throughout this study, we assume universality relation for all the samples, so $b_{\Phi}=2\delta_c(b_1-1)$, where $\delta_c=1.686$ is the critical linear overdensity for spherical collapse. In the above, $\alpha(k,z)$ is the transfer function from potential to matter
\begin{equation}
\alpha(k,z)=\frac{2}{3}\frac{k^2T(k)D(z)}{\Omega_{\rm m}H_0^2}.    
\end{equation}
Here, the $k^2$-scale dependence gives the boosted signal in the power spectrum. Some other inflationary models give different exponents, e.g. quasi-single-field with mass $0<m<3H/2$, the exponent goes from $-2$ to $-1/2$, but the local type is the maximally infrared-sensitive case.

We model the redshift-space galaxy density field as
\begin{equation}\label{eq:delta_g}
    \delta_g(k,\mu)=\left[b_1+\frac{b_{\Phi}\fnl}{\alpha(k)}+f\mu^2\right]D_{g}(k,\mu,\Sigma_s)\delta_m(k),
\end{equation}
where $D_g$ is Finger-of-God (FoG) in the Lorentzian form, $D_{g}(k,\mu,\Sigma_s)=\left[1+\frac{1}{2}k^2\mu^2\Sigma_s^2\right]^{-1}$, with $\Sigma_s$ the FoG damping parameter, i.e. the velocity dispersion of the galaxy population. In the galaxy auto-power spectrum, the $\fnl$ signal can be modeled as
\begin{equation}\label{eq:pgg}
\begin{aligned}
    P_{gg}(k,\mu)&=\left[b_1+\frac{b_{\Phi}\fnl}{\alpha(k)}+f\mu^2\right]^2 \\
    &\left[1+\frac{1}{2}k^2\mu^2\Sigma_s^2\right]^{-2}P_{\rm lin}(k)
    +s_{n,0},
\end{aligned}
\end{equation}
where the first term includes the extra linear bias from $\fnl$ and the large-scale Kaiser factor with $f$ the linear growth rate.
The $P_{\rm lin}(k)$ term is the linear power spectrum, and $s_{n,0}$ is the shot noise for monopole. In some analyses, the shot noise is removed from the power spectrum measurement and then a residual shot noise term is fitted \cite[e.g.][]{Chaussidon2024a}, but in this study we do not subtract shot noise. This is the model we use to fit galaxy auto-power spectrum when we combine it with cross-power spectrum. We fit the monopole power spectrum. The multipoles are integrals with Legendre polynomials
\begin{equation}
    P_{gg,\ell}(k)=\frac{2\ell+1}{2}\int_{-1}^{1} d\mu P_{gg}(k,\mu)\mathcal{L}_{\ell}(\mu),
\end{equation}
where $\mathcal{L}_{\ell}(\mu)$ are the Legendre polynomials. Note that the subscript $\ell$ here denotes power spectrum multipole index; the same $\ell$ in the CMB quantities, such as $F_{\ell}$ and $b_{\ell},$ is the harmonic-space index.

In kSZ tomography, the same scale-dependent bias idea applies, but only in the galaxy piece of the galaxy-velocity cross-power spectrum, $P_{gv}$, hence, the $\fnl$ signal is smaller than what is in the auto-power spectrum. However, the advantage of using velocity is that the noise on large scales is also smaller.  In linear theory, the radial velocity field and density field are related by
\begin{equation}\label{eq:v}
    v(k,\mu)=\frac{iaHf\mu}{k}D_v(k,\Sigma_v)\delta_{m}(k),
\end{equation}
where we model the damping in redshift space by $D_v(k,\Sigma_v)={\rm sinc} (k\Sigma_v)$ \cite{Koda14,Dam21}. The velocity reconstruction noise, when converted to density power spectrum space, thus has a $k^2$ dependence, i.e. $N_{vv\to\delta\delta}\propto k^2$ (see e.g. Figure 12 of \cite{Chaussidon26} for an illustration). When the velocity reconstruction noise is low, and the $\fnl$ constraint from $P_{gv}$ gets close to that from $P_{gg}$, one might realize sample variance cancellation \cite{Seljak09} when combining $P_{gg}$ and $P_{gv}$ together, which can potentially significantly lower $\sigma(\fnl)$. 

Because the velocity comes from kSZ velocity reconstruction, it comes with the velocity reconstruction bias, $b_v$, i.e. $\langle \hat{v}_r\rangle=b_v v^{\rm true}_{r}$. This is a consequence of the kSZ optical depth degeneracy. The impact of an inaccurate estimate of $b_v$ on the $\fnl$ measurement is a focus of the current paper. 

Then, $P_{gv}(k,\mu)$ follows
\begin{equation}
\begin{aligned}
    P_{gv}(k,\mu)&=\left[b_1+\frac{b_{\Phi}\fnl}{\alpha(k)}+f\mu^2\right] \left[1+\frac{1}{2}k^2\mu^2\Sigma_s^2\right]^{-1}\\
    &\left(\frac{i b_v aHf\mu}{k}\right){\rm sinc}(k\Sigma_v)P_{\rm lin}(k).
\end{aligned}
\end{equation}
The multipoles are then
\begin{equation}
     P_{gv,\ell}(k)=\frac{2\ell+1}{2}\int_{-1}^{1} d\mu P_{gv}(k,\mu)\mathcal{L}_{\ell}(\mu).
\end{equation}
In practice, multipoles are obtained by harmonic-weighted gridding. The dipole $P_{\ell=1}^{gv}$ is our main observable to measure $\fnl$. In fitting, we set $\Sigma_s=0$, because of the degeneracy between $\Sigma_s$ and $\Sigma_v$. In this work, we assume Planck 18 + BAO cosmology \cite{Planck18}. We compute the linear power spectrum using CAMB \cite{CAMB}.

\subsection{Connecting $b_v$ to kSZ stacking estimator}\label{sec:derivation}

\subsubsection{kSZ stacking estimator in Fourier space}
In this section, we derive the Fourier space representation of the stacking estimator, $T_{\rm kSZ}(R)$, which we will use to connect to $b_v$ in the next subsection. At the end of the derivation, we show that we can express $T_{\rm kSZ}(R)$ as a windowed integral of $P_{ge}(k)$ (cf. \cite{Harscouet25} for a derivation in harmonic space and in terms of the velocity weighted galaxy-kSZ cross-power spectrum $C_{\ell}^{\pi T_{\rm kSZ}}$\footnote{One can write $C_{\ell}^{\pi T_{\rm kSZ}}$, which was focused on in \cite{Harscouet25}, as an integral of velocity weighted $P_{ge}$. Assuming Limber approximation and separation of scales, one can find that the expression in \cite{Harscouet25} Eq.~28 matches the derivation presented in this paper.}\footnote{Ref.~\cite{Hotinli2026zne} measures $P_{ge}(k)$ from this cross-spectrum $C_{\ell}^{\pi T_{\rm kSZ}}$ with both ACT DR6 and SPT-3G and finds the two in agreement.}).

In configuration space, the stacked kSZ measurement takes the form of \cite[e.g.][]{Schaan21,Hadzhiyska24,Ried25}
\begin{equation}\label{eq:Tksz}
    \hat{T}_{\rm kSZ}(R) = -\frac{1}{r}\frac{v_{\rm rms}^{\rm rec}}{c}\frac{\sum_i\mathcal{T}_{i}(R)(v_i^{\rm rec}/c)}{\sum_i(v_i^{\rm rec}/c)^2},
\end{equation}
where the integrated temperature fluctuation is weighted by the reconstructed velocity. In the denominator, $r$ is the cross-correlation coefficient between the reconstructed velocity and the true velocity, summing over all objects,
\begin{equation}\label{eq:r}
    r=\frac{\langle v^{\rm true} v^{\rm rec}\rangle}{v_{\rm rms}^{\rm true}v_{\rm rms}^{\rm rec}}.
\end{equation}
The integrated temperature fluctuation contains the compensated-aperture photometry (CAP) filter, in the form of
\begin{equation}
    \mathcal{T}(R)=\int d^2\boldsymbol{\theta}W(\boldsymbol{\theta})\delta T(\boldsymbol{\theta}),
\end{equation}
where the window function is
\begin{equation}
\begin{aligned}
    W(\boldsymbol{\theta})&= 
    \begin{cases}
        1 & |\boldsymbol{\theta}|<R\\
        -1 & R<|\boldsymbol{\theta}|<\sqrt{2}R,\\
        0 & {\rm otherwise}\\
        
    \end{cases}
    \\
    &= 2\times
    \begin{cases}
        1 & |\boldsymbol{\theta}|<R \\
        0 & {\rm otherwise}\\
    \end{cases}
    - \begin{cases}
        1 & |\boldsymbol{\theta}|<\sqrt{2}R\\
        0 & {\rm otherwise}.
    \end{cases}
\end{aligned}
\end{equation}

We first Fourier transform the CAP filter window function
\allowdisplaybreaks
\begin{align}
    \tilde{W}(\mathbf{l})&=\int W(\boldsymbol{\theta})e^{-i\mathbf{l}\cdot\boldsymbol{\theta}}d^2\boldsymbol{\theta} \nonumber\\
    &=2\int_{0}^{R}\theta d\theta\int_{0}^{2\pi}d\phi e^{-i\ell\theta\cos{\phi}} \nonumber \\
    &- \int_{0}^{\sqrt{2}R}\theta d\theta \int_{0}^{2\pi}d\phi e^{-i\ell\theta\cos{\phi}} \nonumber\\
    &=4\pi \int_{0}^R\theta d\theta J_0(\ell\theta) - 2\pi \int_0^{\sqrt{2}R}\theta d\theta J_0(\ell\theta)
\end{align}
recalling that $\int_0^{2\pi} e^{-i\ell\theta \cos{\phi}}d\phi=2\pi J_0(\ell\theta)$, where $J_0$ is the Bessel function. Additionally, recalling that $\frac{d}{dx}[xJ_{1}(x)]=xJ_0(x)$, we can then evaluate the above integral as
\begin{equation}
\begin{aligned}
    \tilde{W}(\mathbf{l})&=\frac{4\pi}{\ell}\theta J_1(\ell\theta)|_{0}^{R} - \frac{2\pi}{\ell}\theta J_1(\ell\theta)|_0^{\sqrt{2}R}\\
    &=\frac{4\pi R}{\ell}J_1(\ell R) - \frac{2\sqrt{2}\pi R}{\ell}J_1(\sqrt{2}\ell R)\\
    &= \frac{4\pi R}{\ell}\left[J_1(\ell R) - \frac{J_1(\sqrt{2}\ell R)}{\sqrt{2}}\right].
\end{aligned}
\end{equation}
This is the CAP window in Fourier space.

Now we write $\mathcal{T}(R)$ as an inverse Fourier transform of the Fourier space temperature fluctuation at each galaxy location
\begin{equation}
    \mathcal{T}_{i}(R)=\int\frac{d^2\mathbf{l}}{(2\pi)^2} \frac{4\pi R}{\ell}\left[J_1(\ell R)-\frac{J_1(\sqrt{2}\ell R)}{\sqrt{2}}\right] \delta\tilde{T}(\mathbf{l}) e^{i\mathbf{l}\cdot\hat{n}_{i}}.
\end{equation}

Summing over galaxies can be expressed as integrating Dirac Delta function, i.e. $(1+\delta_g) = \sum_i \delta_{D}^{(2)}(\hat{n}-\hat{n}_i)/\bar{n}_{2D}$. Expressing galaxy number density as $\bar{n}_{2D}=\int d\chi \chi^2\bar{n}_{3D}(\chi)$, the summation in the numerator of \cref{eq:Tksz} can be written as
\begin{widetext}
\begin{equation}
    \sum_i \mathcal{T}_i(R)\frac{v_i^{\rm rec}}{c} = \int\frac{d^2\mathbf{l}}{(2\pi)^2}\int d\chi \chi^2 \bar{n}_{3D}\int d^2\hat{n}_{i} (1+\delta_g)\frac{v_i^{\rm rec}}{c}e^{i\mathbf{l}\cdot\hat{n}_{i}} \frac{4\pi R}{\ell}\left[J_1(\ell R)-\frac{J_1(\sqrt{2}\ell R)}{\sqrt{2}}\right]\delta\tilde{T}(\mathbf{l}).
\end{equation}
\end{widetext}
The temperature fluctuation can be expressed as 
\begin{equation}
    \delta\tilde{T}(\mathbf{l})= - T_{\rm CMB}\int \frac{d\chi'}{(1+z')}\bar{n}_e\sigma_T\frac{v_e^{\rm los}}{c}(1+\delta_e(\ell,\chi')),
\end{equation}
where $\bar{n}_e$ is the physical electron density, $\sigma_T$ is the Thomson cross section. We assume $e^{-\tau(z)}=1$ at late times.

Now we assume separation of scales to avoid doing convolution. The velocity is on large scales, while the fluctuations $\delta_e$ and $\delta_g$ are on small scales, so the mean only contributes on large scales and is cleanly separated from the small scales. Consequently, $(1+\delta_g)\to \delta_g$ and $(1+\delta_e)\to \delta_e$. Then the expectation of the above gives
\begin{widetext}
\begin{equation}
\begin{aligned}
    \langle\sum_i \mathcal{T}_i(R)\frac{v_i^{\rm rec}}{c}\rangle &= -T_{\rm CMB}\frac{\langle v^{\rm rec}v^{\rm los}\rangle}{c^2} \sigma_T\Omega \int \frac{d\chi'}{1+z'} \int d\chi \chi^2 \bar{n}_{3D}\bar{n}_e\int \frac{\ell d\ell}{2\pi} P_{ge}^{(2D)}(\ell,\chi,\chi')\frac{4\pi R}{\ell}\left[J_1(\ell R)-\frac{J_1(\sqrt{2}\ell R)}{\sqrt{2}}\right]\\
    &= -2R T_{\rm CMB}\frac{\langle v^{\rm rec}v^{\rm los}\rangle}{c^2}\Omega \sigma_T\int d\chi \frac{\chi}{1+z} \bar{n}_{3D}\bar{n}_{e}\int dk P_{ge}^{3D}(k=\ell/\chi,\chi)\left[J_1(k\chi R)-\frac{J_1(\sqrt{2}k\chi R)}{\sqrt{2}}\right] B_{\ell}
    \end{aligned}
\end{equation}
\end{widetext}
Now $P_{ge}$ appears. We note that the integration of $P_{ge}$ is over the entire $k$ range, not over high $k$, even though we assume the separation of scales. For $b_v$, the integration is in principle also over all scales, but the filter turns the integration range to small scales only. We also add the CMB experiment beam in the Gaussian form in the end to connect to the real measurement. We use $B_{\ell}$ to denote the modeled, Gaussian CMB beam\footnote{In this paper we use $b_{\ell}$ to denote the native beam and $B_{\ell}$ to denote the Gaussian beam. The native beam is used in the $b_v$ side of the measurements, while $B_{\ell}$ is used in the stacking estimator side of the analysis, such as fitting the stacking estimator. This is because the stacking estimator measurements \cite[e.g.][]{Qu26,Hadzhiyska26,Ried25} use the harmonic space internal linear combination (hILC) maps, which are filtered maps constructed to have a 1.6 arcmin Gaussian beam, so we use the same Gaussian beam there, while our kSZ velocity reconstruction uses the source-free (srcfree) maps with no convolution filter, so the native beam is matched. \label{fn:maps_beams}}, for which we give the expression when we describe the fitting procedure in \cref{sec:fitting_stacking_estimator}.

Now for the $T_{\rm kSZ}(R)$ estimator, we write the denominator as $\sum_i(v_i^{\rm rec}/c)^2 = \Omega \bar{n}_{2D}\langle (v^{\rm rec})^2/c^2\rangle$, then the expectation of the estimator becomes 
\begin{widetext}
\begin{equation}\label{eq:T_ksz_FS}
\boxed{
    \langle\hat{T}_{\rm kSZ} (R)\rangle = 2RT_{\rm CMB}\frac{v_{\rm rms}^{\rm true}}{c\bar{n}_{2D}}\sigma_T\int d\chi \frac{\chi}{1+z} \bar{n}_{3D}\bar{n}_e\int dk P_{ge}^{3D}(k=\ell/\chi,\chi)\left[J_1(k\chi R)-\frac{J_1(\sqrt{2}k\chi R)}{\sqrt{2}}\right]B_{\ell}}.
\end{equation}
\end{widetext}
This is $T_{\rm kSZ}(R)$ in Fourier space. The bracket term comes from the CAP filter, which is analogous to the $F_{\ell}$ filter in the $b_v$ calculation.

If we treat the galaxy sample at one redshift, \cref{eq:T_ksz_FS} can be simplified to
\begin{widetext}
\begin{equation}
    \langle\hat{T}_{\rm kSZ} (R)\rangle = 2RT_{\rm CMB}\frac{v_{\rm rms}^{\rm true}}{c}\sigma_T \frac{\bar{n}_e}{\chi(1+z)} \int dk P_{ge}^{3D}(k=\ell/\chi,\chi)\left[J_1(k\chi R)-\frac{J_1(\sqrt{2}k\chi R)}{\sqrt{2}}\right]B_{\ell}.
\end{equation}
\end{widetext}
However, we use \cref{eq:T_ksz_FS} for all the analyses involving the stacking estimator in this paper, because the comoving distance changes significantly over the sample redshift ranges.

\subsubsection{$b_v$ and the stacking estimator on an equal footing}\label{sec:bv_stack_consistency}
It is evident that the true stacking estimator is a windowed integral of the true $P_{ge}$, and a ``fiducial'' stacking estimator is a windowed integral of the fiducial $P_{ge}$. Analogous to $b_v$, we introduce a ratio parameter 
\begin{equation}\label{eq:T_ksz_of_R_ratio}
b_{T_{\rm kSZ}}(R) = \frac{T_{\rm kSZ}^{\rm true}(R)}{T_{\rm kSZ}^{\rm fid}(R)},
\end{equation}
which is the ratio between the true and the fiducial stacking estimators. This parameter is dependent on the aperture radius $R$. We introduce an approach to compare it to $b_v$ without the dependence on scales. 

Both $b_{T_{\rm kSZ}}$ and $b_v$ can be written as kernel-weighted averages of the same profile ratio, $f(k)=P_{ge}^{\rm true}(k)/P_{ge}^{\rm fid}(k)$, in similar forms, $b_{T_{\rm kSZ}}(R)=\int W_{T_{\rm kSZ}}(k) f(k) dk/\int W_{T_{\rm kSZ}}(k) dk$ and $b_v=\int W_v(k) f(k) k\,dk/\int W_v(k) k\, dk$, with different kernel weights. We define a pivot $k$ in log-space, $\ln(k_{\rm pivot})$, as the weighted mean of $\ln(k)$. If we approximate the $f(k)$ ratio as a slowly varying quantity in $\ln(k)$, $\ln(k_{\rm pivot})$ is an effective scale, at which the weighted integral of the ratio $f(k)$, $\int W_{T_{\rm kSZ}}(k) f(k) dk$ or $\int W_v(k) f(k) k\, dk$, has the same value as if $f(k)$ were a constant at $f(k_{\rm pivot})=P_{ge}^{\rm true}(k_{\rm pivot})/P_{ge}^{\rm fid}(k_{\rm pivot})$. Placing both $b_{T_{\rm kSZ}}(R)$ and $b_v$ at their own $\ln(k_{\rm pivot})$ lets us compare $b_{T_{\rm kSZ}}(R)$ and $b_v$ on a common footing. 

The log-$k$ pivot for $b_{T_{\rm kSZ}}$ is
\begin{widetext}
\begin{equation}\label{eq:ln_k_pivot_Tksz_of_R}
    \ln(k_{\rm pivot})=\frac{\int dk \ln(k)P_{ge}^{\rm fid}(k=\ell/\chi,\chi)\left[J_1(k\chi R)-\frac{J_1(\sqrt{2}k\chi R)}{\sqrt{2}}\right]B_{\ell}}{\int dk P_{ge}^{\rm fid}(k=\ell/\chi,\chi)\left[J_1(k\chi R)-\frac{J_1(\sqrt{2}k\chi R)}{\sqrt{2}}\right]B_{\ell}},
\end{equation}
\end{widetext}
and the log-$k$ pivot for $b_v$ is
\begin{equation}\label{eq:ln_k_pivot_bv}
     \ln(k_{\rm pivot}) = \frac{ \int k\,d k \ln(k)\,  b_{\ell}\, F(k)\,P_{ge}^{\rm fid}(k)}{\int k\, dk\, b_{\ell}\, F(k)\,P_{ge}^{\rm fid}(k)}.
\end{equation}
Here $k=\ell/\chi_{\rm eff}$ for the $\ell$ range we analyze $F_{\ell}$, and in this work $1500<\ell<8000$. Note that the integral for $\ln (k_{\rm pivot})$ for $b_{T_{\rm kSZ}}$ is over all $k$. While the integral for $\ln (k_{\rm pivot})$ for $b_v$ is in principle also over all scales, the filter range turns the integral effectively over small scales. $\int k\, dk$ reflects the two-dimensional integral in $b_v$.

The parameters $b_{T_{\rm kSZ}}(R)$ and $b_v$ are then placed at their own $\ln (k_{\rm pivot})$: $b_{T_{\rm kSZ}}(R)$ at $\ln (k_{\rm pivot})$ of \cref{eq:ln_k_pivot_Tksz_of_R} for that aperture and $b_v$ at $\ln (k_{\rm pivot})$ of \cref{eq:ln_k_pivot_bv}. For the stacking estimator ratio, $b_{T_{\rm kSZ}}(R)$, we can get one data point for every aperture $R$, and if the measured $b_v$ falls in the trend of $b_{T_{\rm kSZ}}$ within measurement uncertainty, then it suggests that the two measurements are consistent. This is an effective test to examine whether the feedback measured by these two approaches is consistent.

\subsection{Realistic profiles by fitting the stacking estimator measurements}\label{sec:fit_realistic}
In this paper, we focus on obtaining a realistic fiducial $P_{ge}^{\rm fid}$.  We continue using the halo model, which was used in the previous two DESI analyses \cite{Chaussidon26,Hotinli2025}. We update both the galaxy and electron parts from the previous pipeline. Our galaxy distribution is obtained by assuming the NFW profile for the satellite distribution and by fitting a halo occupation distribution (HOD) for the number of centrals and the number of satellites. Our electron distribution is obtained by fitting a GNFW profile, getting the $P_{ge}(k)$ and fitting its windowed integral against the stacking estimator measurement, as derived in \cref{eq:T_ksz_FS}. Essentially, the HOD is fitted separately, and the gas profile is fit to the stacking estimator measurement. The HOD parameters and the gas profile parameters are degenerate, which would not affect the fit for $P_{ge}(k)$ in the end, but fitting HOD to the real DESI clustering gives more credibility to the gas profile parameter fits, which can be used to evaluate feedback in the galaxy sample. We first describe the HOD fitting procedure, and we then describe the halo model and how we fit the stacking estimator to obtain $P_{ge}(k)$.
\subsubsection{HOD fits}\label{sec:HOD}

We fit HOD to \texttt{AbacusSummit} halo catalogs \cite{Hadzhiska22} at the closest simulation snapshot redshift to the measured effective redshift for each sample to find a prescription for the galaxy profile. As will be described in \cref{sec:data}, the HOD fits are performed for the LRG and BGS samples we study in this work\footnote{For LRG, we use the $z=0.8$ snapshot, and for BGS we use the $z=0.3$ snapshot.}.  We fit the clustering of the simulation against the small-scale clustering of the DESI DR2 samples. In particular, we use the projected 2-point correlation function as well as 3D redshift space monopole and quadrupole correlation function, $\xi_0(s)$ and $\xi_2(s)$. The projected 2PCF is a line-of-sight integral of $\xi(r_{p},r_{\pi})$,
\begin{equation}
    w_p(r_p)=2\int_0^{r_{\pi,\rm max}} \xi(r_p,r_{\pi})d{r_{\pi}},
\end{equation}
where $r_{p}$ is transverse separation and $r_{\pi}$ is line-of-sight separation in comoving units. The 2PCFs are computed by pair counting using the DESI package \texttt{pycorr}\footnote{\url{https://github.com/cosmodesi/pycorr}} \cite{Mohammad22}. For real data, we apply pair-wise inverse probability (PIP) weights \cite{Bianchi17} with angular upweighting  to account for fiber assignment incompleteness.

For all four samples, we use the standard vanilla HOD model together with two velocity bias terms, which is the best-fit model in DESI DR2 and is used to construct \texttt{Abacus} high-fidelity (\texttt{AbacusHF}) mocks for DESI DR2 analyses \cite{Zhang26,Chen26}. This model involves 9 parameters. Among these, five are the traditional HOD parameters that determine the number of central and satellite galaxies in the {\it Zheng et al.} \cite{Zheng07} HOD model, two are velocity bias parameters, and the remaining two are local density secondary bias terms. 

These parameters are described as follows. The expected number of centrals in a halo given halo mass $M$ is described by a smooth step function and the expected number of satellites is described by a power-law:
\begin{equation}\label{eq:central}
    \langle N_{\rm cent}\rangle=\frac{1}{2}{\rm erfc}\left[\frac{\log_{10}(M_{\rm cut}/M)}{\sqrt{2}\sigma}\right],
\end{equation}
\begin{equation}
    \langle N_{\rm sat}\rangle=\left[\frac{M-\kappa M_{\rm cut}}{M_1}\right]^{\alpha}\langle N_{\rm cent}\rangle.
\end{equation}
In the above, 
\begin{itemize}
    \item $M_{\rm cut}$ is the minimum halo mass to host a central galaxy.
    \item $M_1$ characterizes the mass of halos that host one satellite galaxy.
    \item $\sigma$ characterizes the steepness of the transition from 0 to 1 for the number of central galaxies.
    \item $\alpha$ is the power-law index for the number of satellites.
    \item $\kappa M_{\rm cut}$ sets the minimum halo mass to host a satellite galaxy.
\end{itemize}

We parameterize galaxy velocities via two velocity bias parameters: $\alpha_c$ for centrals and $\alpha_s$ for satellites. The central velocity bias parameter describes the peculiar velocity of the central galaxy relative to the center of the halo along the line of sight. The satellite velocity bias parameter describes how the peculiar velocity of the satellite galaxy deviates from the velocity of local dark matter particles. Specifically,
\begin{equation}
    v_{\rm cent,LOS}=v_{\rm L2,LOS}+\alpha_c\delta v(\sigma_{\rm LOS}),
\end{equation}
\begin{equation}
    v_{\rm sat,LOS}=v_{\rm L2,LOS}+\alpha_s(v_{\rm p,LOS}-v_{\rm L2,LOS}),
\end{equation}
where the subscript ``L2'' is an \texttt{AbacusSummit} CompaSO halo \cite{Hadzhiska22} terminology, which denotes the subhalo, so $v_{\rm L2,LOS}$ is the line-of-sight component of the subhalo velocity. The term $\delta v (\sigma_{\rm LOS})$ denotes Gaussian scatter. So $\alpha_c$ describes the amplitude of the central velocity bias effect; $\alpha_c=0$ corresponds to the case where the central velocity follows the subhalo velocity, i.e. no central velocity bias. In the satellite velocity expression, $v_{\rm p,LOS}$ denotes the host particle LOS velocity. In this case, $\alpha_s=1$ corresponds to the case where the satellite velocity follows the host particle LOS velocity, i.e. no satellite velocity bias. 

Lastly, we have two local environment bias parameters that modulate $M_{\rm cut}$ and $M_1$. Specifically,
\begin{equation}
    \log_{10} M_{\rm cut}^{\rm mod}=\log_{10}M_{\rm cut}+B_{\rm cent}(\delta^{\rm rank}-0.5),
\end{equation}
\begin{equation}
    \log_{10}M_1^{\rm mod}=\log_{10}M_1 + B_{\rm sat}(\delta^{\rm rank}-0.5),
\end{equation}
where $\delta^{\rm rank}$ is normalized local overdensity ranked within narrow halo mass bins. $\delta^{\rm rank}>0.5$ corresponds to halos with above-median local environment, and vice versa. $B_{\rm cent}=B_{\rm sat}=0$ corresponds to no environmental bias. For more details on these secondary bias parameters, we refer the reader to \cite{Yuan22}.

The HOD parameters are for specific halo masses of the halo catalog, and in this case, we fit HOD parameters to \texttt{AbacusSummit} halos, whose halo masses are close to virial masses. We convert these $M_{\rm vir}$ to $M_{200c}$ as detailed in \cref{sec:Mvir_to_M200c} before fitting a gas profile.

\subsubsection{Gas profile fits}\label{sec:gas_profile}
We fit a GNFW profile for the gas distribution to the stacking estimator,
\begin{equation}
    \rho_{\rm GNFW}(x)\propto x^{-\gamma} (1+x^{\alpha})^{-\frac{(\beta-\gamma)}{\alpha}},
\end{equation}
where $x$ is the radius scaled by $R_{200c}$, i.e. $x=r/R_{200c}$. Note that the profile is scaled to $R_{200c}$ by construction. The concentration parameter needed in the NFW profile is absorbed into the fitted parameters $\alpha$, $\beta$, and $\gamma$. We operate in Fourier space and normalize the Fourier space profile, $u_{\rm gas}(k)$, by fixing $u_{\rm gas}(k\rightarrow0)=1$. For a generic profile, $u(k)$, this is realized by 
\begin{equation}\label{eq:uk_general}
    u(k)=\frac{\displaystyle\int_0^{c_{\max}} dx x^2 \rho(x) j_0(kr_{\Delta}x)}
{\displaystyle\int_0^{c_{\max}} dx x^2 \rho(x)},
\end{equation}
where $j_0(y)=\sin(y)/y$ is the spherical Bessel function of the first kind. In the argument, $k r_{\Delta}x=k r$, where $r$ is the physical radius and $r_{\Delta}$ is the radius that $x$ is scaled by in a given profile. In GNFW profile, $r_{\Delta}=R_{200c}$; in NFW profile, as indicated in \cref{sec:Mvir_to_M200c} and will be elaborated on more in \cref{sec:halo_model}, $r_{\Delta}=r_s=R_{200c}/c_{200c}$.
We use an arbitrarily large $c_{\rm max}=200$ for gas as the integration limit. Note that $c_{\rm max}$ for GNFW is not a concentration; in our definition of GNFW with $x=r/R_{200c}$, $c_{\rm max}=200$ corresponds to $r=200R_{200c}$. For NFW profile, we set $c_{\rm max}=c_{200c}$, as will be mentioned in \cref{sec:halo_model}. 

It is important to note that our approach here is different from \cite[e.g.][]{Bolliet23,Qu26,Hadzhiyska26}, where the gas profile is truncated at a radius such that the enclosed mass reaches the total gas mass. A truncation would abruptly stop gas at the truncation radius, and a hard cut would introduce a ringing effect in Fourier space. Our approach is smoother. These two approaches result in shape differences, in addition to different treatments of the GNFW parameters, e.g. Ref.~\cite{Hadzhiyska26} fixes $\gamma=0.5$ and sets a core scale at 0.7, which we do not use, and Ref.~\cite{Qu26} fixes $\gamma=0.2$. Note that Refs.~\cite{Hadzhiyska26,Qu26} have $+\gamma$ in place of our $-\gamma$ in the GNFW profile definition; the $\gamma=0.5$ and 0.2 quoted here are in our convention. So the profile parameters obtained in this work are not directly comparable to other studies.

\subsubsection{Halo model}\label{sec:halo_model}
Once we have prescriptions for both the galaxy profile and gas profile, we can calculate the galaxy-electron power spectrum using a halo model. Each sample is assumed to be at one effective redshift, so we omit the redshift dependence in the following. In a halo model, the power spectrum is composed of two terms:
\begin{equation}
    P_{ge}(k)=P_{ge}^{\rm 2halo}(k)+P_{ge}^{\rm 1halo}(k),
\end{equation}
with

\begin{widetext}
\begin{equation}
\begin{aligned}
    P_{ge}^{\rm 2halo}(k)&=\frac{1}{\bar{n}_g\bar{n}_e}\left[\int d\ln M \frac{dn}{d\ln M} b_{\rm halo}(M)\Big(N_{\rm cent}(M)+N_{\rm sat}(M) u_{\rm sat}(k|M)\Big)\right]\\
    &\left[\int d\ln M \frac{dn}{d\ln M}b_{\rm halo}(M) \frac{M_{\rm gas}}{\mu_e} u_{\rm gas}(k|M)\right] P_{\rm lin}(k),\\
    P_{ge}^{\rm 1halo}(k)&=\int d\ln M \frac{dn}{d\ln M}\left[\frac{1}{\bar{n}_g}\Big(N_{\rm cent}(M)+N_{\rm sat}(M)u_{\rm sat}(k|M)\Big)\right]\left[\frac{1}{\bar{n}_e}\frac{M_{\rm gas}}{\mu_e}u_{\rm gas}(k|M)\right].
\end{aligned}
\end{equation}
\end{widetext}
In the above, 
\begin{itemize}
    \item $\frac{dn}{d\ln M}$ is the halo mass function, which we obtain directly from \texttt{AbacusSummit} halo catalogs \cite{Hadzhiska22}, but with halo masses converted to $M_{200c}$ as described in \cref{sec:Mvir_to_M200c}.
    \item $b_{\rm halo}(M)$ is the halo bias, which we compute using the standard peak-background-split formalism \cite{Kaiser84,Mo96,Sheth99}, a Tinker mass function \cite{Tinker10}, and the same linear power spectrum used for the 2halo term.
    \item $\frac{M_{\rm gas}}{\mu_e}$ gives the number of electrons in the halo, $N_e$, analogous to $N_{\rm cent}$ and $N_{\rm sat}$. In the denominator, $\mu_e$ is the mean mass per electron, which we compute by taking
\begin{equation}
    \mu_e=\frac{1}{X+(1-X)/2}m_p,
\end{equation}
where $m_p$ is the proton mass, and we take $X=0.76$ for the hydrogen fraction. This expression takes into account helium and atoms with the same number of protons and neutrons. We obtain gas mass by $M_{\rm gas}=(f_{\rm baryon}-f_{\rm star})M_{\rm halo}$, where baryon fraction $f_{\rm baryon}=\Omega_{\rm b}/\Omega_{\rm m}$, and stellar fraction $f_{\rm star}$ is modeled by \cite[e.g.][]{Dalal25,Moster13}
    \begin{equation}
        f_{\rm star}(M_{200c})=0.055\left(\frac{2.5\times10^{11} M_{\odot}/h}{M_{200c}}\right)^{\eta_{*}},
    \end{equation}
    where we use $\eta_{*}\approx0.4$, which is within the prior ranges in \cite{Torkamani26,Giri21}. We have tested that the value of $\eta_{*}$ has little impact on the fits. 
    \item $\bar{n}_g$ is the mean galaxy number density, which is obtained by integrating the halo mass function multiplied by the number of galaxies informed by HOD.
    \item $\bar{n}_e$ is the mean electron density. This is obtained by integrating the halo mass function multiplied by the number of electrons, which is given by $M_{\rm gas}/\mu_e$.
    \item $u_{\rm sat}(k|M)$ is the Fourier space profile for the satellites. We model it by the standard NFW profile
    \begin{equation}
        \rho_{\rm NFW}(x)=\frac{\rho_s}{x(1+x)^2},
    \end{equation}
where $\rho_s$ is the characteristic scale density, and $x$ is radius scaled by $R_{200c}/c_{200c}$, i.e. $x=c_{200c}r/R_{200c}$, where $c_{200c}$ is the concentration. Note the difference between the NFW profile and the GNFW profile. The NFW shape is fixed, while GNFW is a free shape that we fit. For $u_{\rm sat}(k|M)$, we integrate to $c_{\rm max}=c_{200c}$ in \cref{eq:uk_general}, because satellite galaxies live within the halo.
\item $P_{\rm lin}(k)$ is the linear matter power spectrum obtained from CAMB\footnote{\url{https://camb.info/}} \cite{CAMB}.
\end{itemize}

We input a fiducial $P_{gg}^{\rm fid}$ to the $\fnl$ measurement as well, also in constructing the filter for kSZ velocity reconstruction (see \cref{eq:Fl}; $P_{gg}^{\rm fid}$ for $P_{gg}^{\rm tot}$ in the denominator). For $P_{gg}(k)$, we similarly use the halo model to compute. Specifically,
\begin{equation}
    P_{gg}(k)=P_{gg}^{\rm 2halo}(k)+P_{gg}^{\rm 1halo}(k),
\end{equation}
with

\begin{widetext}
\begin{equation}
\begin{aligned}
    P_{gg}^{\rm 2halo}(k)&=\frac{1}{\bar{n}_g^2}\left[\int d\ln M \frac{dn}{d\ln M} b_{\rm halo}(M)\Big(N_{\rm cent}(M)+N_{\rm sat}(M) u_{\rm sat}(k|M)\Big)\right]^2P_{\rm lin}(k)\\
    P_{gg}^{\rm 1halo}(k)&=\int d\ln M \frac{dn}{d\ln M}\frac{1}{\bar{n}_g^2}\Big(2N_{\rm cent}(M)N_{\rm sat}(M)u_{\rm sat}(k|M)+(N_{\rm sat}(M)u_{\rm sat}(k|M))^2\Big) + \frac{1}{\bar{n}_g}.
\end{aligned}
\end{equation}
\end{widetext}
$u_{\rm sat}$ is the Fourier space NFW profile, which is normalized in the same way as $u_{\rm gas}$, as described in \cref{eq:uk_general}. $P_{gg}^{\rm fid}$ is fully determined by the fitted HOD parameters.

\subsubsection{Fitting the stacking estimator}\label{sec:fitting_stacking_estimator}
We fit the gas profile parameters against the measured stacking estimator through $P_{ge}(k)$ using \cref{eq:T_ksz_FS} derived in \cref{sec:derivation}. In \cref{eq:T_ksz_FS}, we model the CMB beam by a Gaussian, 
\begin{equation}\label{eq:B_ell}
B_{\ell}=\exp[-\sigma_{\rm beam}^2 \ell^2/2],
\end{equation}
where 
\begin{equation}
\sigma_{\rm beam}=\theta_{\rm FWHM}/\sqrt{8\ln2},
\end{equation}
with $\theta_{\rm FWHM}=1.6$ arcmin for ACT. We use a different notation to distinguish it from the measured ACT CMB beam $b_\ell$.

We use the \texttt{Minuit} minimizer \cite{James75} to find the best-fit parameters. We use the covariance matrices published together with the stacking estimator measurements in the process. These covariance matrices are estimated through a block bootstrap procedure to take into account the spatial correlation in the data \cite[e.g.][]{Hadzhiyska26,Qu26}. For uncertainties on $P_{ge}(k)$, we fit to random draws of the stacking estimator around the measured mean value constructed with its covariance. We perform Cholesky decomposition on the covariance matrix
\begin{equation}
    \mathbf{{\rm Cov}}=\mathbf{L}\mathbf{L}^{T},
\end{equation}
where $\mathbf{L}$ is a lower-triangular matrix, and we build uncertainty on the mean data vector by matrix multiplication with a unit Gaussian
\begin{equation}
    \Delta T_{{\rm kSZ}}(R)=\mathbf{L} \boldsymbol{\eta},
\end{equation}
where $\boldsymbol{\eta}$ is a unit Gaussian. Then we have new data vectors with the covariance uncertainties
\begin{equation}
    T_{\rm kSZ,draw}(R)=\bar{T}_{\rm kSZ}(R)+\Delta T_{\rm kSZ}(R).
\end{equation}
We do such random draws 100 times and refit the gas profile and recompute the $P_{ge}(k)$ to get the uncertainty in $P_{ge}(k)$.

\subsection{$\fnl$ measurement pipeline}\label{sec:fnl_pipeline}
We use the \texttt{kszx}\footnote{\url{https://github.com/kmsmith137/kszx}, \\
\url{https://github.com/echaussidon/kszx}.} package, previously developed by \cite{Smith2018,Lague2024,Hotinli2025,Chaussidon26}, to perform $\fnl$ and $b_v$ measurements, with a slight modification in combining likelihoods. In \cref{sec:v_recon}, we describe the process of kSZ velocity reconstruction and how we model the reconstructed velocity. This is summarized in a more accessible way in \cref{fig:flowchart}. \cref{sec:surr} describes a forward-modeling procedure via surrogate fields to model survey realism and specific treatments done to the data as well as to generate covariance matrices. \cref{sec:cross_boundary_pairs} describes how we add cross-boundary pairs into the analysis. \cref{sec:combine_likelihoods} describes how we combine likelihoods. 

\subsubsection{kSZ velocity reconstruction}\label{sec:v_recon}
\begin{figure*}
    \centering
    \includegraphics[width=\textwidth]{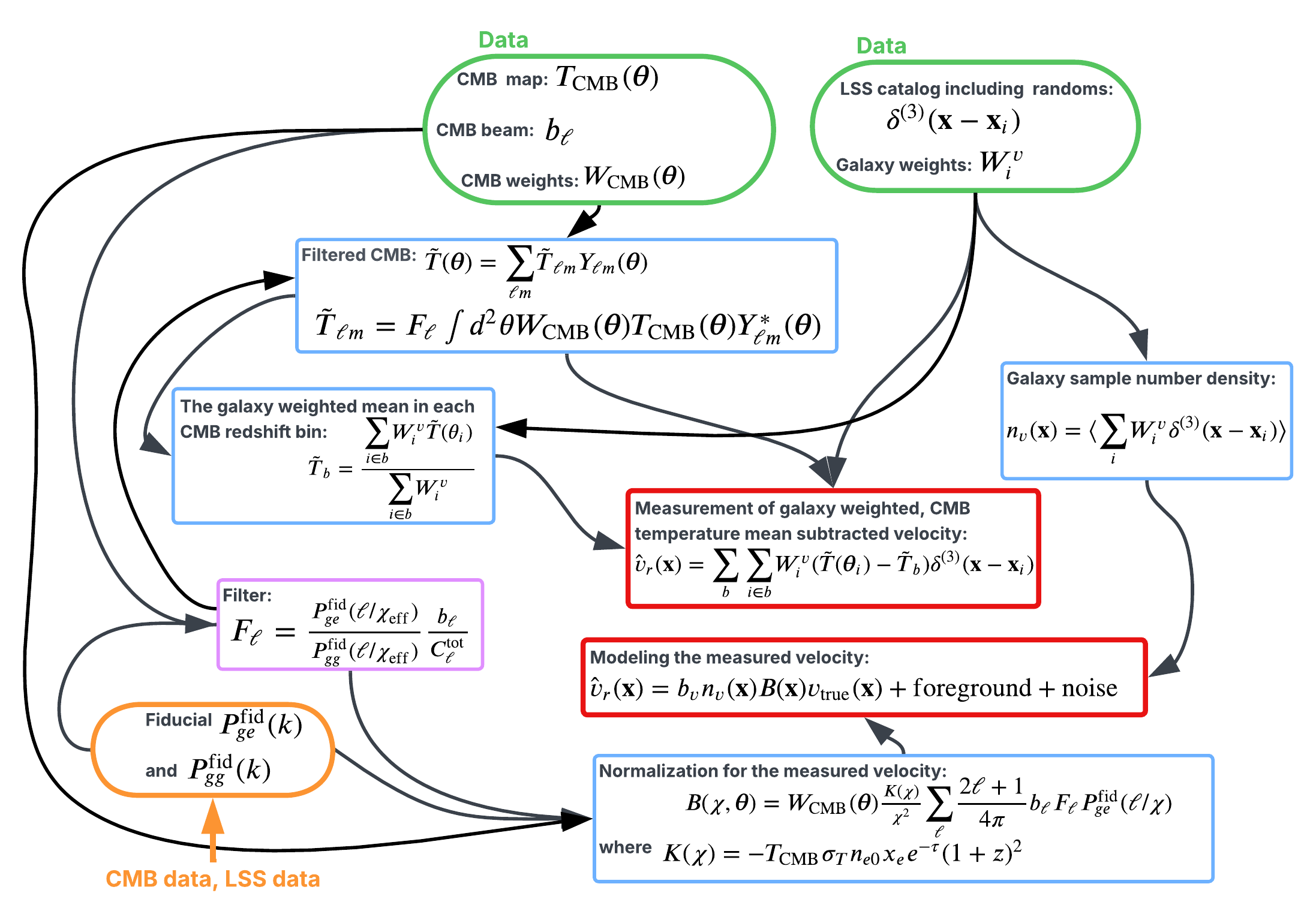}
    \caption{The flowchart of kSZ velocity reconstruction in the  $\fnl$ measurement pipeline. Input data are in the green boxes; intermediate steps are labeled in blue; external input, including $P_{ge}^{\rm fid}$ and $P_{gg}^{\rm fid}$, which are the focus of this paper, is labeled in orange; the resulting filter, whose shape determines the optimality of the $\fnl$ measurement given the fiducial $P_{ge}^{\rm fid}$, is in the purple box; and the measured velocity and the modeling of it are in red boxes. In this work, our fiducial $P_{ge}^{\rm fid}$ and $P_{gg}^{\rm fid}$ are data-driven, using the same CMB and LSS data, although the CMB maps used in the stacking estimator measurement and in our $\fnl$ measurement are slightly different (see footnote \ref{fn:maps_beams}). We therefore use orange text for input data instead of drawing arrows from green boxes. The reconstructed radial velocity field is then cross-correlated with the galaxy field to obtain $P_{gv}$, which is used to estimate $\fnl$. }
    \label{fig:flowchart}
\end{figure*}

The pipeline to measure the velocity is summarized in the flowchart \cref{fig:flowchart}. Starting with a CMB map, $T_{\rm CMB}(\boldsymbol{\theta})$, and its inverse-variance noise map, we apply a pixel weight function, $W_{\rm CMB} (\boldsymbol{\theta})$, which removes regions with large foreground or noise
\begin{equation}\label{eq:Wcmb}
    W_{\rm CMB}(\boldsymbol{\theta})=
    \begin{cases}
    1 & \text{if noise $\leq$ 70 $\mu$K-arcmin}\\
    0 & \text{otherwise}.
    \end{cases}
\end{equation}
The primary CMB is removed at the power spectrum level, by applying the filter of \cref{eq:Fl}, which we restate here for clarity:
\begin{equation}
    F_{\ell}=\frac{P_{ge}^{\rm fid}(\ell/\chi_{\rm eff})}{P_{gg}^{\rm fid}(\ell/\chi_{\rm eff})}\frac{b_{\ell}}{C_{\ell}^{\rm tot}}.
\end{equation}
This is a minimum-variance weighting for the quadratic estimator, whose purpose is to optimally combine small-scale modes to reconstruct the modulation amplitude for velocity. Since the kSZ temperature cross-correlated with galaxies is $\propto b_{\ell} P_{ge}(k) v_r$, the numerator of the filter is the signal template, i.e. the response to $v_r$. The denominator is the variance from two sources: $C_{\ell}^{\rm tot}$, including primary CMB (beam convolved lensed CMB), and foregrounds and noise (captured by a beam convolved red noise power law term and a white noise floor), and $P_{gg}^{\rm tot}$, which is the total small-scale galaxy power spectrum, including shot noise. These down-weight the scales that are foreground-heavy or noisy. In this work, we choose the $\ell$ range for the filter to be $1500<\ell<8000$. The $\ell$ range is chosen because at $\ell \lesssim 1500$, primary CMB dominates and at $\ell \gtrsim 8000$, ACT beam (1.6') suppresses the signal and noise dominates after beam deconvolution.  Hence, the filtered CMB temperature becomes $\tilde{T}(\boldsymbol{\theta})=\sum_{\ell m}\tilde{T}_{\ell m}Y_{\ell m}(\boldsymbol{\theta})$ with 
\begin{equation}
    \tilde{T}_{\ell m}=F_{\ell} \int d^2\theta W_{\rm CMB}(\boldsymbol{\theta}) T_{\rm CMB}(\boldsymbol{\theta}) Y_{\ell m}^{*}(\boldsymbol{\theta}).
\end{equation}

We take measures to reduce foregrounds, including thermal SZ (tSZ) and cosmic infrared background (CIB) that are correlated with galaxies, before cross-correlating the temperature map with the galaxy field. We subtract the velocity-weighted temperature mean in thin redshift bins. This is an effective way of removing foregrounds because 1) the velocity signal should average to 0 in a given redshift bin, while tSZ and CIB have coherent sign, which induces spurious power. When they are cross-correlated with galaxies, these foregrounds can masquerade as a kSZ signal; 2) the foreground offset evolves slowly with redshift, so subtracting by a single global mean would not track this evolution, but subtracting the mean by shell can remove the slowly varying foreground. 

However, this operation removes radial modes, which would bias the power spectrum estimation, akin to the radial integral constraint in the galaxy auto-power spectrum \cite{DeMattia2019}. This effect is modeled in our surrogates, which is described in \cref{sec:surr}. This subtraction of the mean, however, only removes additive bias. We model the remaining foreground contribution in our model as well, as a multiplicative bias term, $b_{\rm fg}\delta_m(\mathbf{x})$.  To sum up, we subtract the velocity-weighted mean in each thin redshift bin: $\tilde{T}_b=\sum_{i\in b}W_i^v\tilde{T}(\boldsymbol{\theta}_i)/\sum_{i\in b}W_i^v$, where $W_i^v$ is per-galaxy velocity weight and we choose to use the same galaxy weight for it\footnote{Setting the velocity weight equal to the galaxy weight is a choice. One could include per-galaxy velocity reconstruction noise to be more optimal.} and summation is over redshift bins $b$. We then cross-correlate the kSZ temperature fluctuation with the galaxy field to obtain the reconstructed radial velocity
\begin{equation}
    \hat{v}_r(\mathbf{x})=\sum_b\sum_{i \in b}W_i^v(\tilde{T}\left(\boldsymbol{\theta}_i\right)-\tilde{T}_b)\delta^{(3)}(\mathbf{x}-\mathbf{x}_i).
\end{equation}
This is our velocity estimator.

Now we describe how we model this estimator. We start from the kSZ effect contribution to the CMB temperature
\begin{equation}
    T_{\rm kSZ}(\boldsymbol{\theta})=\int d\chi K(\chi)v_r(\chi,\boldsymbol{\theta})\delta_e(\chi,\boldsymbol{\theta}),
\end{equation}
where the optical depth kernel is
\begin{equation}\label{eq:optical_depth_kernel}
    K(z)=-T_{\rm CMB}\sigma_T n_{e,0}x_{e}(z)e^{-\tau(z)}(1+z)^2,
\end{equation}
where $n_{e,0}$ is the total comoving electron density, $x_e(z)$ is the ionization fraction, which is approximately 1. $e^{-\tau(z)}$ is the attenuation from the optical depth out to redshift $z$, and it is close to 1 here. $T_{\rm CMB}$ is the mean CMB temperature and $\sigma_T$ is the Thomson cross-section. Cross-correlating $T_{\rm kSZ}$ with a galaxy field at one redshift gives
\begin{equation}
    \langle T_{\rm kSZ}\delta_g\rangle=K(z)v_r\langle \delta_e\delta_g\rangle \sim K(z)P_{ge}v_r,
\end{equation}
where the response of the velocity reconstruction is $K(z) P_{ge}$.

In short, we model the expectation of the measured velocity as
\begin{equation}
    \langle \hat{v}_r(\mathbf{x}) \rangle = b_v \bar{n}_v(\mathbf{x})B(\mathbf{x})v_{r}^{\rm true}(\mathbf{x}),
\end{equation}
where
\begin{equation}
    B(\chi,\boldsymbol{\theta})=W_{\rm CMB}(\boldsymbol{\theta})\frac{K(\chi)}{\chi^2}\sum_{\ell}\frac{2\ell+1}{4\pi}b_{\ell}F_{\ell}P_{ge}^{\rm fid}(\ell/\chi),
\end{equation}
where the 3D position is decomposed into a radial distance and an angular direction, $\mathbf{x}=\chi \hat{\mathbf{n}}(\boldsymbol{\theta})$, and $K(\chi)$ is the optical depth kernel in temperature laid out in \cref{eq:optical_depth_kernel}.
The $B(\chi,\boldsymbol{\theta})$ term can be understood as the response of the velocity reconstruction at a galaxy position $(\chi,\boldsymbol{\theta})$, which is the beam-convolved and filtered product of galaxy-electron power spectrum $P_{ge}$ and temperature, and summed over transverse small-scale CMB modes used to reconstruct the velocity at that one galaxy. The $1/\chi^2$ factor is a geometric projection. Because $W_{\rm CMB}(\boldsymbol{\theta})$ gives 0 outside the survey, $B(\mathbf{x})$ encodes survey geometry. In the model, $\bar{n}_v(\mathbf{x})$ is weighted mean galaxy number density, which comes from $\sum_i W_i^v\delta^{(3)}(\mathbf{x}-\mathbf{x}_i)$ in the measurement.

Finally, $b_v$ captures the mis-specification of the gas profile by $P_{ge}^{\rm fid}$ by taking the ratio of the integrated filtered $P_{ge}^{\rm true}$ and the integrated filtered $P_{ge}^{\rm fid}$. This is an unknown parameter that we measure as part of the pipeline and is one focus of this paper.

The model for reconstructed velocity besides the expectation described above also includes a foreground bias term for the remaining foreground as mentioned earlier and the rest of the noise.

To obtain $P_{gv}(k)$, the reconstructed velocity is cross-correlated with galaxies again. In the past, this was the same set of galaxies used for velocity reconstruction, which are in the ACT and DESI overlapping region. In this study, in addition to this cross-power, we also add cross-boundary pairs where galaxies can come from outside the overlapping region. One note to make on the cross-power $P_{gv}(k)$ is that we compute spin-0 for galaxies as usual but use spin-1 for velocities, and later in this paper, we denote our estimator as $P_{\ell=1}^{gv}(k)$. This is because density and velocity have different $\mu$-dependence, as $v_r\propto\mu\delta_m$, so density contributes to even multipoles and velocity contributes to odd multipoles.

\subsubsection{Surrogate fields}\label{sec:surr}
\texttt{Kszx} uses surrogate fields to construct the covariance matrices and to model the measured power spectra. The surrogates are Gaussian random fields with associated power spectra and the same survey geometry as the data painted onto the random catalogs. In the process, some special treatments to the data are also applied to the surrogate fields, such as subtracting the mean temperature in each thin redshift bin to reduce foreground contamination as mentioned in \cref{sec:v_recon}, so that the surrogates have the same effect.

It is much cheaper to generate a large number of surrogate fields than generating N-body mocks or even approximate mocks for the real samples. The lack of real structure formation in the surrogates is not a concern for the scale of interest for measuring $\fnl$, and in this study we have $k_{\rm max}=0.102\ h$/Mpc for LRG and $k_{\rm max}=0.100\ h$/Mpc for BGS.

The procedure of generating surrogate fields involves first generating the basis contributions to the power spectrum models and the covariances. The parameters that enter the surrogate fields, including $b_1$, $f$, $\fnl$, are pre-set once using values that are close to truth, and later the model and covariance can be obtained at any parameter values by linear combination. This trick works because the field is linear in the parameters.

The surrogate field for densities and for velocities reads
\begin{widetext}
\begin{equation}
\begin{aligned}
    S_{\ell}^{g}(\mathbf{k})&=b_1D_g \mathcal{F}_{\ell} [\nabla S_{g}^{b_1}]+f D_{g}\mathcal{F}_{\ell}[\nabla S_{g}^{f}]+b_{\Phi}\fnl D_{g}\mathcal{F}_{\ell}[\nabla S_{g}^{\fnl}]+s_n\mathcal{F}_{\ell}[\nabla S_{g}^{s_n}],\\
    S_{\ell}^{v}(\mathbf{k})&=b_{\rm fg}\mathcal{F}_{\ell}[\nabla S_v^{b_{\rm fg}}]+b_vD_{v}\mathcal{F}_{\ell}[\nabla S_v^{b_v}]+s_{nv}\mathcal{F}_{\ell}[\nabla S_{v}^{nv}],
\end{aligned}
\end{equation}
\end{widetext}
respectively, where $S_{\ell}^{v}$ is frequency channel specific, so fields for 90 and 150 GHz channels have separate surrogate fields and corresponding parameters. In the above, $D_g$ and $D_v$ are damping terms of small-scale RSD in the density field and the velocity field, respectively. These are first introduced in \cref{eq:delta_g} and \cref{eq:v}. $\mathcal{F}_{\ell}$ is spin-$\ell$ Fourier transform. Each $\mathcal{F}_{\ell}[\nabla S_g^X]$ term is a spin-specific Fourier transform of the derivative of the Gaussian random field with respect to each parameter. $s_{n}$ is a parameter rescaling the Poisson shot-noise power of the surrogate to form the shot noise $s_{n,0}$ in the $P_{gg}$ model, as introduced in \cref{eq:pgg}, i.e. $s_{n,0}=s_n^2 s_{n,\rm Poisson}$. $s_{n,\rm Poisson}$ is measured from the surrogates. $b_{\rm fg}$ is the aforementioned multiplicative foreground bias term. $s_{nv}$ is a rescaling parameter for velocity reconstruction noise. 

The $b_{\rm fg}$ and $s_{nv}$ parameters are fit first and are fixed in the subsequent fits for $\fnl$ and $b_v$. The foreground parameters for each channel are fit to the monopole galaxy-velocity power spectrum, $P_{\ell=0}^{gv}$. The $s_{nv}$ parameter for each channel is fit to the dipole velocity-velocity power spectrum, $P_{\ell=1,\ell=1}^{vv}$.  These fields are then painted to randoms with specifics described in Equations 35 and 36 of \cite{Chaussidon26}.

$S_g$ and $S_v$ are generated from the same realization, so the correlation between them on large scales is captured, which is important for getting the correct $P_{gv}$ and its covariance. 

We refer readers to \cite{Chaussidon26,Hotinli2025} for further details of surrogate fields.

\subsubsection{Adding cross-boundary pairs}\label{sec:cross_boundary_pairs}
The default galaxy-velocity cross-correlation is computed for the CMB and galaxy survey overlap region, by applying a CMB mask to the galaxy and randoms catalogs. In this study, we also add pairs where galaxies are outside the CMB footprint and velocities are still in the overlap region. This is realized by not applying the CMB mask together with additional treatments. Because the velocity field is only in the overlap region, which is smaller than the full galaxy footprint, we restrict the CMB temperature mean subtraction in the overlap region to avoid diluting the mean and consequently foreground not being cleanly removed. The velocity weight is also restricted to the overlap region.

\subsubsection{Combining likelihoods from different channels and caps}\label{sec:combine_likelihoods}
We measure $P_{gv}$ separately for the two Galactic caps and for the two channels of ACT. Previous DESI DR2 $\times$ ACT DR6 measurements \cite{Chaussidon26} combine NGC and SGC power spectra with a constant factor. In this analysis, we instead combine likelihoods of the two regions. We first build two likelihoods for the NGC and SGC regions, taking into account the full covariance between 90 GHz and 150 GHz. We then combine two likelihoods with a block-diagonal covariance. This lets the fit weight each region bin by bin and is thus more optimal. The difference between this approach and combining data vectors, however, is relatively small, as shown in Figure 14 of \cite{Chaussidon26}. When fitting monopole $P_{gg}$, monopole $P^{gv}_{\ell=0}$, and dipole $P^{vv}_{\ell=1,\ell=1}$ to obtain fiducial values used when fitting $P^{gv}_{\ell=1}$, we also combine likelihoods. 

\section{Data}\label{sec:data}
\subsection{DESI DR2}
The Dark Energy Spectroscopic Instrument (DESI) is a spectroscopic surveyor on the Mayall 4-meter telescope at Kitt Peak National Observatory \cite{DESI2022.KP1.Instr}. It is a robotic, fiber-fed survey that can simultaneously obtain spectra of almost 5000 objects over a $\sim 3$ degree field of view \cite{Corrector.Miller.2023,FiberSystem.Poppett.2024}. DESI is conducting an eight-year survey of about 17,000 $\deg ^2$ of the sky. The full eight-year survey will observe and produce spectra for 63 million galaxies and quasars (the initial forecast was 39 million \cite{DESI2016b.Instr}). Multiple supporting software pipelines and products are integral parts of the survey \cite{Spectro.Pipeline.Guy.2023,SurveyOps.Schlafly.2023}. The cosmological results for Data Release 1 \cite[DR1][]{DESI2024.I.DR1} BAO \cite{DESI2024.III.KP4,DESI2024.IV.KP6} and full-shape \cite{DESI2024.V.KP5} are presented in \cite{DESI2024.VI.KP7A,DESI2024.VII.KP7B}, and the cosmological results for DR2 BAO \cite{Andrade2025,DESI.DR2.BAO.lya} are presented in \cite{DESI.DR2.DR2}. Cosmological results for DR2 full-shape are currently underway.

\subsubsection{Galaxy samples}

DESI selects different types of galaxy targets at different redshifts. For our analysis, we use DESI large-scale structure (LSS) catalogs \cite{Ross2024} that will be publicly released with DR2 and described in \cite{DESIDR2}. We focus on two tracers, LRG and BGS.  
The DESI BGS sample is a magnitude-limited sample, which offers opportunities to apply cuts for various purposes. BGS at face value would not be favorable to use to measure $\fnl$, because it is at low redshift and does not have enough volume. However, it has the highest number density among all DESI tracers, and high number density is conducive to realizing sample variance cancellation. We study three BGS samples in this work.
Specifically, we use version 2.5 of the DESI DR2 LSS catalogs, which is the same as used in the key project analyses \cite{PNG_KP,2pt3pt}, with the following exceptions. We do not use the catalogs that correct redshifts to the CMB rest frame. The difference between the two in the auto-power spectrum is minimal \cite{Chen26_imsys}. Additionally, for BGS we use the flavor of catalogs that includes completeness weights using the individual inverse probability (IIP) weighting method determined from a large number of simulated realizations of DESI fiber assignment \cite{KP3s7-Lasker}\footnote{The BGS catalogs are in the ``PIP'' subfolder, where PIP stands for pairwise inverse probability weighting. The IIP weighting for completeness weight is included in the PIP version, but PIP weight itself is not relevant for the cross-power analysis in this work.}. The simpler, fiducial completeness weights have not been tested to be unbiased in BGS subsamples, while IIP weights are unbiased. LRG fiducial completeness weights are unbiased. Full details on DR2 LSS catalogs, including updates to the DR1 \cite{DESI2024II}, can be found in \cite{DESIDR2} and references therein.
We detail the LRG sample and three BGS samples below.
\begin{itemize}
    \item \texttt{LRG}: the LRG catalog in redshift range $0.4<z<1.1$. 
    \item \texttt{BGS\_BRIGHT-21.35}: the \texttt{BGS\_BRIGHT} sample (a subsample of \texttt{BGS\_ANY} with an $r$-band apparent magnitude cut at $r<19.5$) with an $r$-band absolute magnitude cut at $M_r<-21.35$ and redshift in $0.1<z<0.4$. These are the same cuts that define the DESI DR2 BAO sample.

    \item \texttt{BGS\_BRIGHT-20.2}: the \texttt{BGS\_BRIGHT} sample with an $r$-band absolute magnitude cut at $M_r<-20.2$ and redshift in $0.1<z<0.4$. 
        \item \texttt{BGS\_ANY\_LOGMSTAR-10.5}: the \texttt{BGS\_ANY} sample with a stellar mass cut at $\log_{10} (M_{\star})>10.5$ (with stellar mass $M_{\star}$ in $M_{\odot}$ units) and redshift in $0.1<z<0.4$. We use the \texttt{FastSpecFit} package \cite{fastspectfit,fastspectfit_soft} to apply the stellar mass cut.

\end{itemize}
These samples are selected primarily to make use of currently available kSZ feedback measurements in the same samples. For \texttt{LRG} sample, we use the DR2 LRG feedback measurement in the same \texttt{LRG} sample by \cite{Qu26}.  The \bgsbrightbao sample uses the feedback measurement in the DR1 \texttt{BGS\_BRIGHT-21.5} sample in \cite{Ried25} in the same redshift range. Both have a constant number density of the corresponding \texttt{BGS\_BRIGHT} sample at $z=0.4$. The DR2 \bgsbrightbao sample number density is $\sim2\times$ higher than the DR1 \texttt{BGS\_BRIGHT-21.5} sample. So DR2 \texttt{BGS\_BRIGHT-21.35} and DR1 \texttt{BGS\_BRIGHT-21.5} are not exactly the same sample, but they are close enough for our study. The \bgsbright sample is the $0.1<z<0.4$ range of the $z\lesssim0.4$ sample where feedback is measured in \cite{Hadzhiyska26}.  The \texttt{BGS\_ANY\_LOGMSTAR-10.5} sample is a spectroscopic sample constructed to match the imaging sample with the same stellar mass selection, where feedback is measured in a photometric redshift range of $0<z<0.5$ \cite{Hadzhiyska2025b}, but we also apply a spectroscopic redshift cut in $0.1<z<0.4$.

\begin{figure}
    \centering
    \includegraphics[width=\linewidth]{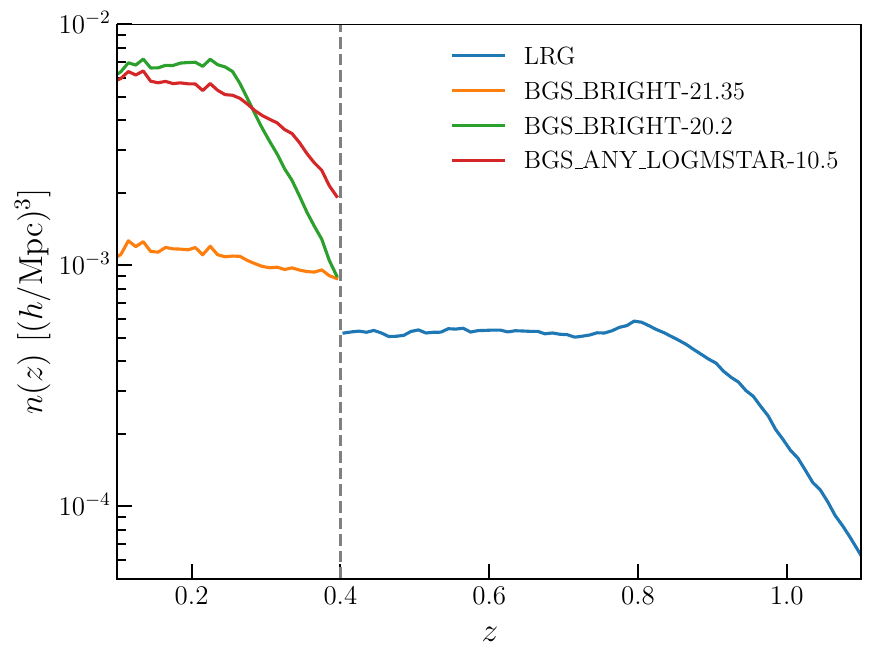}
    \caption{The number density of samples studied in this paper. All cases include completeness weights. The LRG sample has a constant number density at around $5.4\times 10^{-4}\ ({\rm Mpc}/h)^{-3}$ up to $z=0.8$, above which a flux cut is applied such that the number density rapidly drops. The $\bgsbrightbao$ sample is a subset of \texttt{BGS\_BRIGHT}, which has an absolute magnitude cut at $M_r<-21.35$, which leaves the sample with a constant number density of that at $z=0.4$, about $1\times 10^{-3}\ ({\rm Mpc}/h)^{-3}$. The $\bgsbright$ has a lower magnitude (less negative value) cut, allowing more lower-mass and fainter objects to remain. The $\bgslogmstar$ sample has a stellar mass cut at $\log_{10}(M_{*})>10.5$ applied to the \texttt{BGS\_ANY} sample, which has much overlap with the $\bgsbright$ sample.  Note that DESI LRG extends beyond $0.4<z<1.1$ and DESI BGS extends beyond $0.1<z<0.4$, and this figure shows only the redshift ranges used for fitting gas profiles and constraining $\fnl$ in this work. }
    \label{fig:nz}
\end{figure}

Given the similarity in stellar-mass cut and luminosity cut, the three BGS samples share a fraction of objects. The \bgsbrightbao is entirely a subsample of \bgsbright. This variation in number of objects and halo mass offers an opportunity to study the feedback dependence. The number densities of the three BGS samples together with the LRG sample are shown in \cref{fig:nz}.

Together with galaxy catalogs, we also use the corresponding randoms for each catalog. Randoms are unclustered, much higher-density sampling of the probability density that DESI could have observed at a given location. DESI randoms are generated uniformly across tracers for a total of 18 files for each tracer, with each file having a density of 2500/${\rm deg}^2$. We use 4 files for each sample in this work. The ratio of number of randoms and number of galaxies necessarily varies among different tracers, as is the case in the key project analyses of DESI.

\subsubsection{Galaxy catalog weights}
We use the completeness weight, the imaging systematic weight, redshift failure weight, and FKP weight for the galaxy samples as follows
\begin{equation}
    w_{\rm tot}=w_{\rm comp}\times w_{\rm sys} \times w_{\rm zfail}\times w_{\rm FKP}.
\end{equation}
The completeness weight accounts for observational incompleteness. In the case of \bgslogmstar, which is a subset of \texttt{BGS\_ANY}, the completeness weights are computed from combining the completeness weights from \texttt{BGS\_BRIGHT} and \texttt{BGS\_FAINT}, because these are two separate programs. The imaging systematic weight we use for LRG is different from the default \texttt{WEIGHT\_SYS} column in the LSS catalog. We use \texttt{WEIGHT\_IMLIN\_FINEZBIN\_ALLEBVCMB} instead, because it better removes imaging systematics for LRG. This is designed and analyzed in detail in the context of PNG analysis in \cite{Chen26_imsys}. For BGS samples, we use the default imaging systematic weights. The $w_{\rm zfail}$ accounts for the relative fluctuation in the redshift success rate. Finally, the FKP weight is $w_{{\rm FKP},i}=1/(1+n_iP_0)$, where $P_0$ is roughly the monopole power spectrum amplitude at $k=0.01\ h$/Mpc. 
We have $P_0=5\times10^4$, $5\times 10^4$, $4\times 10^4$, and $4\times 10^4$ $({\rm Mpc}/h)^3$, respectively, for the four samples.

\subsubsection{Effective redshift}
We compute the effective redshift for each sample by pair-weighted mean redshift:
\begin{equation}
    z_{\rm eff}=\frac{\sum_i n_i^2 z_i \chi_i^2 (d\chi/dz)_i\Delta z_i}{\sum_i n_i^2 \chi_i^2 (d\chi/dz)_i\Delta z_i},
\end{equation}
where $n_i$ is the number density in each thin redshift slice, and the summation is by thin redshift slices over the redshift range of interest. Pair-weighting is not required for our cross-power analysis, but we choose to define the effective redshift consistently with the auto-power analysis. The $n^2$ kernel is weighted by a product of completeness weight, imaging systematic weight, redshift failure weight, and FKP weight as described earlier. These are also the weights that enter the power spectrum calculation.  
We obtain $z_{\rm eff}$ for the four samples as summarized in \cref{tab:zeff}.
The effective redshifts for the three BGS samples are fairly close, so we can compare their $P_{ge}(k)$ and profiles directly.

\begin{table}
\centering
\caption{Effective redshift of each sample.}
\label{tab:zeff}
\begin{tabular}{l c}
\toprule
Sample & $z_{\rm eff}$ \\
\midrule
\texttt{LRG}                      & $0.794$ \\
\texttt{BGS\_BRIGHT-21.35}        & $0.297$ \\
\texttt{BGS\_BRIGHT-20.2}         & $0.297$ \\
\texttt{BGS\_ANY\_LOGMSTAR-10.5}  & $0.296$ \\
\bottomrule
\end{tabular}
\end{table}

\subsection{ACT DR6}
For the CMB part, we use the public Data Release 6 (DR6) of the Atacama Cosmology Telescope (ACT) \cite{Naess2025}. ACT was a 6-meter millimeter-wave telescope located in the Atacama Desert in Chile that mapped about 30\% of the millimeter sky between 2007 and 2022. DR6 includes multi-frequency observations from 2017 to 2022. We use data from two frequency channels, 90 GHz (77-112 GHz) and 150 GHz (124-172 GHz). We use the DR6 coadded \texttt{daynight} source-free temperature maps. We use the corresponding inverse-variance maps paired with the temperature maps for both channels to apply our $W_{\rm CMB}$ weight defined in \cref{eq:Wcmb}. This weight, together with the {\it Planck} \texttt{GAL070} Galactic mask\footnote{{\it Planck} map: \texttt{HFI\_Mask\_GalPlane-apo0\_2048\_R2.00 GAL070}} to remove high Galactic foreground emission regions, defines our analysis footprint for the CMB part.

\begin{figure*}
    \centering
    \includegraphics[width=\linewidth]{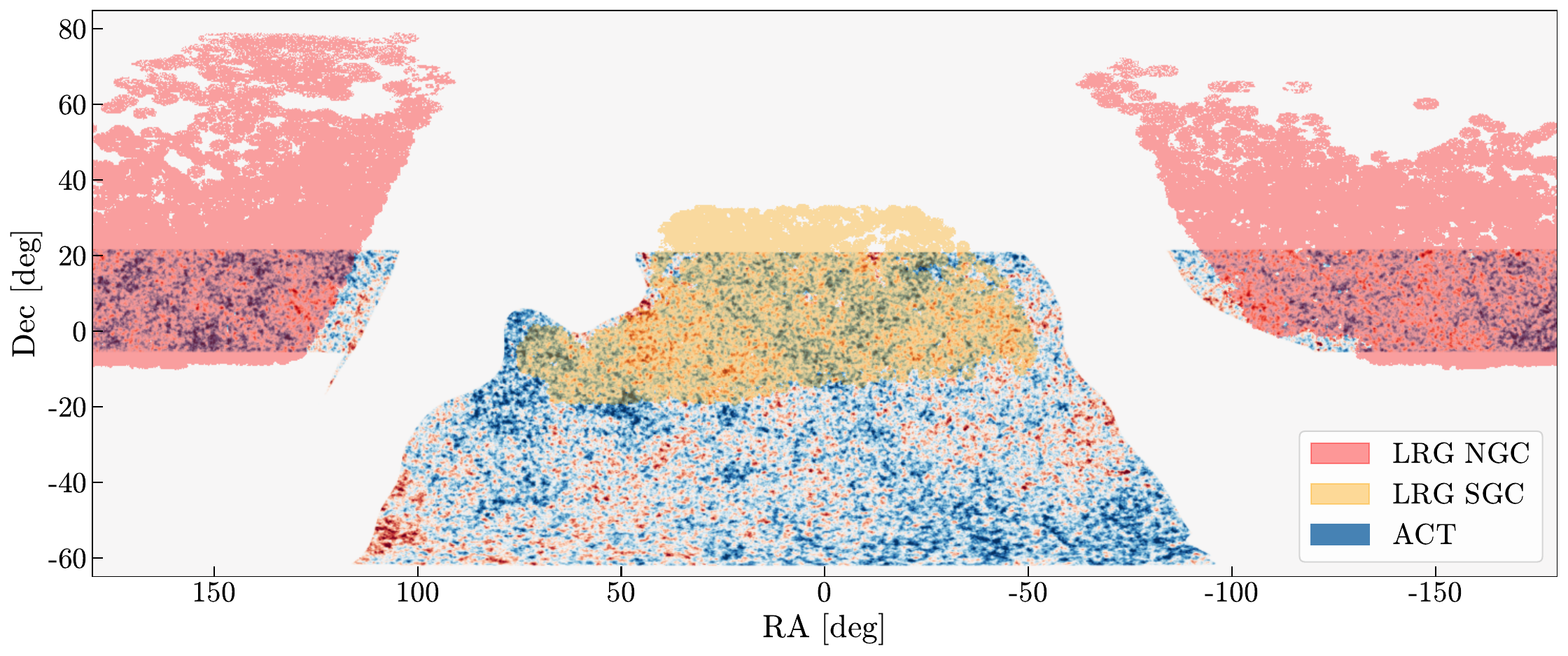}
    \includegraphics[width=\linewidth]{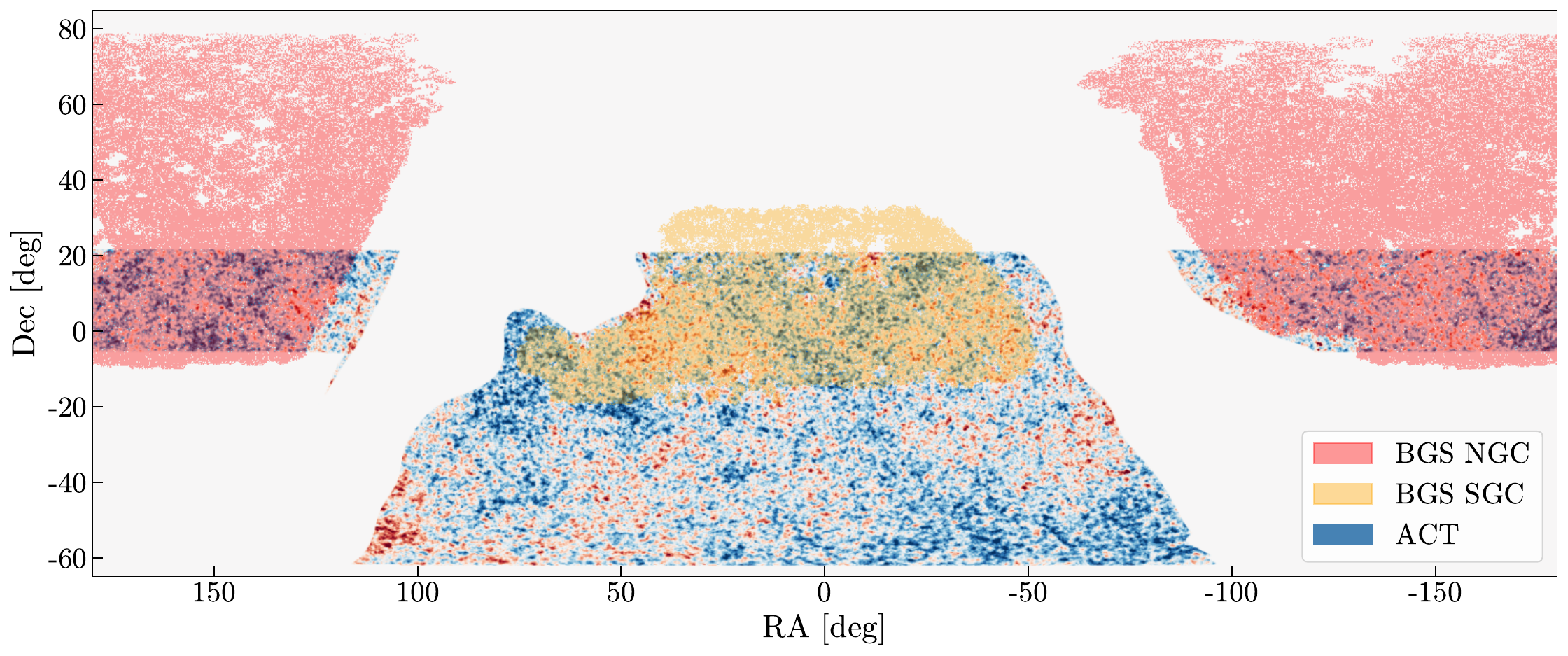}
    \caption{The DESI DR2 LRG footprint (top) and DESI DR2 BGS (using the $\bgsbrightbao$ sample as an example) footprint (bottom) together with ACT DR6 temperature map. We study the contribution of cross-boundary pairs, so we show the entire DESI footprint including the NGC region above ACT, which is usually not considered in cross-correlation studies. }
    \label{fig:footprint}
\end{figure*}

For ACT, only the region that overlaps with DESI is used in this analysis, because galaxies need to lie along the lines of sight of the CMB to reconstruct the velocity from kSZ. For DESI, both the overlapping region and the region outside ACT are used. The DESI DR2 LRG footprint and DESI DR2 BGS (using \bgsbrightbao as an example) footprint together with ACT DR6 temperature map are shown in Figure~\ref{fig:footprint}. 

\section{Results of fitting the stacking estimator}\label{sec:results_fitting_stacking}

\subsection{HOD fit}
\begin{figure*}
    \centering
    \includegraphics[width=\linewidth]{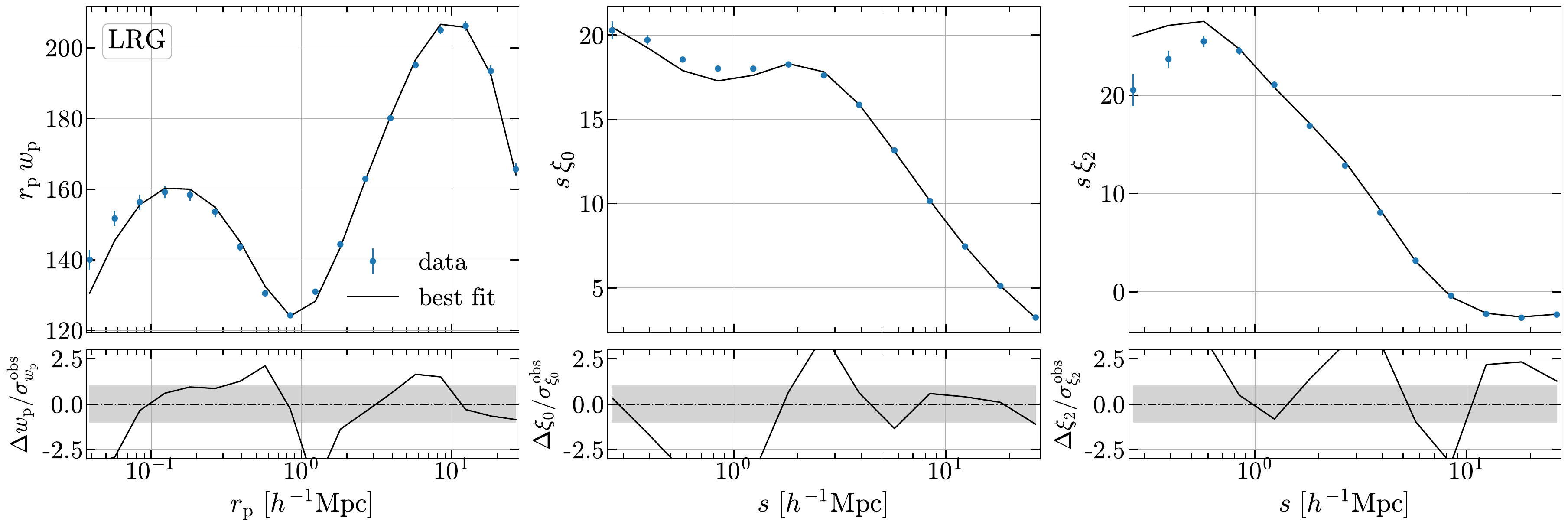}
    \caption{Best-fit projected and two-point correlation functions $w_p$, $\xi_0$ and $\xi_2$ for LRG by fitting a HOD model. The blue data points are DESI DR2 LRG data. The $\chi^2$ of this fit is 236/35. This large $\chi^2$ is mainly due to noisy jackknife covariance together with small error bars on the data. On small scales, some deviation also suggests the HOD model is not perfect. }
    \label{fig:LRG_HOD_best_fit}
\end{figure*}

In this section, we show results of fitting the DESI small-scale clustering for the HOD parameters. \cref{fig:LRG_HOD_best_fit} shows the fitting results for LRG for the projected two-point correlation function as well as 3D monopole and quadrupole, $\xi_0$ and $\xi_2$. The small-scale disagreement is mainly a result of noisy jackknife covariance,  which has 128 realizations for 44 data points, together with small error bars on the data, and is typical in DESI HOD fits \cite[cf. HOD fits for other DESI tracers in][]{Zhang26}. We already correct for noise in the jackknife covariance estimate following \cite{Mohammad22}. With small errors on the data, the fits are also challenging the HOD model. Additionally, fitting a sample with redshift evolution at a single snapshot and residual small-scale systematics can also contribute to the poor fits. The $\chi^2$ goodness of fit is 236/35. The resulting HOD parameters are shown in \cref{tab:hod_fits}. The masses $M_{\rm cut}$ and $M_1$ are in units of [$M_{\odot}/h$]. Because of the degeneracy between HOD parameters and gas profile parameters, the disagreement in the HOD fits here is absorbed in the gas profile fits later and we would still obtain realistic $P_{ge}(k)$. The imperfect HOD fits here are thus not concerning. We leave more careful HOD modeling and fitting to future work.

The fitting for the three BGS samples is similar and we show the figures in \cref{appx:BGS_HOD_fits}. The HOD parameters are shown in \cref{tab:hod_fits} together with the LRG values.

\begin{table*}
\centering
\caption{Best-fit HOD parameters for the four samples.}
\label{tab:hod_fits}
\setlength{\tabcolsep}{4pt}
\begin{tabular}{l c c c c c c c c c c}
\toprule
Sample & $\log_{10} M_{\rm cut}$ & $\log_{10} M_1$ & $\sigma$ & $\alpha$ & $\kappa$
       & $\alpha_{\rm c}$ & $\alpha_{\rm s}$ & $B_{\rm cent}$ & $B_{\rm sat}$ & $\chi^2/$dof \\
\midrule
LRG                      & $12.635$ & $13.700$ & $0.101$  & $1.063$ & $0.879$ & $0.262$ & $0.949$ & $-0.011$ & $-0.052$ & $236/35$ \\
BGS\_BRIGHT$-$21.35      & $12.509$ & $13.650$ & $0.148$  & $0.886$ & $2.090$ & $0.069$ & $0.837$ & $0.026$  & $-0.555$ & $294/35$ \\
BGS\_BRIGHT$-$20.2       & $12.052$ & $13.464$ & $0.0078$ & $1.068$ & $1.219$ & $0.195$ & $0.765$ & $0.118$  & $-0.879$ & 242/35      \\
BGS\_ANY\_LOGMSTAR$-$10.5 & $12.161$ & $13.538$ & $0.0219$ & $1.093$ & $1.056$ & $0.258$ & $0.766$ & $0.113$  & $-0.835$ & 247/35      \\
\bottomrule
\end{tabular}
\end{table*}

\subsection{Stacking estimator fit and $P_{ge}(k)$}\label{sec:stacking_fit_result}
\subsubsection{LRG}
\begin{figure}
    \centering
    \includegraphics[width=\linewidth]{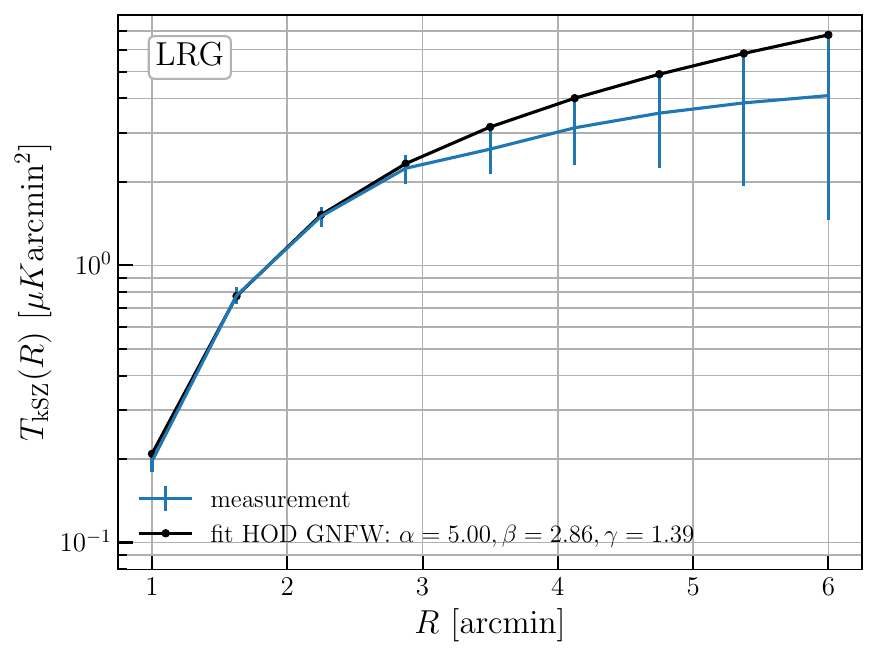}
    \caption{The best-fit stacking estimator for LRG. The HOD fitting and GNFW profile fitting procedures are described in \cref{sec:HOD} and in \cref{sec:gas_profile,sec:halo_model,sec:fitting_stacking_estimator}, respectively. The best-fit GNFW profile parameters are noted in the legend. The measurement is taken from the DR2 LRG stacking estimator measurement published in \cite{Qu26}.  }
    \label{fig:LRG_Tksz_R_fit}
\end{figure}

In this section, we show one of the most important results of our study. \cref{fig:LRG_Tksz_R_fit} shows the fit to the LRG stacking estimator measurement published in \cite{Qu26}. The best-fit gas profile parameters are listed in the legend and also in \cref{tab:gnfw_fits}. The $\chi^2$/dof is $9.8/4$. We construct an alternative inverse covariance for fit in this case, due to a large $\chi^2$ value in the initial fit. The original $\chi^2$/dof is $31.5/6$. This large $\chi^2$ is caused by the covariance matrix provided by \cite{Qu26} having near-singular directions\footnote{Having near-singular directions in the correlation matrix is a general issue in the block bootstrap covariance matrices constructed for the stacking estimator measurements (e.g. the correlation matrices of the DR2 BGS stacking estimator measurements by \cite{Hadzhiyska26} also have small eigenvalues). We only construct an alternative inverse covariance if the initial fits are not acceptable.}, as reflected by two small eigenvalues of the correlation matrix, with the smallest eigenvalue being $\sim 2.4\times10^{-4}$. A small eigenvalue here indicates that the corresponding eigenmode is weighted enormously in the inverse covariance, so a slight misfit along this eigenvector direction would result in a large $\chi^2$. Using eigendecomposition of the correlation matrix $\boldsymbol{\rho}$,  $\boldsymbol{\rho}=\mathbf{R}\ {\rm diag}(\boldsymbol{\lambda})\ \mathbf{R}^{T}$, where $\mathbf{R}$ is the matrix of the eigenvectors and $\boldsymbol{\lambda}$ is the array of eigenvalues, we construct the following alternative inverse covariance
\begin{equation}
    \mathbf{C}^{-1}_{\rm alt}={\rm diag}(\boldsymbol{\sigma}^{-1})\mathbf{R}\ {\rm diag}(\boldsymbol{\lambda}^{-1}_{\rm alt})\ \mathbf{R}^{T}{\rm diag}(\boldsymbol{\sigma}^{-1}),
\end{equation}
where $\boldsymbol{\sigma}$ is the square-root of the variance. In the alternative $\mathbf{C}^{-1}_{\rm alt}$, we replace $1/\lambda_i$ with 0 for the smallest eigenvalue(s). For example, for removing the smallest eigenvalue we change  $\boldsymbol{\lambda}^{-1}=[1/\lambda_0,1/\lambda_1,1/\lambda_2, ..., 1/\lambda_{N-1}]$, where eigenvalues $\lambda_n$ are in ascending order, to $\boldsymbol{\lambda}^{-1}_{\rm alt}=[0,1/\lambda_1,1/\lambda_2, ..., 1/\lambda_{N-1}]$.
Removing the smallest eigenvalue in the inverse covariance reduces the $\chi^2$, but it is still large, so we removed the two smallest eigenvalues and arrived at $\chi^2/{\rm dof}=9.8/4$. The parameters $\beta$ and $\gamma$ move by about $1.5\sigma$ from the initial fit to the one using the alternative inverse covariance. The $\alpha$ parameter is poorly constrained in this fit. We set the prior for $\alpha$ up to 5, so the fit hits the boundary. We find that setting the prior to higher values imposes negligible impact on $\beta$ and $\gamma$ fits and the $\chi^2$ goodness of fit.

\begin{figure}
    \centering
    \includegraphics[width=\linewidth]{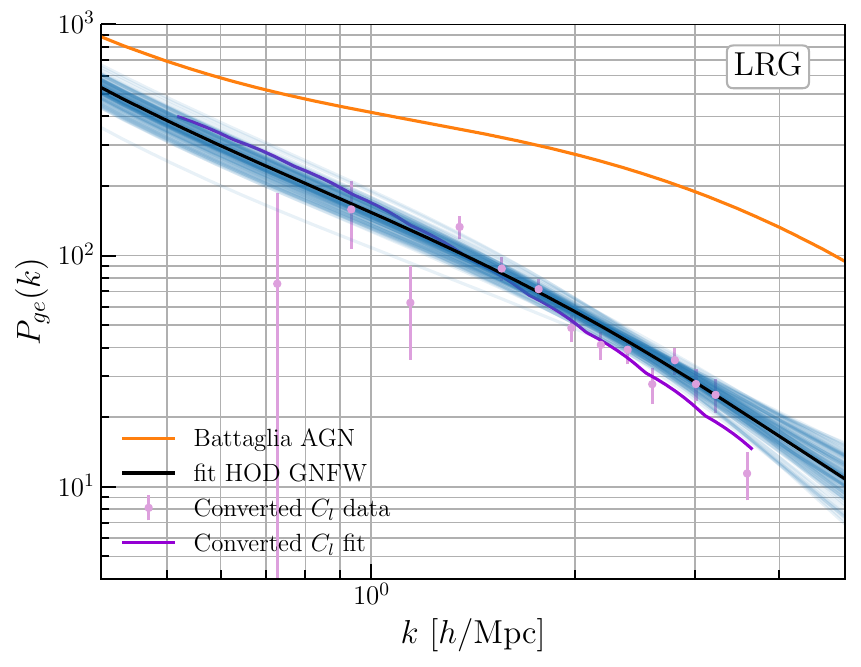}
    \caption{The $P_{ge}(k)$ measurement obtained from fitting the stacking estimator using a GNFW gas profile (black line). Along with the best fit $P_{ge}(k)$, we also show uncertainty obtained from fitting to 100 random draws of the stacking estimator in light blue lines. Also shown in this figure are the $P_{ge}(k)$ assuming the Battaglia AGN profile (orange line) and $P_{ge}(k)$ converted from $C_{\ell}^{\pi T}$ measurement (light purple data points) and from fit to these $C_{\ell}^{\pi T}$ data points (dark purple line) published in \cite{Qu26}.  }
    \label{fig:LRG_Pge_combo}
\end{figure}

In \cref{fig:LRG_Pge_combo} we show the $P_{ge}(k)$ we obtain from this fit to the stacking estimator. We show the $k$ range that is covered by the LRG redshift range, and that is used in our subsequent $\fnl$ measurement, i.e. rough $k$ range corresponding to $0.4<z<1.1$ for LRG and $1500<\ell<8000$ for the filter $F_{\ell}$ range. The black line corresponds to the fit to the mean stacking estimator measurement. The light blue lines are from fitting to 100 draws of the stacking estimator using the covariance matrix, as described in \cref{sec:fitting_stacking_estimator}. These form the uncertainty band around the mean $P_{ge}(k)$. We also show two other cases for comparison. 

One comparison is a harmonic space measurement of $C_{\ell}^{\pi T}$ from \cite{Qu26}. We convert their data points and their fitting curve to $P_{ge}(k)$ at the same effective redshift we use (shown as light purple data points and dark purple fitting curve), i.e. $k_{\rm eff}=(\ell+1/2)/\chi_{\rm eff}$, via
\begin{equation}\label{eq:Cl_to_Pge}
    P_{ge,\rm converted}(k)=-\frac{C_{\ell,\rm measurement}^{\pi T}}{Kr v_{\rm rms}^{\rm  true}v_{\rm rms}^{\rm rec}T_{\rm CMB}B_{\ell}},
\end{equation}
where $K$ is the kernel integration for the optical depth radial kernel
\begin{equation}
    W_{\tau}(z)=\sigma_T (1+z)^2 \bar{n}_e
\end{equation}
and the galaxy radial kernel
\begin{equation}
    W_{g}(z)=\frac{\bar{n}_{3D}(z)}{\bar{n}_{2D}},
\end{equation}
and consequently
\begin{equation}\label{eq:K_kernel}
\begin{aligned}
    K&=\int\frac{d\chi}{dz}W_{\tau}(z) W_{g}(z) dz\\
    &=\frac{\sigma_{T}\bar{n}_{e,\rm comoving}}{\bar{n}_{2D}}\int \frac{d\chi}{dz}(1+z)^2 \bar{n}_{3D}(z) dz.
\end{aligned}
\end{equation}
Here, $\bar{n}_{e,\rm comoving}$ is the comoving mean ionized electron number density, which is $\sim 2.2\times10^{-7}\ {\rm cm}^{-3}$ ($\bar{n}_{e,\rm comoving}$ corresponds to $n_{e,0}x_e(z)$ in \cref{eq:optical_depth_kernel} where $x_e(z)\approx1$). We note that the $\bar{n}_e$ in our fit for the stacking estimator using \cref{eq:T_ksz_FS} is the physical electron number density, $\bar{n}_{e}=\bar{n}_{e,\rm comoving}(1+z)^3$. $\sigma_T$ is the Thomson scattering cross-section, $\sim6.6524\times10^{-25}\ {\rm cm}^2$.  We note that in the above, we drop the attenuation factor $e^{-\tau(z)}$ because $\tau\ll1$ in groups and clusters.  In the integrand, $d\chi/dz=ch/H(z)$ (multiplying by $h$ because we use comoving distance in units of [Mpc/$h$] in this work). In the denominator, $\bar{n}_{2D}$ is the 2D mean number density of the galaxy sample, which is obtained by integrating the 3D number density, i.e. $\bar{n}_{2D}=\int dz (d\chi/dz) \chi^2 \bar{n}_{3D}(z)$. In \cref{eq:Cl_to_Pge}, $B_{\ell}$ is the CMB beam. To be consistent, we use the same modeled CMB beam as in fitting the stacking estimator as described in \cref{eq:B_ell}. Because the $C_{\ell}^{\pi T}$ measurement in \cite{Qu26} is a beam-convolved measurement, we divide the measurement by the CMB beam here to compare to our $P_{ge}(k)$ estimate.  We divide $C_{\ell,\rm measurement}^{\pi T}$ by $T_{\rm CMB}$ because the measurement is in $T_{\rm CMB}$ units. Ref.~\cite{Qu26} displays the $C_{\ell,\rm measurement}^{\pi T}$ as a positive quantity, so that absorbs the minus sign. For the true (1D) velocity dispersion, $v_{\rm rms}^{\rm true}$, we estimate it with linear velocity by
\begin{equation}
    v_{\rm rms}^{\rm true}\approx\ v_{\rm rms,1D,\rm lin}=aHf\sqrt{\frac{1}{6\pi^2}\int_{0}^{\infty}P_{\rm lin}(k) dk},
\end{equation}
where $a$ is the scale factor, $H$ is the Hubble parameter, and $f$ is the growth rate, and they are all evaluated at the effective redshift of interest. For LRG with $z_{\rm eff}=0.794$, we obtain $v_{\rm rms}^{\rm true}=287$ km/s. For the rest of constants, we use the same as what were used in \cite{Qu26}; namely, the velocity reconstruction cross-correlation coefficient (expressed in \cref{eq:r}) is $r=0.65$, and the RMS reconstructed velocity is $v_{\rm rms}^{\rm rec}=233$ km/s. The $v_{\rm rms}^{\rm true}$ and $v_{\rm rms}^{\rm rec}$ used to obtain the converted $P_{ge}(k)$ are in units of speed of light (e.g. $v_{\rm rms}^{\rm true}=287/(3\times 10^5)$) given the units of the $C_{\ell}^{\pi T}$ measurements. The $v_{\rm rms}^{\rm true}$ used to fit the stacking estimator is in [km/s]; note that there is a speed of light in the denominator in \cref{eq:T_ksz_FS}.

Comparing our estimated $P_{ge}(k)$ and the converted $P_{ge}(k)$ from measured $C_\ell^{\pi T}$, our $P_{ge}(k)$ shows good agreement with the converted data points. The dark purple fitting curve has a slightly steeper tilt, which can be driven by their covariance estimate.  In \cite{Qu26} Figure 16, they show a comparison of the stacking estimator converted from $C_{\ell}^{\pi T}$ measurement with the direct stacking estimator measurement. That comparison also shows good agreement, although that conversion involves a rescaling. Both these comparisons show good agreement. 

The second comparison we show in \cref{fig:LRG_Pge_combo} is a $P_{ge}(k)$ estimate with the Battaglia AGN profile\footnote{\cite{Battaglia16} explored three subgrid physics models; the ``AGN'' label stands for the model adding AGN feedback to the radiative cooling model.} \cite{Battaglia16} for the electron distribution and an HOD framework with abundance matching for the galaxy part, and a halo model. 
The original forecast and the past analyses with DESI and ACT data, including \cite{Chaussidon26} and \cite{Hotinli2025}, used this approach. The procedure was realized with the \texttt{hmvec} package\footnote{\url{https://github.com/simonsobs/hmvec}}. We describe in detail the Battaglia AGN profile and the HOD model as implemented in \texttt{hmvec} in \cref{appx:hmvec}.
In that approach, the HOD parameters are not tuned to match real galaxy clustering, unlike what we do in this work. However, the impact of galaxy distribution on $P_{ge}(k)$ is smaller than what the gas profile does, because the galaxy distribution is better constrained. So we label the previous approach to obtain $P_{ge}(k)$ as ``Battaglia AGN'' for simplicity.

From \cref{fig:LRG_Pge_combo}, the Battaglia AGN profile is clearly not a faithful representation of the feedback in reality. The $P_{ge}(k)$ from the Battaglia AGN profile deviates from reality in both amplitude and shape, showing a much weaker feedback in general. We study the impact of this gas profile assumption on the $\fnl$ measurement in later sections. 

The black line is what we use as the realistic version of the $P_{ge}^{\rm fid}$ to compute the filter for kSZ velocity reconstruction later. We note that the filter does not carry uncertainty in the best-fit $P_{ge}$ we present here. The stacking estimator measurements have a systematic uncertainty at $\sim 10\%$ level from estimating the cross-correlation coefficient $r$ that affects the stacking measurement amplitude, which we do not take into account. Both of these can be considered in the future when $\fnl$ measurement precision increases.

\begin{figure}
    \centering
    \includegraphics[width=\linewidth]{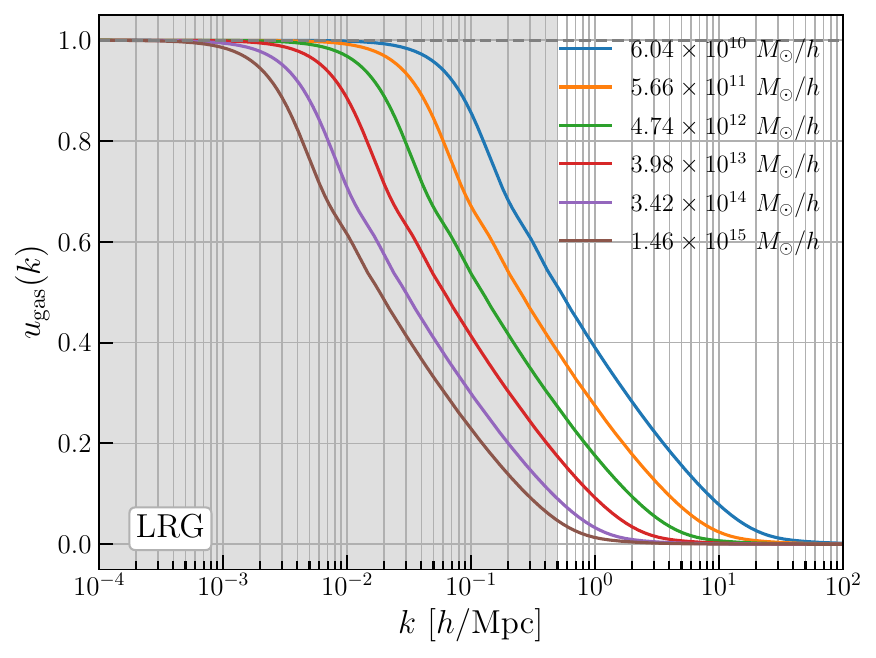}
    \caption{The best-fit GNFW gas profile in Fourier space for a series of halo masses for LRG. The large scales, roughly $k<0.5 \ h$/Mpc, are grayed out because they are neither constrained nor used in this study. The profile starts to drop on large scales, suggesting strong feedback in LRG.   }
    \label{fig:LRG_u_of_k}
\end{figure}

In \cref{fig:LRG_u_of_k}, we show the Fourier space gas profile for the best-fit GNFW profile as a function of halo mass in a range between $\sim 6.0\times 10^{10}-1.5\times 10^{15} M_{\odot}/h$. We show this figure as further evidence of strong feedback in LRG. The large scales, roughly $k<0.5\ h$/Mpc, are grayed out because they are neither constrained nor used in our study. We nevertheless present the profile at this scale, because this supports the strong feedback we measure. In this figure, the profile starts at 1 on large scales, and it needs to start dropping on substantially large scales so that the small-scale values are low. This reflects that gas is pushed to large distance. Together with the fact that on smaller scales the $u(k)$ values are low, these curves suggest strong feedback.

\subsubsection{BGS}
\begin{figure}
    \centering
    \includegraphics[width=\linewidth]{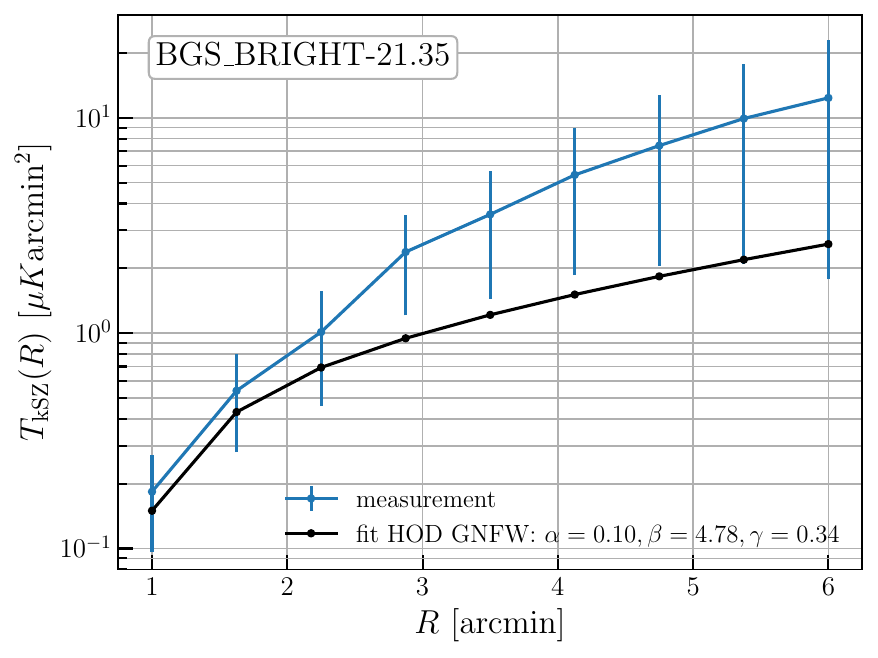}
    \includegraphics[width=\linewidth]{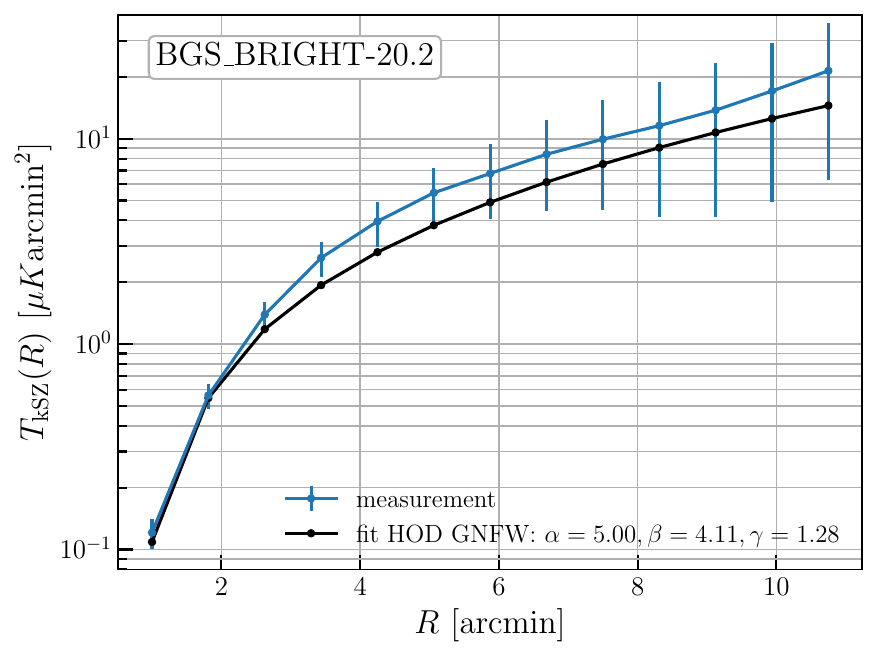}
    \includegraphics[width=\linewidth]{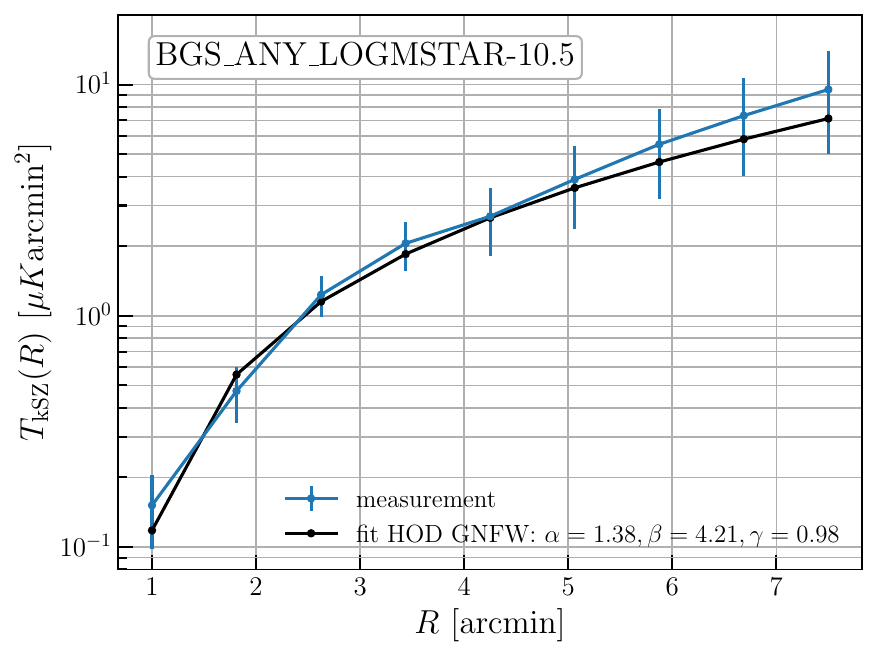}
    \caption{Fits to the stacking estimator for the three BGS samples, \bgsbrightbao (top), \bgsbright (middle), and \bgslogmstar (bottom). The best-fit GNFW profile parameters are included in the legend in each panel. The measurements are taken from \cite{Ried25}, using DR1 \texttt{BGS\_BRIGHT-21.5} for DR2 \bgsbrightbao, from \cite{Hadzhiyska26} for \bgsbright, and from \cite{Hadzhiyska2025b} for \bgslogmstar. }
    \label{fig:BGS_Tksz_R_fit}
\end{figure}

We next show stacking estimator fitting results for the three BGS samples. \cref{fig:BGS_Tksz_R_fit} shows three fits to the stacking estimator measurements for \bgsbrightbao, \bgsbright, and \bgslogmstar, in the upper, middle, and lower panels, respectively. The GNFW profile parameters are reported in the plot legends and in \cref{tab:gnfw_fits}. The $\chi^2$ values are considerably better than that for the LRG fit. For \bgsbrightbao, the $\chi^2$ is reasonable, but visually the best-fit curve is consistently on the low side of the measurement or 1$\sigma$ below the mean value. This is because in real space, these measurements at different $R$ are highly correlated, so they can fluctuate together.  The $\beta$ parameter in the GNFW profile measures the steepness of the outer slope, which directly translates to the strength of feedback. In comparison, \bgsbright and \bgslogmstar have similar level of feedback strength. \bgsbrightbao has somewhat weaker feedback than the other two BGS samples.

\begin{figure*}
    \centering
    \includegraphics[width=0.48\linewidth]{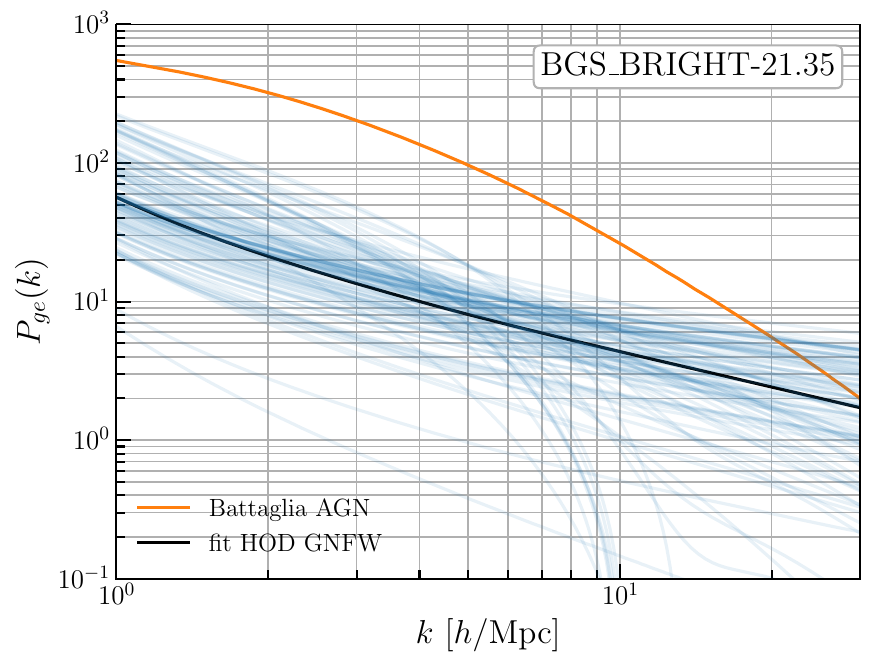}
    \includegraphics[width=0.48\linewidth]{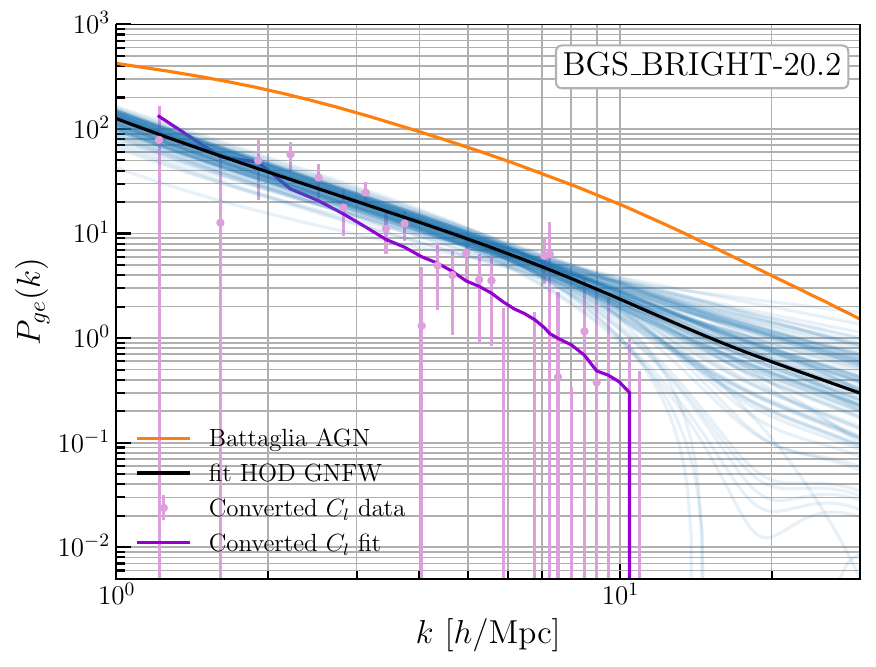}
    \includegraphics[width=0.48\linewidth]{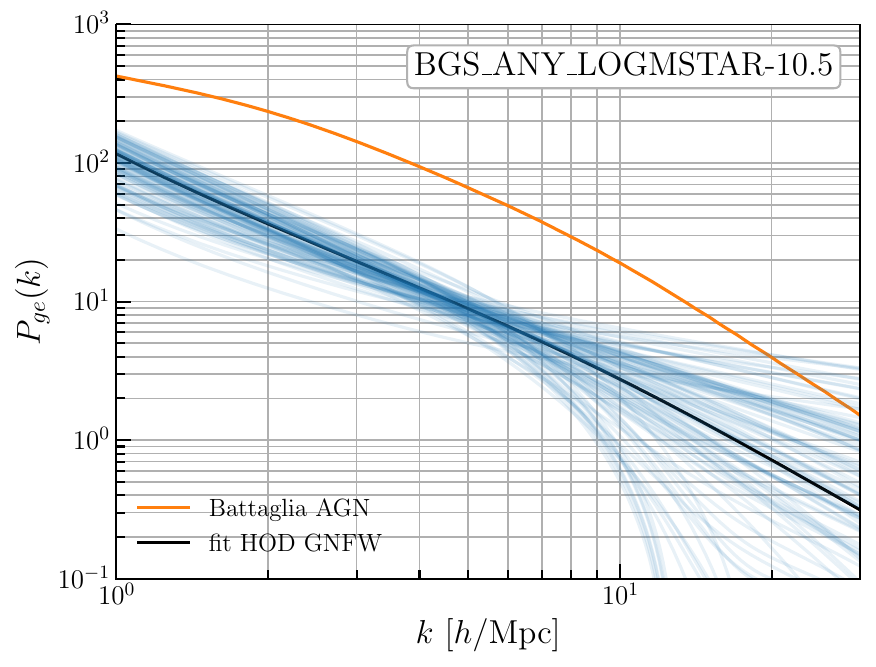}
    \includegraphics[width=0.48\linewidth]{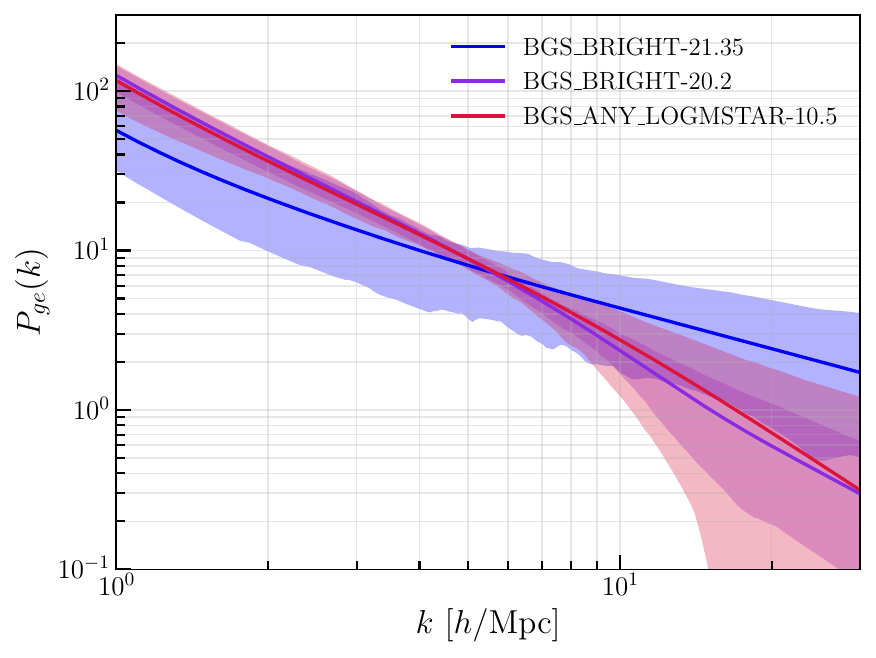}
    \caption{The $P_{ge}(k)$ measurement obtained from fitting the GNFW profile to the stacking estimator measurement (black line) for \bgsbrightbao (upper left), \bgsbright (upper right), and \bgslogmstar (lower left). We show uncertainty in light blue lines. These are obtained by fitting 100 draws of the stacking estimator. Also shown in the figure for comparison are $P_{ge}(k)$ estimate for the Battaglia AGN profile (orange), and if available, $P_{ge}(k)$ converted from the harmonic space cross-power measurement of $C_{\ell}^{\tau g}$ (light purple data points and dark purple fitting curve). The harmonic space measurements are only available for the \bgsbright\ sample in this case, published in \cite{Hadzhiyska26}. On the lower right, we show the comparison of the three using the best fits together with the corresponding uncertainties shown as 16th-84th percentile from 100 realizations of random draws in the lighter colors. \bgsbright and \bgslogmstar have similar $P_{ge}(k)$, suggesting the two samples share a large fraction of the same objects and overall have the same level of feedback. However, \bgsbrightbao has a different shape than the other two BGS samples and shows a trend of weaker feedback than the other two.}
    \label{fig:BGS_Pge_combo}
\end{figure*}

\cref{fig:BGS_Pge_combo} shows the best fit $P_{ge}(k)$ together with uncertainty generated with fitting random draws of the stacking estimator. For \bgsbright, \cite{Hadzhiyska26} provides the harmonic space measurement, so we convert that measurement to $P_{ge}(k)$ for comparison. Different from the LRG feedback measurement from \cite{Qu26}, which is in $C_{\ell}^{\pi T}$, the \bgsbright harmonic space measurement is in $C_{\ell}^{\tau g}$, which is related to $C_{\ell}^{\pi T}$ by
\begin{equation}
    C_{\ell}^{\pi T}\simeq-rv_{\rm rms}^{\rm true} v_{\rm rms}^{\rm rec}C_{\ell}^{\tau g}.
\end{equation}
So, converting to $P_{ge}(k)$ only involves dividing out the $K$ kernel, as described in \cref{eq:K_kernel}, and the CMB beam, as described in \cref{eq:B_ell}. These converted $P_{ge}(k)$ data points and fitting curve are shown in purple. Our estimate of $P_{ge}(k)$ is in good agreement with those converted from harmonic space measurement. A few $C_{\ell}^{\tau g}$ converted data points appear to be negative with long error bars on log scale. These data points in the absolute values are close to our measured $P_{ge}(k)$. 

For each BGS case, we use the covariance matrix published together with the measurements, except for \bgsbrightbao (note we use the DR1 \texttt{BGS\_BRIGHT-21.5} stacking measurement), for which we use the correlation matrix for DR1 LRG and the BGS measurement uncertainty, because the BGS covariance is unavailable. \cite{Ried25} states that all of their covariance matrices look similar. Evidently, the uncertainty band is wider for \bgsbrightbao. This is because the DR1 stacking measurement has a lower signal-to-noise. As shown in the top panel of \cref{fig:BGS_Tksz_R_fit}, the per-bin signal-to-noise is barely above 1. This leads to the large uncertainty in measured $P_{ge}(k)$ for the \bgsbrightbao sample. 

To compare $P_{ge}(k)$ from the three BGS samples side by side, we plot them together in the lower right panel of \cref{fig:BGS_Pge_combo}. These three samples have about the same effective redshift, so we can compare them directly. \bgsbright and \bgslogmstar $P_{ge}(k)$ are close, suggesting the two samples share a large fraction of the same objects. The \bgsbrightbao $P_{ge}(k)$ has a visibly different shape than the other two samples, and it is less suppressed, suggesting weaker feedback than the other two samples. This is reasonable given that the higher absolute magnitude cut at $M_r<-21.35$ retains the galaxies associated with higher mass halos, which in general have weaker feedback due to the larger gravitational potential. \bgsbright includes all of \bgsbrightbao objects but also has more lower-mass objects, which weigh more towards stronger feedback.

\begin{table*}
\centering
\caption{Best-fit GNFW gas-profile parameters
($\rho \propto x^{-\gamma}[1+x^{\alpha}]^{-(\beta-\gamma)/\alpha}$)
from fitting the stacked $T_{\rm kSZ}(R)$ for each sample.
Central values are the best fit to the data; errors are the $16$/$84$th-percentile
widths, i.e. +(84th-median)/-(median-16th), from 100 covariance realizations. $\alpha$ is poorly constrained here; entries marked $^\dagger$ lie on the prior bound
($\alpha\in[0.1,5]$) and should be read as unconstrained. We verified in LRG that
$\beta,\gamma$ are insensitive to the $\alpha$ treatment.}
\label{tab:gnfw_fits}
\begin{tabular}{l c c c c}
\toprule
Sample & $\alpha$ & $\beta$ & $\gamma$ & $\chi^2/\mathrm{dof}$ \\
\midrule
LRG                       & $5.00^{\dagger}$                & $2.86^{+0.07}_{-0.05}$ & $1.39^{+0.19}_{-0.18}$ & $9.5/4$ \\
BGS\_BRIGHT$-$21.35       & $0.10^{\dagger}{}^{+0.54}$      & $4.78^{+1.42}_{-0.75}$ & $0.34^{+0.95}_{-1.40}$ & $6.7/6$ \\
BGS\_BRIGHT$-$20.2        & $5.00^{\dagger}{}_{-0.02}$      & $4.11^{+0.89}_{-0.58}$ & $1.28^{+0.47}_{-0.74}$ & $18.6/10$ \\
BGS\_ANY\_LOGMSTAR$-$10.5 & $1.38^{+3.89\dagger}_{-0.86}$          & $4.21^{+0.84}_{-0.35}$ & $0.98^{+0.30}_{-0.95}$ & $2.6/6$ \\
\bottomrule
\end{tabular}
\end{table*}
\section{$\fnl$ and $b_v$ measurements}\label{sec:fnl_bv_measurements}

We present our main results in this section. Once we obtain a realistic $P_{ge}^{\rm fid}(k)$ and $P_{gg}^{\rm fid}(k)$, we can construct a realistic filter. With the realistic filter, we can perform the $\fnl$ and $b_v$ measurements as described in \cref{sec:fnl_pipeline}.

\subsection{Filter changes}
We first show the filter difference comparing the realistic $P_{ge}(k)$ and $P_{gg}(k)$ and Battaglia AGN + abundance matching HOD $P_{ge}(k)$ and $P_{gg}(k)$. The filter expression is in \cref{eq:Fl}. \cref{fig:LRG_BGS_Fl} upper left panel shows the two cases in 90 GHz and 150 GHz channels for LRG. There are clearly both amplitude and shape differences. The shape difference is what matters for $\fnl$ constraints. The lower panel shows the ratio between the two. The shape difference is reflected in the slope change. There is a factor of 4 change in the ratio in the scale we consider, suggesting a significant shape change.

The remaining panels in \cref{fig:LRG_BGS_Fl} show the filter comparisons for the three BGS samples. In these samples, the realistic case filters do not always have a lower amplitude than the Battaglia AGN case. In terms of shape changes, similar to LRG, BGS samples also have significant changes in the filter shape, but around a factor 2 or lower, as shown in the lower panels of the three plots.

\subsection{Fitting setup}
With the updated filters, we construct $\mathcal{O}(2000)$ surrogate fields for each Galactic cap and perform $\fnl$ and $b_v$ measurements. We set the $k$ bins to cover the fundamental frequency in both LRG and BGS cases for $P^{gv}_{\ell=1}$ fits. For LRG, we have $k\in [0.002,0.102]\ h$/Mpc with $\Delta k=0.002\ h$/Mpc for $k<0.015\ h$/Mpc and $\Delta k =0.004\ h$/Mpc for $k>0.015\ h$/Mpc (rebinning for $k>0.015\ h$/Mpc). For BGS, we have $k\in [0.004,0.100]\ h$/Mpc with $\Delta k=0.004\ h$/Mpc without rebinning.

There are a few parameters that are fixed when fitting $P^{gv}_{\ell=1}$: $b_1$, $s_n$, $\Sigma_s$,$b_{\rm fg}^{90}$, $b_{\rm}^{150}$, $s_{nv}^{90}$, $s_{nv}^{150}$, and $s_{nv}^{90\times150}$. We fix $\fnl=0$ and $\Sigma_s=0$ and fit for $b_1$ and $s_n$ using monopole $P_{gg}$ in the $k$ range of $[0.010,0.100]\ h$/Mpc with $\Delta k=0.002\ h$/Mpc for LRG and in the $k$ range of $[0.013,0.096]\ h$/Mpc with $\Delta k=0.004\ h$/Mpc for BGS. The galaxy bias, shot noise, and FoG damping are degenerate in the monopole galaxy auto-power spectrum, but we find that $\chi^2$ is lower with a lower $(s_n,\Sigma_s)$ combination, which validates fixing $\Sigma_s=0$ for fitting $P^{gv}_{\ell=1}$ for $\fnl$. For the (realistic+cross-boundary pair) case, we refit for $b_1$ and $s_n$, because the galaxy sample is larger. The Battaglia AGN case uses the same $b_1$ and $s_n$ as fitted for the realistic case. 

We then fit foreground parameters and reconstruction noise rescaling parameters as described in \cref{sec:surr}.  We fit foregrounds using the monopole $P^{gv}_{\ell=0}$. The $k$ range is the same as for $P^{gv}_{\ell=1}$ fits, although we do not rebin LRG in this case. Finally, we fit for velocity reconstruction noise terms using $P_{\ell=1,\ell=1}^{vv}$, in the $k$ range $[0.002,0.073]\ h$/Mpc with $\Delta k=0.002\ h$/Mpc for LRG and $[0.004,0.050]\ h$/Mpc with $\Delta k =0.004\ h$/Mpc for BGS. The velocity field is in principle identical for the realistic and (realistic + cross-boundary pairs) cases, but the latter is embedded in a larger box and different box sizes (with the same cell size) cause slightly different discrete Fourier modes being averaged in each $k$ bin. The effect is larger at low $k$. We therefore refit reconstruction noise terms for the (realistic + cross-boundary pairs) case. The mean values of the MCMC fitting results for these parameters are summarized in \cref{tab:pgv_fixed_params}. These fitted parameters together with $\Sigma_s=0$ are fixed for fitting $\fnl$ and $b_v$ using $P^{gv}_{\ell=1}$. $s_{nv}^{90\times150}$ only enters the $90\times150$ cross-covariance.

\begin{table*}
\centering
\caption{Fixed parameters used in the $P^{gv}_{\ell=1}$ fit, by sample and filter case.
$s_{nv}^{90\times150}$ enters only the $90\times150$ cross-covariance.}
\label{tab:pgv_fixed_params}
\setlength{\tabcolsep}{4pt}
\renewcommand\cellalign{c}
\begin{tabular}{l ccc ccc cc cc}
\toprule
 & \multicolumn{3}{c}{LRG} & \multicolumn{3}{c}{BGS\_BRIGHT$-$21.35}
 & \multicolumn{2}{c}{BGS\_BRIGHT$-$20.2} & \multicolumn{2}{c}{LOGMSTAR$-$10.5} \\
\cmidrule(lr){2-4}\cmidrule(lr){5-7}\cmidrule(lr){8-9}\cmidrule(lr){10-11}
Parameter
 & \makecell{Battaglia\\AGN} & \makecell{Realistic} & \makecell{Realistic\\$+$ cross-\\boundary}
 & \makecell{Battaglia\\AGN} & \makecell{Realistic} & \makecell{Realistic\\$+$ cross-\\boundary}
 & \makecell{Battaglia\\AGN} & \makecell{Realistic}
 & \makecell{Battaglia\\AGN} & \makecell{Realistic} \\
\midrule
$b_1$               & $2.09$    & $2.09$    & $2.08$    & $1.48$     & $1.48$   & $1.50$   & $1.34$    & $1.34$   & $1.33$   & $1.33$ \\
$s_n$               & $1.02$    & $1.02$    & $1.02$    & $1.09$     & $1.09$   & $1.07$   & $1.08$    & $1.08$   & $1.11$   & $1.11$ \\
$b_{\rm fg}^{90}$   & $0.00193$ & $0.00933$ & $0.00932$ & $0.00115$  & $0.0132$ & $0.0136$ & $0.00128$ & $0.00978$& $0.00111$& $0.00849$ \\
$b_{\rm fg}^{150}$  & $0.00117$ & $0.00561$ & $0.00570$ & $0.000814$ & $0.00967$& $0.00941$& $0.00087$ & $0.00650$& $0.000725$& $0.00555$ \\
$s_{nv}^{90}$       & $1.12$    & $1.14$    & $1.12$    & $1.25$     & $1.22$   & $1.20$   & $1.23$    & $1.25$   & $1.16$   & $1.17$ \\
$s_{nv}^{150}$      & $1.09$    & $1.09$    & $1.06$    & $1.14$     & $1.14$   & $1.11$   & $1.14$    & $1.14$   & $1.10$   & $1.11$ \\
$s_{nv}^{90\times150}$ & $1.28$ & $1.22$    & $1.19$    & $1.38$     & $1.40$   & $1.38$   & $1.36$    & $1.35$   & $1.28$   & $1.26$ \\
\bottomrule
\end{tabular}
\end{table*}

\subsection{$b_v$ measurements}
As introduced in \cref{sec:bv_stack_consistency}, one can turn the stacking estimator also into a ratio with respect to a gas profile assumption and compare to $b_v$ with scale dependence removed. This comparison assesses whether the $b_v$ measurement and the stacking estimator measurement of the same sample are consistent.
The upper left panel of \cref{fig:T_ksz_R_ratio_or_bv_LRG_BGS} shows the comparison between $T_{\rm kSZ}(R)$ ratio, $b_{T_{\rm kSZ}}(R)$, and $b_v$ for LRG for both the Battaglia AGN profile case and the realistic profile case.
This plot shows that for the Battaglia AGN profile and the abundance matching prescription for galaxies, both measurements give a ratio of $\sim 0.22$, showing consistency between real-space measurement and Fourier-space measurement. The value of $\sim0.22$, being $\sim 4\times$ lower than 1, indicates that there is much stronger feedback in reality than what the Battaglia AGN model assumes. For the realistic case, we expect both ratios to be close to 1. $b_{T_{\rm kSZ}}(R)$ and $b_v$ are consistent with each other and the $T_{\rm kSZ}(R)$ ratio is consistent with 1. This shows that our fitted $P_{ge}(k)$ is a faithful fit to the $T_{\rm kSZ}(R)$ measurement.

The rest of the panels in \cref{fig:T_ksz_R_ratio_or_bv_LRG_BGS} show $b_{T_{\rm kSZ}}(R)$ and $b_v$ comparisons for the three BGS samples. The $b_v$ measurements are consistent with $T_{\rm kSZ}(R)$ ratio. The $T_{\rm kSZ}(R)$ ratio measurements for the realistic profile case are all consistent with 1. This is also true for $b_v$, except that in the realistic \bgsbrightbao case, $b_v^{150}$ is about 1.6$\sigma$ higher than 1. There could be multiple causes for this, including a biased estimate of the galaxy field reconstructed velocity used to measure the stacking estimator. We discuss possibilities in detail in \cref{sec:bv>1}, but we note that this is not a significant discrepancy and can well be due to simply fluctuations in the two measurements. In general, the fitted $P_{ge}(k)$ against the stacking estimators are faithful fits.  In comparison, $T_{\rm kSZ}(R)$ ratio under the Battaglia AGN profile is consistently about $6\times$ lower than the realistic profile case, suggesting the Battaglia AGN profile describes a much weaker feedback than reality. 
The three BGS samples all show lower $b_v$ and $b_{T_{\rm kSZ}}(R)$ than LRG under the Battaglia AGN profile assumption, suggesting the impact on $\fnl$ measurements is more for BGS than for LRG.

\subsection{$\fnl$ measurements}\label{sec:fnl_measurements}
\cref{fig:LRG_Pgv} shows our data vector $P^{gv}_{\ell=1}$ for LRG, comparing using the Battaglia AGN profile and using the realistic profile for $P_{ge}^{\rm fid}(k)$ in the pipeline. Together for comparison, we also show a case where we include cross-boundary pairs in the analysis, (realistic + cross-boundary pairs). The four panels are $P^{gv}_{\ell=1}$ data vectors for NGC and SGC and for 90 GHz and 150 GHz channels. As mentioned in \cref{sec:fnl_pipeline}, fitting is done for all four data vectors and then four likelihoods are combined to produce fit for $\fnl$, $b_v^{90}$, $b_{v}^{150}$ and $\Sigma_v$. The Battaglia AGN case is rescaled by the $b_v$ ratio; the amplitude difference is not shown, since it does not affect the $\fnl$ fit. In all four panels, realistic (shown in black) and Battaglia AGN (shown in orange) cases have close power spectrum shapes. The (realistic + cross-boundary pairs) (shown in blue) has visible differences in shape from the other two. In the lower panel, we show the differences in more detail by taking the difference between realistic and Battaglia AGN (in black) and between (realistic + cross-boundary pairs) and Battaglia AGN (in blue). We see that in the realistic vs Battaglia AGN comparison, the offsets are small and coherent, and mostly within $\sim20\%$. In the (realistic + cross-boundary pairs) vs Battaglia AGN comparison, there are larger and less correlated offsets caused by adding more galaxies, and some of these offsets are in the 20\%-50\% range. These differences foreshadow the differences in the $\fnl$ fits. We show the power spectrum comparison for BGS in \cref{appx:BGS_Pgv}. They are qualitatively similar to LRG.

\begin{figure*}
    \centering
    \includegraphics[width=0.49\linewidth]{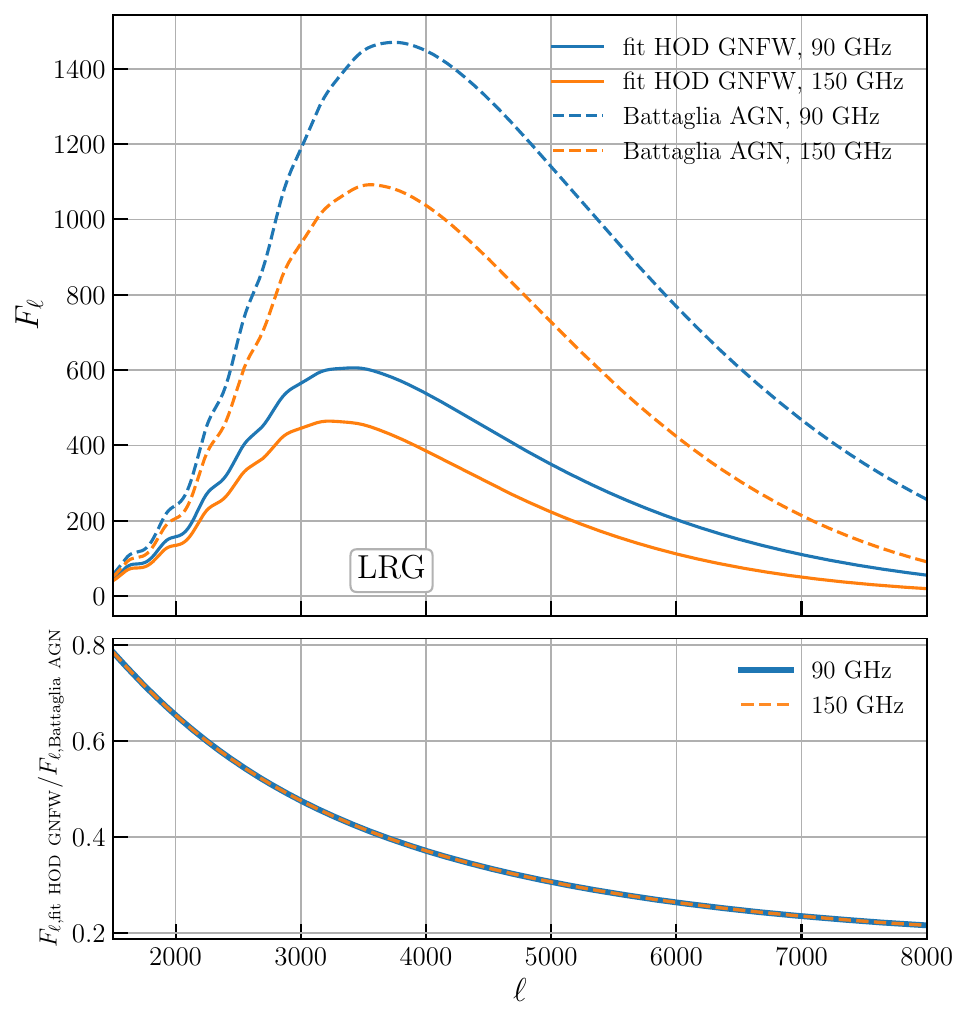}
    \includegraphics[width=0.49\linewidth]{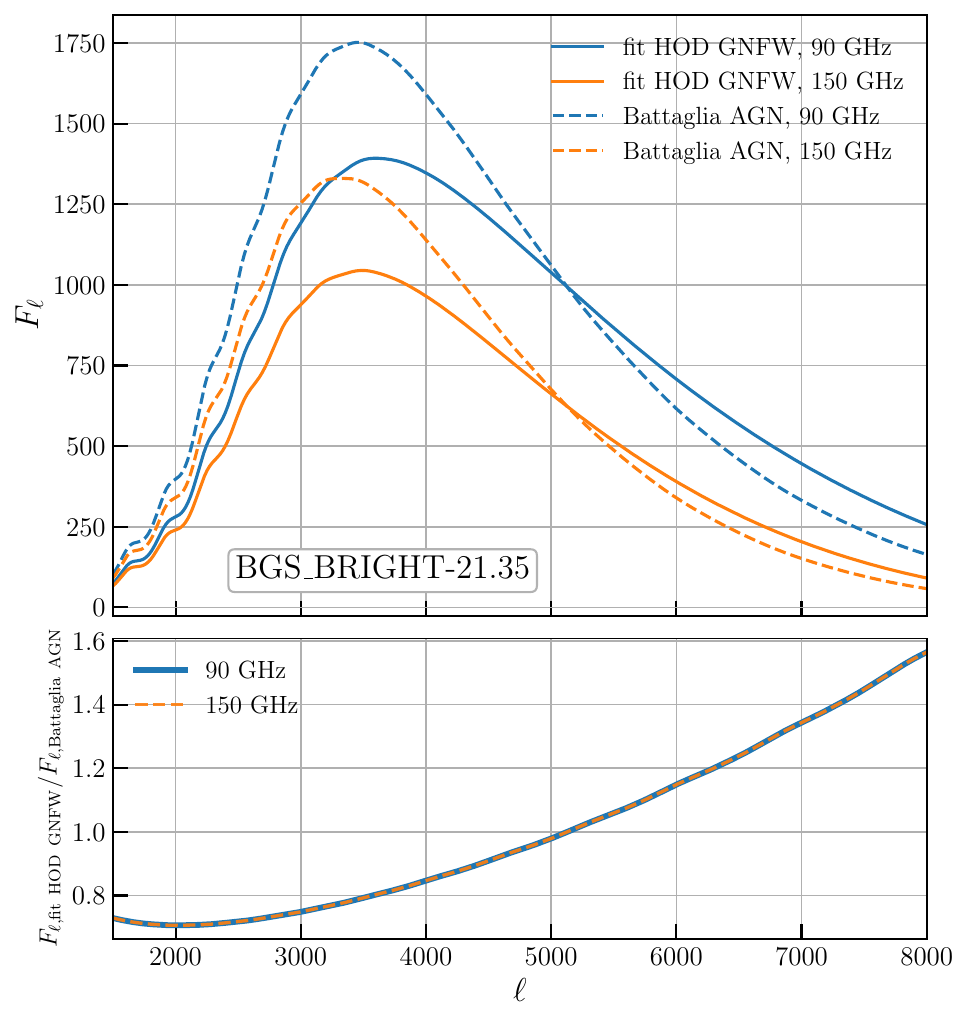}
    \includegraphics[width=0.49\linewidth]{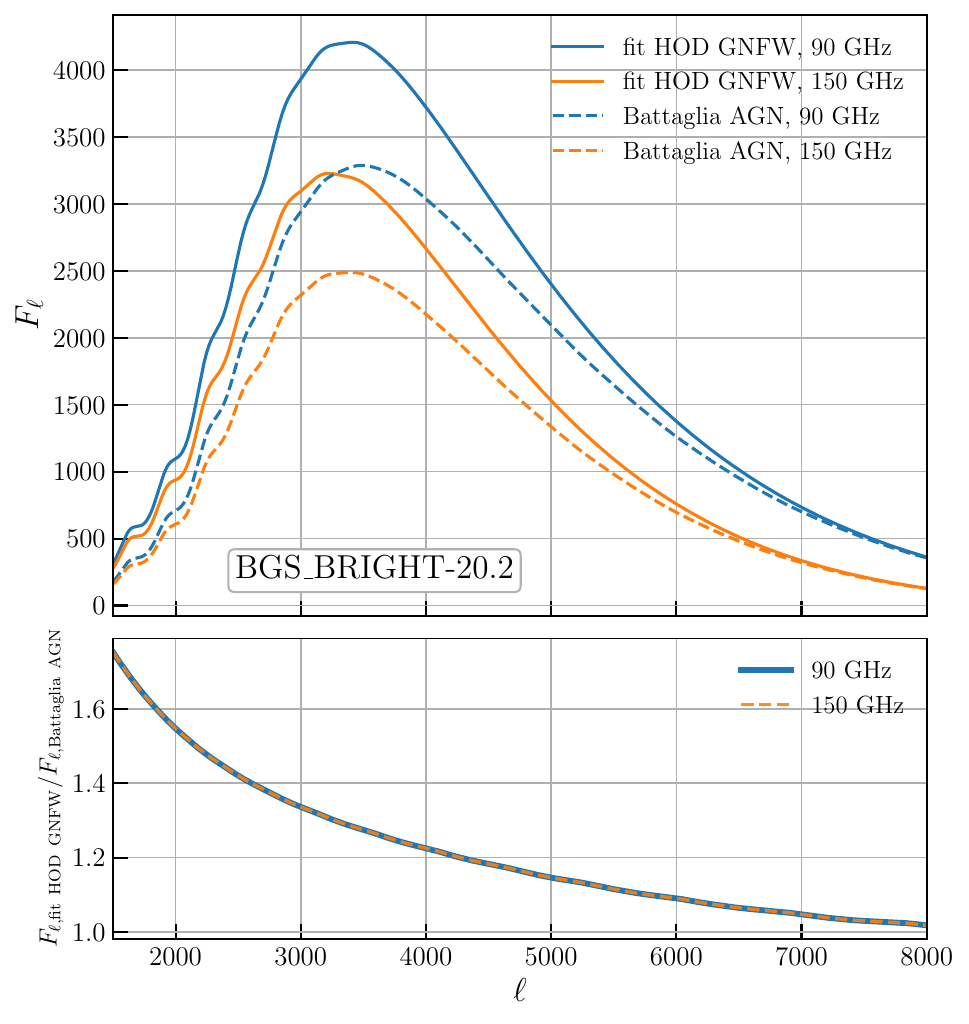}
    \includegraphics[width=0.49\linewidth]{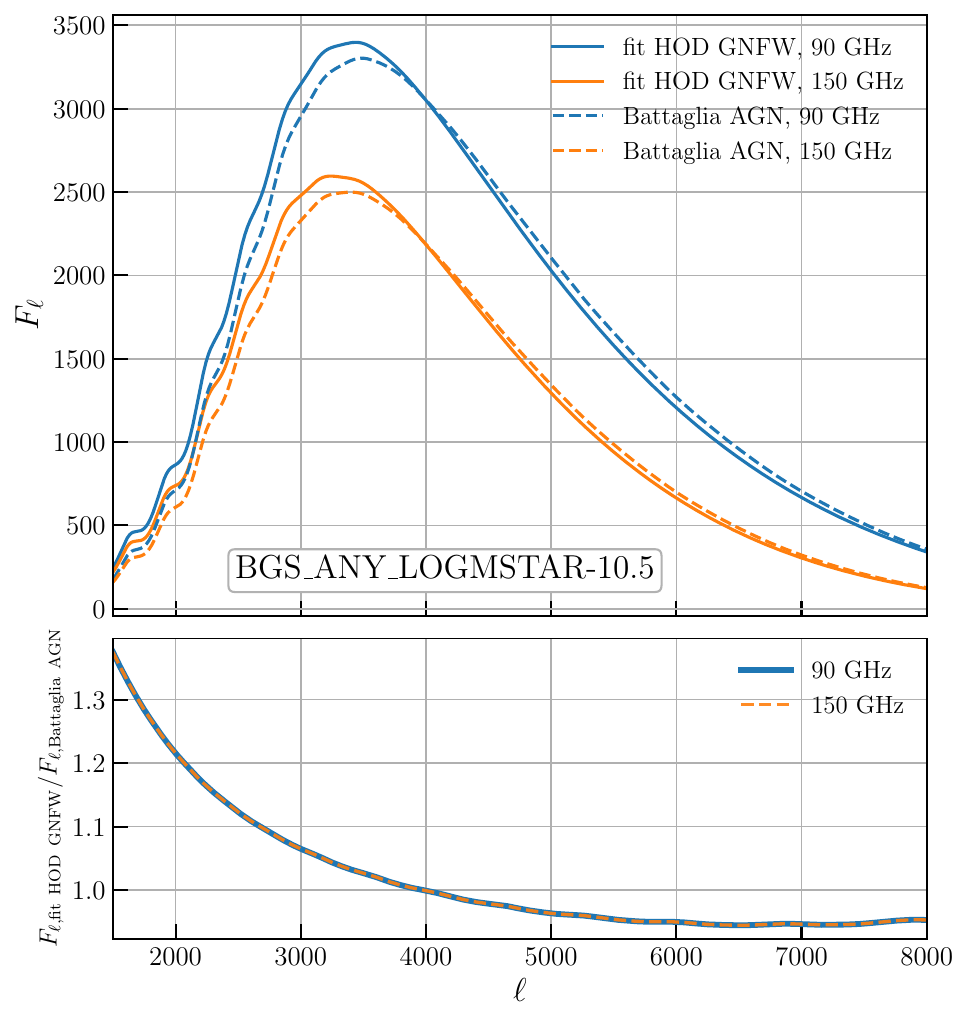}
    \caption{The $F_{\ell}$ filter as defined in \cref{eq:Fl} for LRG (upper left), and three BGS samples, \bgsbrightbao (upper right), \bgsbright (lower left) and \bgslogmstar (lower right), with the realistic profile and fit HOD and with Battaglia AGN profile and abundance matching HOD. In the lower panel of each plot, we show the ratio of two filters, highlighting the shape differences. }
    \label{fig:LRG_BGS_Fl}
\end{figure*}

The $\fnl$ and $b_v$ constraints from best fit and MCMC for Battaglia AGN, realistic, and (realistic + cross-boundary pairs) cases for LRG are shown in \cref{fig:LRG_fNL_contour}. The parameter values are reported in \cref{tab:lrg_ksz_fnl}. We plot $b_v^{90}$ and $b_v^{150}$ in $\log_{10}$ so that the $b_v$ constraints from realistic cases and from Battaglia AGN case can be placed in the same plot. Realistic cases clearly improve the $b_v$ measurements. The SNR for the three cases are all close to each other, and there is no meaningful difference. The $\fnl$ constraints for Battaglia AGN and for the realistic case are $\fnl=25.0_{-56.8}^{+56.5}$ and $\fnl=69.7_{-61.7}^{+61.4}$, respectively. The $\fnl$ constraint errors are comparable for the two cases, with a few percent difference. Even though we expect an improvement with the realistic filter, in this realization, the $\fnl$ constraint appears to be slightly worse, due to statistical fluctuation. With a non-Gaussian posterior, when the error is large, there is a lower probability to reduce error than when the measurement is more constrained. This is not unusual in analyses of cosmological surveys; the reconstruction technique for BAO analyses is expected to improve the distance measurements on average, but it has been seen multiple times that particular realizations show no improvement in mocks and real data (e.g. BOSS DR9 \cite[][]{Anderson12} and DESI DR1 QSO \cite{DESI2024.III.KP4}). We also observe that the difference between realistic and Battaglia AGN cases are small. The negligible improvement in the realistic case is initially surprising, given the significant change in the filter shape. We derive theoretically why this is expected in \cref{sec:bv_impact}.  The central value shifts by about $0.8\sigma$ between realistic and Battaglia AGN cases. 
A $\sim70\%$ correlation would lead to a $\sim 0.8\sigma$ shift. Given that this is the same data set, measured with different weighting and we observe a factor of 4 difference in the filter shape difference in \cref{fig:LRG_BGS_Fl}, $\sim 70\%$ correlation between the two data vectors is reasonable. 
Less correlated two measurements would result in even larger fluctuations in the two central values. 

The (realistic + cross-boundary pairs) case adds cross-boundary pairs in the analysis using the realistic profile. There is a small but notable improvement in the $\fnl$ constraint by $\sim 8\%$ by adding cross-boundary pairs, and that leads to $\fnl=50.0_{-56.8}^{+57.0}$. The central value in this case is consistent with the realistic case.

\begin{figure*}
    \centering
    \includegraphics[width=\linewidth]{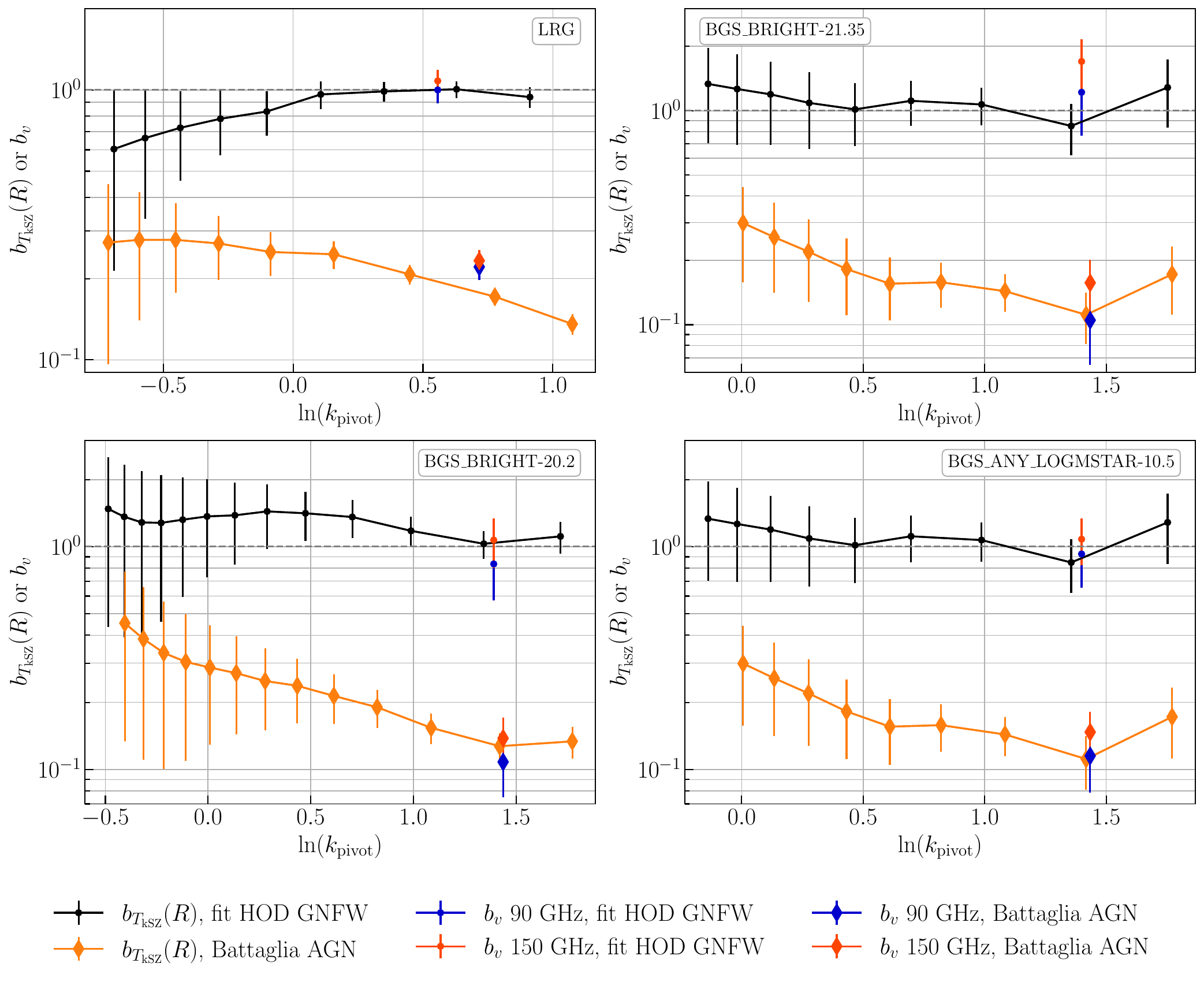}
    \caption{$T_{\rm kSZ}(R)$ ratio, $b_{T_{\rm kSZ}}(R)$ (defined in \cref{eq:T_ksz_of_R_ratio}), and $b_v$ comparison for the realistic case and the Battaglia AGN case for DR2 LRG (upper left) and the three BGS samples, \bgsbrightbao (upper right), \bgsbright (lower left), and \bgslogmstar (lower right). The $\ln(k_{\rm pivot})$ scale is defined in \cref{eq:ln_k_pivot_Tksz_of_R} for $b_{T_{\rm kSZ}}(R)$ and in \cref{eq:ln_k_pivot_bv} for $b_v$. The $b_{T_{\rm kSZ}}(R)$ measurements for the realistic case are shown in black and for the Battaglia AGN case are shown in orange. The $b_v$ measurements for the realistic case are shown in round marker, blue (90 GHz) and red (150 GHz) error bars, while for the Battaglia AGN case are shown in the same color but diamond marker error bars. For all samples and both realistic and Battaglia AGN cases, the $b_v$ measurements are consistent with the $T_{\rm kSZ}(R)$ ratio measurements. 
    The Battaglia AGN cases are $\sim 4\times$ lower than 1 for LRG and $\sim 6\times$ lower than 1 for BGS, indicating much weaker feedback assumed in the Battaglia AGN profile than in reality. This also suggests that for $\fnl$ measurements, the impact is larger for BGS than for LRG. For the realistic cases, the general agreement with 1 indicates the correct level of feedback in the assumed gas profile obtained compared to the level of feedback in reality, which suggests general faithful fits of $P_{ge}(k)$ against the stacking estimator measurements. In the realistic \bgsbrightbao case, $b_v^{150}$ is about 1.6$\sigma$ higher than 1. We discuss the potential causes in the text.  
    }
    \label{fig:T_ksz_R_ratio_or_bv_LRG_BGS}
\end{figure*}

\begin{figure*}
    \centering
    \includegraphics[width=\linewidth]{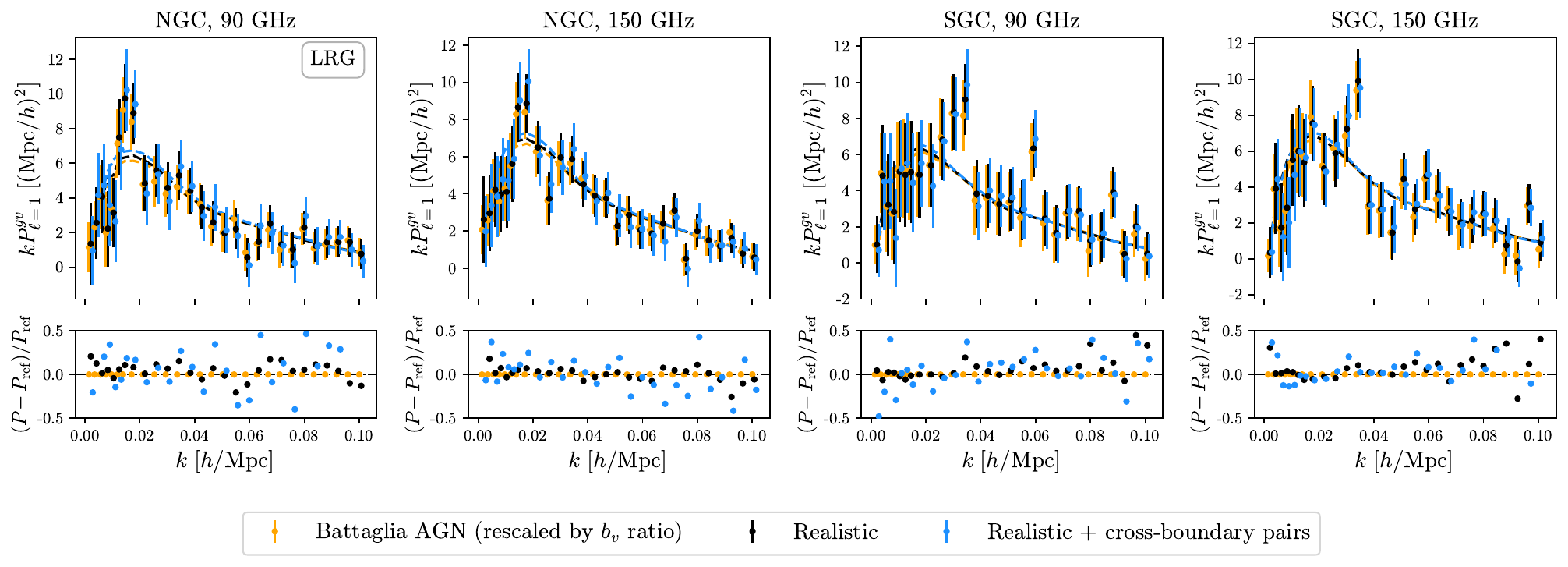}
    \caption{Measured $P^{gv}_{\ell=1}(k)$ for LRG NGC, SGC and in 90 GHz and 150 GHz channels for the Battaglia AGN case (rescaled by the $b_v$ ratio) in orange, the realistic case in black, and the (realistic + cross-boundary pairs) case in blue. In the lower panel, we show the difference between realistic and Battaglia AGN and between (realistic + cross-boundary pairs) and Battaglia AGN in the corresponding colors shown in the upper panel. The shape of the power spectrum in the (realistic + cross-boundary pairs) case is more visibly different, which leads to the slight improvement in $\sigma(\fnl)$ over the realisitc case.  }
    \label{fig:LRG_Pgv}
\end{figure*}

\begin{figure*}
    \centering
    \includegraphics[width=0.9\linewidth]{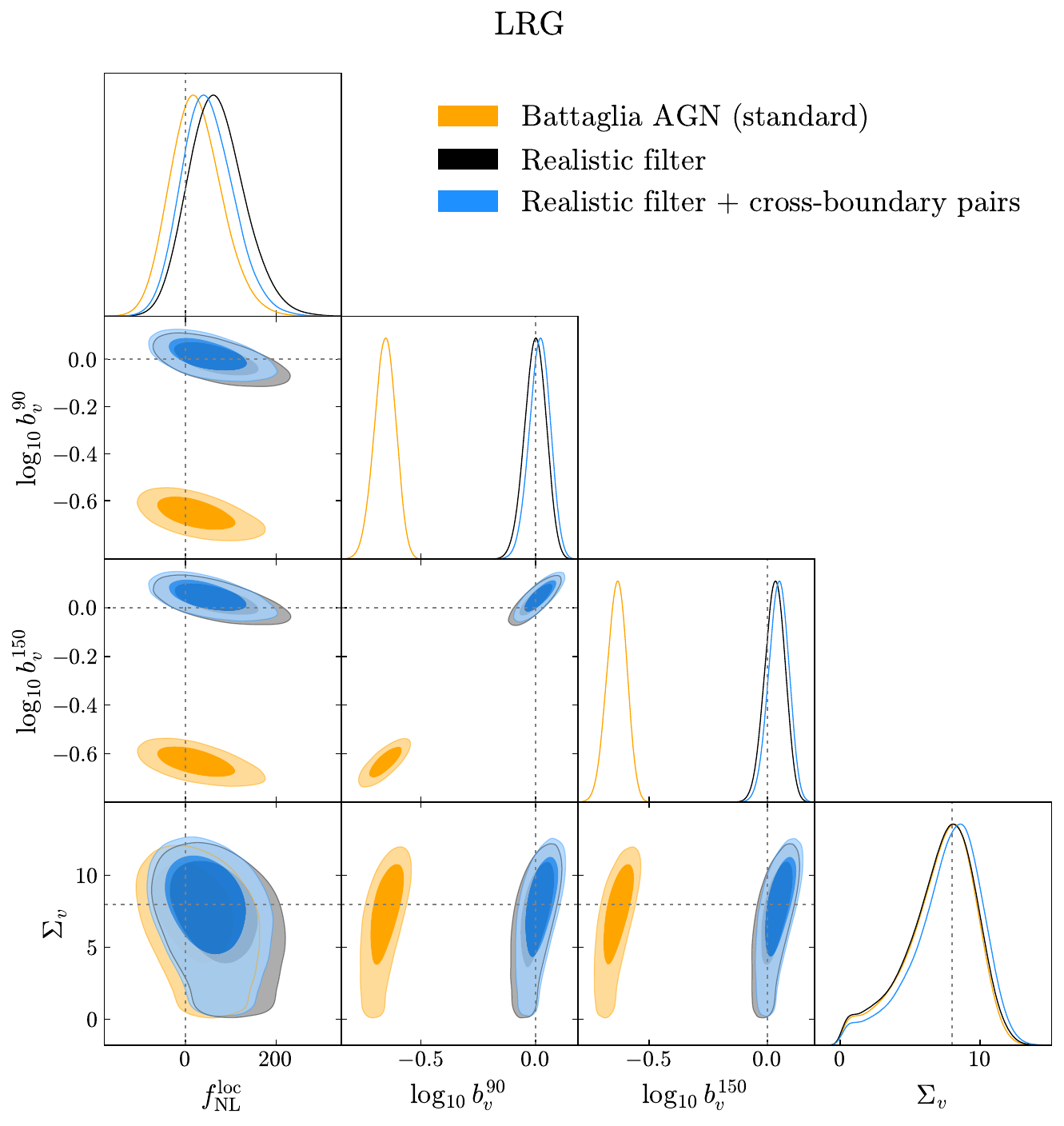}
    \caption{$\fnl$ and $b_v$ constraints from MCMC for DR2 LRG with a filter using the standard Battaglia AGN profile (orange), a realistic filter which comes from fitting a gas profile to the stacking estimator measurement and fitting HOD to real DESI data clustering (black), and (realistic filter + cross-boundary pairs) (blue). We plot $b_v$ in $\log_{10}$ so that the $b_v$ measurements from the three cases can be placed in one plot. The $b_v$ measurements of the realistic cases are much closer to 1. The $\fnl$ precision is about the same, but the (realistic filter + cross-boundary pairs) case has a slight improvement over the realistic case.   }
    \label{fig:LRG_fNL_contour}
\end{figure*}

\begin{figure*}
    \centering
    \includegraphics[width=0.9\linewidth]{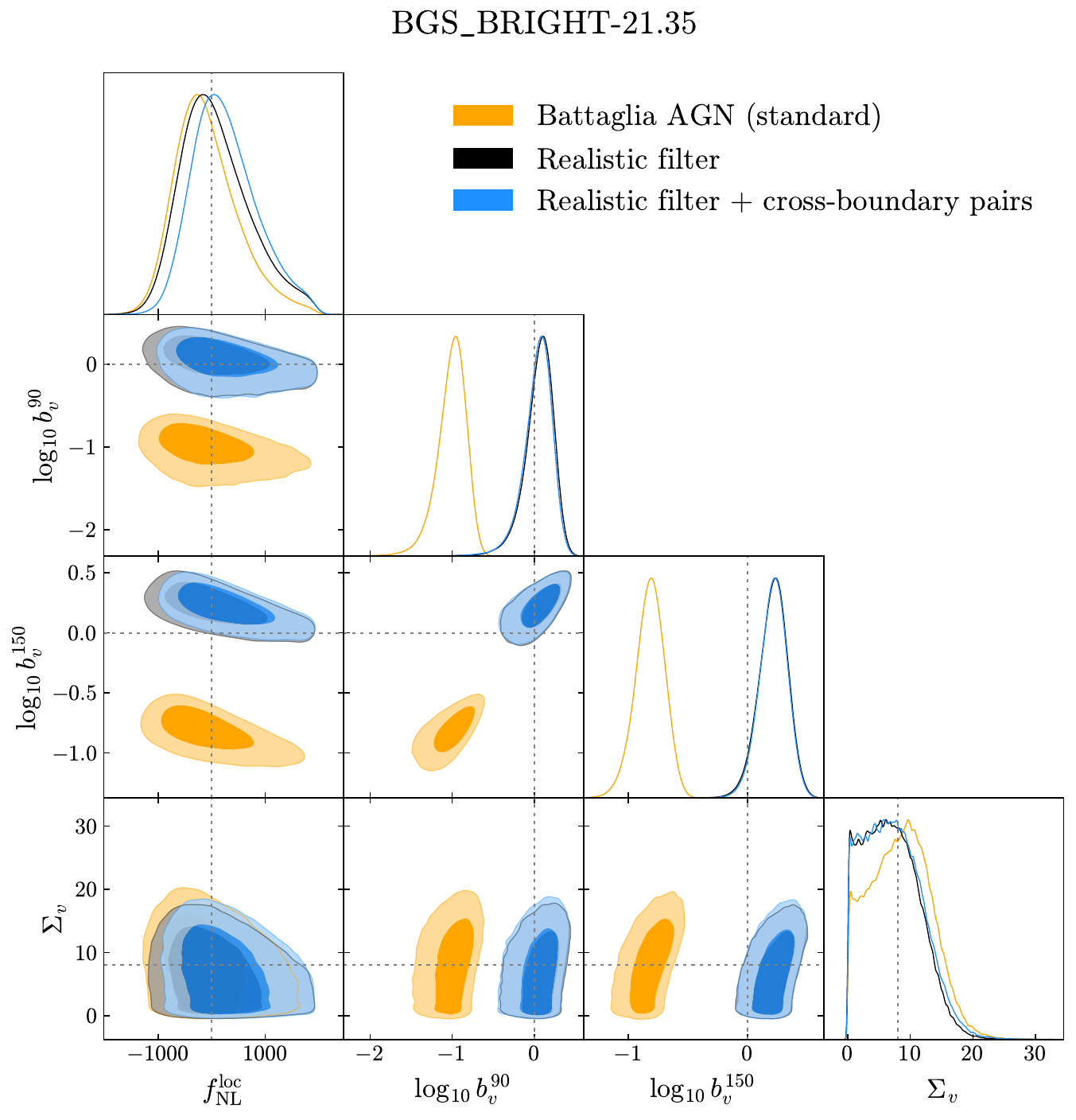}
    \caption{$\fnl$ and $b_v$ constraints from MCMC for the \bgsbrightbao sample, with a filter using the standard Battaglia AGN profile (orange), a realistic filter which comes from fitting a gas profile to the stacking estimator measurement and fitting HOD to real DESI data clustering (black), and (realistic filter + cross-boundary pairs) (blue). The $\fnl$ precision is comparable in these cases, although (realistic filter + cross-boundary pairs) slightly improves over the realistic filter case. }
    \label{fig:BGS-21.35_fNL_contour}
\end{figure*}

Next, we show $\fnl$ and $b_v$ constraints for the three BGS samples. We show Battaglia AGN and realistic cases for all three BGS samples. For \bgsbrightbao, we also show (realistic + cross-boundary pairs) constraints.  We focus on \bgsbrightbao, because it is the most constraining sample out of the three BGS samples. We show the MCMC contours for \bgsbrightbao in \cref{fig:BGS-21.35_fNL_contour} and the other two samples in \cref{appx:two_bgs_contours} in \cref{fig:BGS-20.2_fNL_contour,fig:BGS-logmstar_fNL_contour}. Along with the figures, the parameter values are reported in \cref{tab:bgs_ksz_fnl}.  Both $\fnl$ and $b_v$ are less constraining with BGS than LRG. For $b_v$, BGS samples give $\sim 30\%$ precision, while LRG gives $\sim 10\%$ precision. The SNR values for the three BGS samples are close, and the different values in the different cases do not show meaningful differences. Realistic cases render $b_v$ measurements closer to 1. However, \bgsbrightbao gives $b_v>1$, about 1.6$\sigma$ higher for $b_v^{150}$, as already shown in the $T_{\rm kSZ}(R)$ ratio vs $b_v$ plot in \cref{fig:T_ksz_R_ratio_or_bv_LRG_BGS} upper right panel. For \bgsbrightbao, the $\fnl$ constraint shows no improvement in the realistic case over the Battaglia AGN case, from $\fnl=-85_{-574}^{+587}$ to $\fnl=81_{-630}^{+660}$. The two constraints are comparable. The other two BGS samples, \bgsbright and \bgslogmstar, also give comparable $\fnl$ measurements for Battaglia and realistic cases. These two samples are also less constraining than the \bgsbrightbao sample, mainly because they have lower linear bias values as shown in \cref{tab:pgv_fixed_params} ($b_1\sim 1.48$ vs $b_1\sim 1.34$ and 1.33).

Adding cross-boundary pairs improves the $\fnl$ constraint in \bgsbrightbao by about 6\%, from $\fnl=81_{-630}^{+660}$ to $\fnl=253_{-590}^{+618}$. So there is a similar improvement by adding cross-boundary pairs for BGS compared to LRG. In both cases, the first $k$ bin of $P^{gv}_{\ell=1}$ includes the fundamental frequency, so we expect the two cases to give similar improvements. In this particular realization, we only obtain 6\% improvement, but future measurements can yield better results. As already shown in the $P_{ge}$ fits in \cref{fig:BGS_Pge_combo}, \bgsbrightbao has a large uncertainty from a low SNR measurement. This should be considered, together with using LRG correlation matrix in the fit, when interpreting these results.

The SNR values for the \bgsbright sample are slightly smaller than SNR values obtained in the stacking estimator and $C_{\ell}^{\tau g}$ measurements for the same sample by \cite{Hadzhiyska26}, which are above 7. The differences can be caused by different ways of estimating the noise and by the fact that we cut the sample to be between $0.1<z<0.4$. The difference between SNR $\sim 6$ and $7$ is, however, not significant.

\begin{table}
\centering
\caption{$\fnl$ and $b_v$ constraints from kSZ tomography for the DR2 LRG sample, for three
filter or sample cases. Best fit and posterior mean are listed with
the asymmetric $1\sigma$ interval on the mean ($-$lower$\,/\,+$upper).  }
\label{tab:lrg_ksz_fnl}
\begin{tabular}{l c c c}
\toprule
Parameter & Best fit & Mean & $\pm1\sigma$ \\
\midrule
\multicolumn{4}{l}{\textit{Battaglia AGN}} \\
\multicolumn{4}{l}{\quad SNR $= 16.6$} \\
$f_{\rm NL}^{\rm loc}$ & $17.0$  & $25.0$  & $-56.8/+56.5$ \\
$b_v^{90}$             & $0.226$ & $0.221$ & $-0.0237/+0.0238$ \\
$b_v^{150}$            & $0.237$ & $0.233$ & $-0.0222/+0.0220$ \\
$\Sigma_v$             & $7.97$  & $7.07$  & $-2.52/+2.38$ \\
\midrule
\multicolumn{4}{l}{\textit{Realistic}} \\
\multicolumn{4}{l}{\quad SNR $= 16.0$} \\
$f_{\rm NL}^{\rm loc}$ & $60.7$  & $69.7$  & $-61.7/+61.4$ \\
$b_v^{90}$             & $1.02$  & $1.00$  & $-0.108/+0.108$ \\
$b_v^{150}$            & $1.10$  & $1.08$  & $-0.106/+0.107$ \\
$\Sigma_v$             & $8.00$  & $7.10$  & $-2.58/+2.45$ \\
\midrule
\multicolumn{4}{l}{\textit{Realistic $+$ cross-boundary pairs}} \\
\multicolumn{4}{l}{\quad SNR $= 15.8$} \\
$f_{\rm NL}^{\rm loc}$ & $43.5$  & $50.0$  & $-56.8/+57.0$ \\
$b_v^{90}$             & $1.06$  & $1.05$  & $-0.109/+0.109$ \\
$b_v^{150}$            & $1.14$  & $1.12$  & $-0.108/+0.109$ \\
$\Sigma_v$             & $8.41$  & $7.56$  & $-2.47/+2.38$ \\
\bottomrule
\end{tabular}
\end{table}

\begin{table}
\centering
\caption{$\fnl$ and $b_v$ constraints from kSZ tomography for the three DR2 BGS samples,
each for the filter or sample indicated. Best-fit and posterior mean are listed with the asymmetric $1\sigma$ interval on the mean
($-$lower$\,/+$upper). }
\label{tab:bgs_ksz_fnl}
\begin{tabular}{l c c c}
\toprule
Parameter & Best fit & Mean & $\pm1\sigma$ \\
\midrule
\multicolumn{4}{l}{\textbf{BGS\_BRIGHT$-$21.35}} \\[2pt]
\multicolumn{4}{l}{\quad\textit{Battaglia AGN}} \\
\multicolumn{4}{l}{\quad SNR $= 5.0$} \\
$f_{\rm NL}^{\rm loc}$ & $-98$    & $-85$    & $-574/+587$ \\
$b_v^{90}$             & $0.104$  & $0.105$  & $-0.0392/+0.0392$ \\
$b_v^{150}$            & $0.154$  & $0.157$  & $-0.0428/+0.0433$ \\
$\Sigma_v$             & $7.94$   & $8.46$   & $-5.35/+4.84$ \\
\multicolumn{4}{l}{\quad\textit{Realistic}} \\
\multicolumn{4}{l}{\quad SNR $= 5.1$} \\
$f_{\rm NL}^{\rm loc}$ & $225$    & $81$     & $-630/+660$ \\
$b_v^{90}$             & $1.09$   & $1.22$   & $-0.445/+0.445$ \\
$b_v^{150}$            & $1.48$   & $1.70$   & $-0.457/+0.450$ \\
$\Sigma_v$             & $1.78$   & $6.98$   & $-4.78/+4.55$ \\
\multicolumn{4}{l}{\quad\textit{Realistic $+$ cross-boundary pairs}} \\
\multicolumn{4}{l}{\quad SNR $= 5.1$} \\
$f_{\rm NL}^{\rm loc}$ & $422$    & $253$    & $-590/+618$ \\
$b_v^{90}$             & $1.06$   & $1.18$   & $-0.427/+0.425$ \\
$b_v^{150}$            & $1.50$   & $1.70$   & $-0.441/+0.438$ \\
$\Sigma_v$             & $3.13$   & $7.28$   & $-5.01/+4.70$ \\
\midrule
\multicolumn{4}{l}{\textbf{BGS\_BRIGHT$-$20.2}} \\[2pt]
\multicolumn{4}{l}{\quad\textit{Battaglia AGN}} \\
\multicolumn{4}{l}{\quad SNR $= 5.5$} \\
$f_{\rm NL}^{\rm loc}$ & $330$    & $136$    & $-730/+765$ \\
$b_v^{90}$             & $0.0983$ & $0.108$  & $-0.0324/+0.0322$ \\
$b_v^{150}$            & $0.122$  & $0.138$  & $-0.0317/+0.0314$ \\
$\Sigma_v$             & $1.09\times10^{-6}$ & $6.53$ & $-4.54/+4.31$ \\
\multicolumn{4}{l}{\quad\textit{Realistic}} \\
\multicolumn{4}{l}{\quad SNR $= 5.4$} \\
$f_{\rm NL}^{\rm loc}$ & $134$    & $-7$     & $-725/+756$ \\
$b_v^{90}$             & $0.776$  & $0.836$  & $-0.254/+0.255$ \\
$b_v^{150}$            & $0.977$  & $1.07$   & $-0.260/+0.259$ \\
$\Sigma_v$             & $4.87$   & $7.48$   & $-5.04/+4.73$ \\
\midrule
\multicolumn{4}{l}{\textbf{BGS\_ANY\_LOGMSTAR$-$10.5}} \\[2pt]
\multicolumn{4}{l}{\quad\textit{Battaglia AGN}} \\
\multicolumn{4}{l}{\quad SNR $= 5.3$} \\
$f_{\rm NL}^{\rm loc}$ & $-403$   & $-430$   & $-699/+702$ \\
$b_v^{90}$             & $0.110$  & $0.115$  & $-0.0361/+0.0360$ \\
$b_v^{150}$            & $0.137$  & $0.147$  & $-0.0335/+0.0333$ \\
$\Sigma_v$             & $3.79\times10^{-6}$ & $5.80$ & $-4.09/+4.04$ \\
\multicolumn{4}{l}{\quad\textit{Realistic}} \\
\multicolumn{4}{l}{\quad SNR $= 5.3$} \\
$f_{\rm NL}^{\rm loc}$ & $-265$   & $-313$   & $-722/+735$ \\
$b_v^{90}$             & $0.873$  & $0.927$  & $-0.271/+0.270$ \\
$b_v^{150}$            & $0.997$  & $1.08$   & $-0.251/+0.251$ \\
$\Sigma_v$             & $2.51\times10^{-6}$ & $5.70$ & $-4.05/+4.01$ \\
\bottomrule
\end{tabular}
\end{table}

\subsection{Impact of mismatched filter on $\fnl$}\label{sec:bv_impact}

In this section, we examine why $\fnl$ constraints do not materially move, even if the filter shape has a significant change. This result is initially not obvious. We derive it below to show why this is expected.  

We conduct a slope analysis, borrowing practice from gravitational wave studies \cite[e.g.][]{Owen96}.  We define a parameter that measures how aligned two filter shapes are and is also the cosine of the angle between the two shapes by
\begin{equation}
    \mu=\frac{\langle RF|BF\rangle}{\sqrt{\langle RF|RF\rangle\langle BF|BF\rangle}}=\cos \theta_{RB}.
\end{equation}
Here, $BF$ represents the filter for Battaglia AGN case, $RF$ represents the filter for the realistic, optimal case. 
We model the normalized ratio of the two cases as a ramp, using a fractional ramp amplitude parameter $q$, from $1-q$ to $1+q$ as
\begin{equation}
    {\rm Ratio}(s_\ell)=\frac{RF_{\ell}}{BF_{\ell}}\frac{1}{\langle RF_\ell/BF_\ell\rangle}=1+qs_{\ell},
\end{equation}
where $s_{\ell}$ is a dimensionless coordinate in $[-1,1]$. By construction, $s$ is centered on its weighted mean and has zero mean. Here ${RF_{\ell}}/{BF_{\ell}}$ is the raw filter ratio shown in the lower panels in \cref{fig:LRG_BGS_Fl}. Since the ramp mean is $({\rm Ratio_{raw,max}}+{\rm Ratio_{raw,min}})/2$, we can obtain $q=({\rm Ratio_{raw,max}}-{\rm Ratio_{raw,min}})/({\rm Ratio_{raw,max}}+{\rm Ratio_{raw,min}})$, where the extrema can be read from the plot, usually at the edge. $\langle s^2 \rangle$, however, depends on the covariance. We assume the weight is uniform, 
\begin{equation}
    \langle s^2 \rangle=\frac{1}{2}\int_{-1}^{1}s^2ds = \frac{1}{3}.
\end{equation}
Also, ${\rm Ratio}(-1)=1-q$ and ${\rm Ratio}(+1)=1+q$.  Then, writing inverse covariance as the weight $w_{\ell}$, we have
\begin{equation}
\begin{aligned}
    \langle BF|BF\rangle &= \sum_\ell w_\ell BF_\ell^2 \equiv N,\\
\langle RF|BF\rangle &= \sum_\ell w_\ell BF_\ell^2 (1+q s_\ell)
                   = N\big(1 + q\langle s\rangle\big),\\
\langle RF|RF\rangle &= \sum_\ell w_\ell BF_\ell^2 (1+q s_\ell)^2
                   = N\big(1 + 2q\langle s\rangle + q^2\langle s^2\rangle\big),
\end{aligned}
\end{equation}
where $N$ is a normalization constant. So,
\begin{equation}
\mu=\frac{1}{\sqrt{1+q^2/3}}.
\end{equation}
Note that $q^2/3$ is also the variance of the ramp around its mean. 

We now relate the $\mu$ parameter to SNR. For a data vector $\mathbf{d}$ and theory $\mathbf{t}$, which has a scalar parameter $p$, we can write the response as $\partial \mathbf{t}/\partial p$, assuming the theory is linear in $p$. The noise-weighted inner product can be written as $\langle \mathbf{u}|\mathbf{v}\rangle=\mathbf{u}^{\top}\mathbf{C}^{-1}\mathbf{v}$, where $\mathbf{C}$ is the covariance. $\chi^2$ thus follows as 
\begin{equation}
\begin{aligned}
    \chi^2&=\langle \mathbf{d}-\mathbf{t}|\mathbf{d}-\mathbf{t}\rangle\\
    &=\langle \mathbf{d}-\mathbf{t}_0|\mathbf{d}-\mathbf{t}_0\rangle - 2\langle \frac{\partial \mathbf{t}}{\partial p} | \mathbf{d}-\mathbf{t}_0\rangle p + \langle \frac{\partial \mathbf{t}}{\partial p} |\frac{\partial\mathbf{t}}{\partial p} \rangle p^2.
\end{aligned}
\end{equation}
The maximum-likelihood estimate is thus $\hat{p}=\langle \partial \mathbf{t}/\partial p|\mathbf{d}-\mathbf{t}_0\rangle / \langle \partial \mathbf{t}/\partial p|\partial \mathbf{t}/\partial p\rangle$. The expectation of the estimator is $p_{\rm true}$, and the variance $1/\langle \partial\mathbf{t}/\partial p|\partial\mathbf{t}/\partial p \rangle$. Thus
\begin{equation}
    {\rm SNR}_{\rm ideal}=p_{\rm true}\sqrt{\langle\frac{\partial\mathbf{t}}{\partial p}|\frac{\partial\mathbf{t}}{\partial p }\rangle}.
\end{equation}
Now, suppose we have a ``wrong'' model, and we set $\partial\mathbf{t}/\partial p =m$ for the wrong model. The degraded SNR is thus
\begin{equation}
    {\rm SNR}_{\rm degraded}=\frac{p_{\rm true}\langle m | \frac{\partial\mathbf{t}}{\partial p }\rangle}{\sqrt{\langle m|m\rangle}},
\end{equation}
where data still contains the true response. Hence, the ratio of the two is
\begin{equation}
    \frac{\rm SNR_{degraded}}{\rm SNR_{ideal}}=\frac{\langle m |\frac{\partial \mathbf{t}}{\partial p}\rangle}{\sqrt{\langle m| m\rangle\langle \frac{\partial \mathbf{t}}{\partial p}| \frac{\partial \mathbf{t}}{\partial p}\rangle}}\equiv \mu.
\end{equation}
In our case, the realistic, optimal filter is $\partial \mathbf{t}/\partial p=RF$, and the Battaglia AGN filter is $m=BF$. This is exactly the $\mu$ parameter we define earlier.

In the filter comparison for LRG in \cref{fig:LRG_BGS_Fl}, the ratio of the two filters runs from $\sim 0.79$ at $\ell=1500$ to $\sim 0.22$ at $\ell =8000$, so the half-range ramp is about 0.28, and the fractional ramp amplitude is $q=({\rm Ratio_{raw,max}}-{\rm Ratio_{raw,min}})/({\rm Ratio_{raw,max}}+{\rm Ratio_{raw,min}})=0.57$. For $q=0.57$, we obtain $\mu=0.95$. This suggests that the mismatch is only at 5\% level; the ratio of the two SNRs is 0.95. Therefore, on average, there will be barely any change in the fitting of $\fnl$ for the realistic case, although the $\fnl$ measurement can fluctuate more than the SNR does. Our real measurements of $\fnl$ show a $\sim 8\%$ degradation, which is due to statistical fluctuation. As we mention earlier, when the posterior is non-Gaussian and when $\sigma(\fnl)$ is large, the expected reduction in the error does not always happen. There is also some fluctuation in $\sigma(\fnl)$ from the Monte Carlo noise.

For \bgsbrightbao, the ratio of the two filters is between 0.71 at $\ell=2000$ (the dip is near $\ell=2000$, so the minimum is not at the edge in this case) and 1.56 at $\ell=8000$. The fractional ramp amplitude is $q=0.38$. In this case, $\mu=0.98$. So the expected SNR change is only 2\%. We observe a $\sim 10\%$ degradation in $\sigma(\fnl)$ instead due to statistical noise. With the broad and skewed posterior present, $\fnl$ is poorly constrained and $\sigma(\fnl)$ is noisy.

For \bgsbright, the ratio is between 1.02 and 1.75. So the fractional ramp amplitude is $q=0.26$. Hence, $\mu=0.99$. For \bgslogmstar, the ratio of two filters is between 0.94 and 1.37, so $q=0.19$. This also gives $\mu=0.99$. The expected changes in the $\fnl$ precision for both these cases are negligible. We get negligible differences in real measurements as well, $< 1\%$ improvement and $\sim 1\%$ degradation, respectively. 

We note that we assume a uniform weight in the above derivation. Given the filter shape, which peaks around $3000<\ell<5000$, and the change in this narrower regime is smaller, if we upweight this regime, the $\sigma(\fnl)$ change due to filter shape change can potentially be even smaller. The $q$ and $\mu$ values for the four samples together with measured $\sigma(\fnl)$ changes are summarized in \cref{tab:filter_match_measured}.

\begin{table*}
\centering
\caption{Predicted filter-shape effect versus the measured $\sigma(\fnl)$ change, for
realistic (fit-HOD GNFW) vs Battaglia AGN. $q$ is the fractional ramp amplitude of the ratio between the realistic filter and the Battaglia AGN filter,
$RF_\ell/BF_\ell$, $\mu=1/\sqrt{1+q^2/3}$ the ratio of two SNRs, and $1/\mu-1$ the
predicted average improvement in SNR. The last column is the measured
fractional change, $(\sigma(\fnl)_{\rm Batt}-\sigma(\fnl)_{\rm real})/\sigma(\fnl)_{\rm Batt}$ (positive $=$
realistic improves). The measured $\sigma(\fnl)$ differences are small and consistent with theory predictions within noise.  }
\label{tab:filter_match_measured}
\setlength{\tabcolsep}{6pt}
\begin{tabular}{l c c c c c c}
\toprule
Sample & $q$ & $\mu$ & $1/\mu-1$ (pred.) &
$\sigma(\fnl)_{\rm Batt}$ & $\sigma(\fnl)_{\rm real}$ & measured $\Delta\sigma(\fnl)$ \\
\midrule
LRG                       & $0.57$ & $0.95$ & $5\%$ & $-56.8/+56.5$ & $-61.7/+61.4$ & $\sim-8\%$  \\
BGS\_BRIGHT$-$21.35       & $0.38$ & $0.98$ & $2\%$ & $-574/+587$   & $-630/+660$   & $\sim-10\%$ \\
BGS\_BRIGHT$-$20.2        & $0.26$ & $0.99$ & $1\%$ & $-730/+765$   & $-725/+756$   & $<+1\%$  \\
BGS\_ANY\_LOGMSTAR$-$10.5 & $0.19$ & $0.99$ & $1\%$ & $-699/+702$   & $-722/+735$   & $\sim-1\%$  \\
\bottomrule
\end{tabular}
\end{table*}

\subsection{Reconstruction noise}

\begin{figure*}
    \centering
    \includegraphics[width=0.49\linewidth]{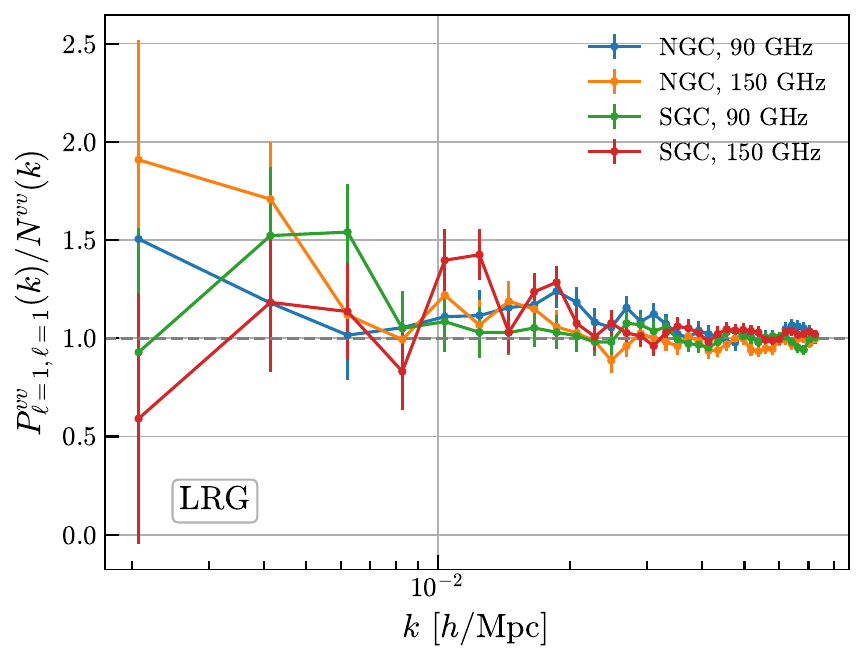}
    \includegraphics[width=0.49\linewidth]{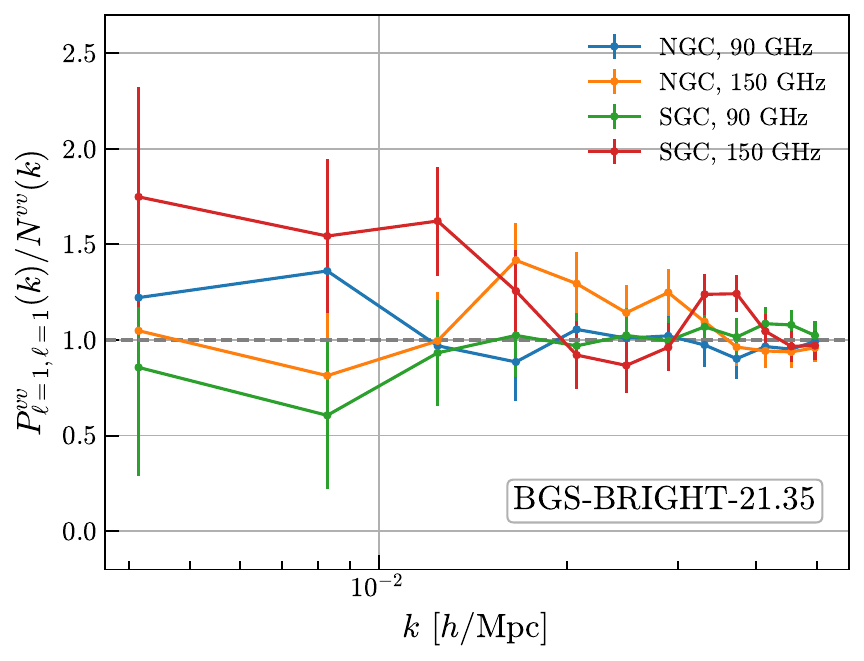}
    \caption{Per-mode signal-to-noise for velocity reconstruction for the LRG and \bgsbrightbao samples using the realistic profiles. Here the signal-to-noise is barely above 1, suggesting that the measurements are still noise dominated, so we do not expect strong sample variance cancellation.}
    \label{fig:LRG_BGS_Pvv_Nvv}
\end{figure*}

Even with mild improvements from using a realistic gas profile and adding cross-boundary pairs, the current $P_{gv}$ measurements are still dominated by reconstruction noise. We show in \cref{fig:LRG_BGS_Pvv_Nvv} the ratio of the velocity power spectrum and the velocity reconstruction noise in the per-mode basis for the realistic case for LRG and \bgsbrightbao. We focus on the \bgsbrightbao sample since this is the most constraining one out of the 3 BGS samples we study. Here the signal-to-noise is barely above 1, so the measurement is clearly dominated by noise. The SNR scales as an integral of the true $P_{ge}$, so suppressed $P_{ge}$, as a consequence of strong feedback, leads to large reconstruction noise. The realistic filter introduced in this work does not change the nature of true $P_{ge}$, but only optimally weighs the data, the effect of which is small as we show in \cref{sec:bv_impact}. Sample variance cancellation would be possible if the reconstruction noise is low and the measurement is close to the sample-variance-dominated regime. Clearly we are not yet in a regime to achieve significant sample variance cancellation.

The amplitude of $P_{vv}/N_{vv}$ is similar in \bgsbrightbao and in LRG, as shown in \cref{fig:LRG_BGS_Pvv_Nvv}, which is partly a result of a trade-off between optical depth and number density, among other contributions. The per-mode noise is roughly $N_{vv}\sim\sigma_{\rm rec}^2/ \bar{n}$, where $\bar{n}$ is the sample number density and $\sigma_{\rm rec}$ is the per-object reconstruction error, which scales as $\sigma_{\rm rec}\sim \sigma_{\rm CMB}/\bar{\tau}$, where $\sigma_{\rm CMB}$ is the per-object temperature noise in the filtered CMB map, which is different in LRG and BGS because different scales are filtered in the two cases. So this per-mode signal-to-noise scales as $S/N\sim b_v^2 P_{vv}(z)\bar{n}\tau^2/\sigma_{\rm CMB}^2$. BGS has lower $b_v$ and $\tau$ but higher $\bar{n}$ than LRG, so the $b_v^2\bar{n}\tau^2$ product partly trades off among these factors, but other redshift-dependent quantities also play a role. In terms of the potential of achieving sample variance cancellation, LRG and BGS are comparable, but LRG has many more modes than BGS with a larger volume, so it still has more constraining power.

We have tested sample variance cancellation by combining $P_{gg}$ and $P_{gv}$ in the DESI and ACT overlapping region and using the same $k$ range for the two power spectra. We obtain no improvement over $P_{gg}$ alone by combining $P_{gg}$ and $P_{gv}$ in both samples.
More details of this test are shown in \cref{appx:Pgg_Pgv}. We focus on overlapping region and same $k$ range to test sample variance cancellation, but in practice, when doing combination, one should include cross-boundary pairs and use lower $k_{\rm min}$ where reconstruction noise is lower for $P_{gv}$ and combine with full DESI footprint $P_{gg}$ to extend the improvement (although these are not from sample variance cancellation).

\section{Discussion}\label{sec:discussion}

\subsection{Comparing feedback in LRG and three BGS samples}

We can compare the $P_{ge}(k)$ measurements for the three BGS samples directly, as they have essentially the same effective redshift. This is presented in the lower right panel of \cref{fig:BGS_Pge_combo}. Given the current precision, there is still much uncertainty, but the \bgsbrightbao $P_{ge}(k)$ is visibly less suppressed than the other two samples, so it has relatively weaker feedback.

From our $b_v$ measurements with the Battaglia AGN profile, all three BGS samples have $b_v<0.2$ while LRG has $b_v\sim 0.22$. This result does not imply that BGS has stronger feedback, because the $b_v$ measurement contains the observation component and the mass and redshift evolution of the Battaglia profile also complicates the comparison. In this work, we integrate the same range of $\ell$ ($1500<\ell<8000$) for LRG and BGS. This corresponds to the same angular scale for the two tracers, but at the same angular scale, LRG has larger physical scales than BGS.  Therefore, the $b_v$ measurement of feedback does not directly imply how much gas is pushed out within the same physical scale, a quantity such as $f_{\rm gas}(R_{\rm vir})$. The halo mass of LRG and \bgsbrightbao are quite similar (see HOD fits in \cref{tab:hod_fits}), and other probes are needed to compare their feedback. We therefore do not compare feedback in LRG and BGS directly in terms of $b_v$. Lower $b_v$ in BGS in the context of kSZ $\fnl$ measurement and under the Battaglia profile assumption indicates that the impact of feedback is more for BGS than for LRG.

The \bgsbrightbao sample is the fraction of the \bgsbright sample that has larger halo masses, as evident in \cref{fig:nz}, so we expect the \bgsbrightbao sample to have weaker feedback, therefore higher $b_v$ under the Battaglia AGN feedback assumption. However, this is not clearly shown in the current $b_v$ constraints in \cref{tab:bgs_ksz_fnl}, because the measurement errors are still too large to distinguish. The reason why the \bgsbrightbao sample gives better $\fnl$ constraints is mostly that it has a higher linear galaxy bias ($b_1\sim 1.48$ vs $\sim 1.34$ and $\sim 1.33$).

As for the GNFW profile parameters, the combination of the outer slope, $\beta$, and the inner slope, $\gamma$, delineates a picture of feedback strength. The gas profile describes feedback in terms of how far gas is pushed out. LRG has a shallower outer slope  than BGS, with  $\beta=2.86_{-0.05}^{+0.07}$, suggesting that gas is pushed farther compared to BGS.

From all of the $b_v$ constraints, we observe that the 150 GHz channel consistently gives higher $b_v$ values than 90 GHz channel does, although all of the $b_v^{150}$ measurements are consistent with $b_v^{90}$ measurements. The 150 GHz channel has a smaller beam, which probes profile at smaller scales. Therefore, the radial profile gets weighted differently. In the case of LRG and BGS, it appears that the profile at smaller scales tends to have a slightly weaker feedback. 
The trend of high $b_v^{150}$ is not statistically significant, but is worth more study in the future.

\subsection{$b_v>1$ in some realistic profile cases}\label{sec:bv>1}

We observe that $b_v^{150}$ is $\sim 1.6\sigma$ higher than 1 for the realistic cases in \bgsbrightbao. There could be potentially multiple causes for this, but none of them are significant.

Given that the galaxy field velocity reconstruction used in the feedback measurement is biased, as is evidently shown in Figures 3 and 4 of \cite{Ried24}, and the bias, as reflected in the slope of the $v_{\rm rec}$ vs $v_{\rm true}$ plot, depends on galaxy subtypes \cite{Ried24,Hadzhiyska24b}, the feedback measurement is consequently biased. Specifically, if the galaxies with more gas in their halos have a larger slope, then $b_v$ will be biased higher together with the stacking estimator also biased upward. We show a derivation of this bias in \cref{appx:velocity_slope}.

Another potential cause of higher $b_v$ is the different treatment of tSZ clusters in the stacking estimator measurement and in our $\fnl$ measurement. In the stacking estimator measurement, large tSZ clusters are masked out, while we do not mask out tSZ clusters (\cite{Hotinli2025} finds that masking does not significantly change the result for $\fnl$ analysis). Hence, our samples have slightly weaker feedback than the corresponding samples used in the stacking estimator measurement, which would result in higher $b_v$.

The LRG and \bgsbrightbao stacking estimator measurements by \cite{Qu26,Ried25} used the reconstructed displacements run by the DESI DR2 and DR1 BAO analyses, and there could be a few issues.
One compromise of using the BAO products is the incorrect linear bias input in reconstruction. In the case of LRG and \bgsbrightbao, the input linear bias is correct up to $\sim 10\%$, which leads to biased velocity reconstruction and consequently biased feedback measurements via the mechanism of velocity slope difference mentioned earlier in this section. The LRG $b_v$ measurement, however, agrees better with 1.

One difference between LRG and \bgsbrightbao analyses and \bgsbright and \bgslogmstar analyses is the reconstruction algorithm used to obtain the linear velocity. LRG and \bgsbrightbao use the products from DESI DR2 and DR1 BAO analyses, respectively, which use the Iterative FFT algorithm (IFFT) \cite{Chen24,DESI2024.III.KP4,Andrade2025}, but \bgsbright and \bgslogmstar use the multi-grid (MG) algorithm. While the two algorithms both realize the standard reconstruction, and do not cause sizeable difference in the BAO measurements, there are measurable differences in the displacements, as shown in an extensive analysis of the two algorithms by \cite{Chen24}. For example, in BGS, MG can return slightly larger line-of-sight displacement than IFFT does, as shown in Figure 17 of \cite{Chen24}. These are still small differences, but might contribute to a biased $b_v$ measurement.

However, there are multiple uncertainties in the measurement of $b_v$. For example, the profile is fit at one redshift, while in reality it can evolve with redshift. Although the current DR2 feedback measurement does not show evidence for redshift evolution beyond what the decreasing halo mass predicts (see e.g. Figure 14 of \cite[][]{Qu26}), the measurement precision is still not sufficient to be conclusive. Additionally, we only use the best fit $P_{ge}(k)$ as our fiducial to input to our $\fnl$ measurement pipeline and do not consider the uncertainty, while in reality there is an uncertainty on the profile fit and the best-fit $P_{ge}(k)$. These all affect how close to 1 the measurement of $b_v$ is and will be useful to implement in the pipeline in the future.

\subsection{Other approaches to obtaining realistic feedback for $b_v$ and $\fnl$ measurement}

In this paper, we show that one can constrain realistic gas profile for $P_{ge}^{\rm fid}$ through fitting the stacking measurement of feedback in the same sample. There are also other ways to obtain the gas profile through kSZ measurements. One way is to utilize the harmonic space measurements we compare to in \cref{fig:LRG_Pge_combo} and \cref{fig:BGS_Pge_combo}. If one assumes $b_v$ is not redshift dependent, then one can directly use the measured $C_{\ell}^{\pi T}$ or $C_{\ell}^{\tau g}$ and convert them to $P_{ge}(k)$ as described in \cref{sec:stacking_fit_result}. However, if one takes into account the redshift dependence for $b_v$, then one would still need to fit a profile to obtain $P_{ge}(k)$ using the harmonic space measurements. One can also fit a profile against the stacking estimator directly without expressing it as a windowed integral of $P_{ge}(k)$. Fitting a profile to the stacking estimator directly was explored in Appendix E of \cite{Hadzhiyska26}. Once the gas profile is obtained this way, one can use the halo model to obtain $P_{ge}(k)$. There are of course other possible ways to obtain realistic feedback not through kSZ, which can be explored in the future.

For the difference between our measured $P_{ge}(k)$ and those converted from $C_{\ell}$ measurements as shown in \cref{fig:LRG_Pge_combo,fig:BGS_Pge_combo}, if we were to use the $C_{\ell}$ converted $P_{ge}(k)$, we can arrive at different $\fnl$ measurements, but those should be statistically consistent with the realistic results presented in this paper. As discussed in \cref{sec:bv_impact}, $\fnl$ is stable given filter shape changes.

\subsection{Prospect of measuring $\fnl$ with kSZ tomography in the future}

The two approaches we attempt to improve kSZ $\fnl$ measurements do not yield significant improvements in the $\fnl$ constraints. So the degradation of the measurement by strong baryonic feedback is not alleviated yet. Therefore, other avenues are needed to improve the method.

Not explored in this paper, but included in \cite{Chaussidon26}, was adding the velocity-velocity auto-power spectrum, $P_{vv}(k)$, in the analysis. Combining the spin-1 velocity auto-power spectrum $P_{\ell=1,\ell=1}^{vv}(k)$ with $P_{\ell=1}^{gv}(k)$  helps to tighten the $\fnl$ measurement by $\sim 20\%$ for LRG.

Using weaker feedback samples is another direction, which is studied in \cite{Chen26b}. This study suggests that galaxy clusters can be used as a weaker feedback tracer, but is effectively another LRG sample. So such improvement is still mild. However, future CMB experiments will have lower reconstruction noise, which, when combined with enhanced galaxy surveys, will yield better results (see forecasts e.g. \cite{Tishue25,Liang26}). 
\section{Conclusion}\label{sec:conclusion}

In this work, we present two potential improvements to the method of measuring $\fnl$ with kSZ tomography. First, we employ realistic gas profiles in the kSZ tomography $\fnl$ measurement pipeline. On top of using a realistic profile, we also include cross-boundary pairs in the analysis. We use DESI DR2 LRG and BGS and cross-correlate them with ACT DR6 data. For BGS, we study three samples, \bgsbrightbao, \bgsbright, and \bgslogmstar.

We present an approach to obtaining realistic profiles for the $\fnl$ measurement by making use of the kSZ stacking measurements of baryonic feedback in the same samples. We derive the stacking estimator in Fourier space as a windowed integral of $P_{ge}(k)$ in \cref{sec:derivation}. We also show how one can relate the feedback measurement by the stacking estimator to the feedback measurement by the velocity reconstruction bias parameter $b_v$ in \cref{sec:bv_stack_consistency}. With this formalism, we fit the stacking estimator measurements for $P_{ge}(k)$ with the halo model. We use the stacking estimator measurement from \cite{Qu26} for LRG, from \cite{Ried25} for \bgsbrightbao, from \cite{Hadzhiyska26} for \bgsbright, and from \cite{Hadzhiyska2025b} for \bgslogmstar, to fit for the GNFW profile and obtain $P_{ge}(k)$ measurements. For the galaxy distribution, we fit HOD parameters against small-scale clustering in $w_p$, $\xi_0$, and $\xi_2$ of our galaxy sample data. The fitting values are summarized in \cref{tab:hod_fits}. For the gas distribution, we fit a GNFW profile against the stacking estimator, as described in \cref{sec:gas_profile,sec:halo_model,sec:fitting_stacking_estimator}. The GNFW profile parameters are reported in \cref{tab:gnfw_fits} and the fit $P_{ge}(k)$ are shown in \cref{fig:LRG_Pge_combo,fig:BGS_Pge_combo}. When available, we also compare our $P_{ge}(k)$ measurements with $P_{ge}(k)$ we convert from measured $C_{\ell}$ ($C_{\ell}^{\pi T}$ for LRG and $C_{\ell}^{\tau g}$ for \bgsbright).

We then perform $\fnl$ and $b_v$ measurements using $P_{\ell=1}^{gv}(k)$ from kSZ tomography with realistic $P_{ge}^{\rm fid}(k)$ obtained from fitting the stacking estimator. These measurements are compared with using $P_{ge}^{\rm fid}(k)$ assuming the Battaglia AGN gas profile model for gas distribution and with abundance matching HOD for galaxy distribution. This approach was previously used in two DESI $\times$ ACT kSZ $\fnl$ measurements \cite{Hotinli2025,Chaussidon26}. 

Because DESI extends outside the ACT footprint, pairs formed from galaxies outside ACT and velocities inside the overlapping region also contain $\fnl$ information. We analyze the impact of including those cross-boundary pairs in our analysis. Finally, we also include an analysis of combining $P_{gv}(k)$ and $P_{gg}(k)$ to explore sample variance cancellation.

Our conclusions include
\begin{itemize}
    \item Our $b_v$ measurements (and previous $b_v$ measurements with DESI $\times$ ACT for LRG \cite{Chaussidon26}) are consistent with the stacking estimator measurements in the same samples by \cite{Qu26,Ried25,Hadzhiyska26,Hadzhiyska2025b}.
    \item Using a realistic gas profile does not result in notable improvement in the $\fnl$ measurement. When the posterior is non-Gaussian and $\sigma(\fnl)$ is large, no improvement or a worse constraint can happen due to statistical fluctuations. We present a slope analysis in \cref{sec:bv_impact} to show why, even when the resulting filter shape changes significantly by using a more realistic profile, the $\fnl$ constraint does not materially move. Therefore, this avenue does not significantly improve $\fnl$ precision, but this also shows that the impact of a mismatched filter is small, i.e. the kSZ $\fnl$ measurement precision is not strongly affected by a mis-specification of the gas profile.
    \item Cross-boundary pairs improve $\fnl$ constraint for LRG at a mild 8\% and \bgsbrightbao at 6\%, in this realization. So adding cross-boundary pairs does not substantially help improve $\fnl$ constraints in this case. However, it is still beneficial to include in future analyses.
    \item From our $b_v$ and $P_{ge}(k)$ measurements, 
    we find BGS has lower $b_v$ than LRG,
    with LRG having $b_v\sim 0.22$ while BGS samples all have $b_v<0.2$, under the Battaglia AGN profile assumption. Therefore, for $\fnl$ measurements, the impact of feedback is more for BGS than for LRG. 
    \item \bgsbrightbao presents weaker feedback than the other two BGS samples, as shown in the $P_{ge}(k)$ measurements with less suppressed power (see \cref{fig:BGS_Pge_combo}). 
    The \bgsbrightbao sample is the higher mass fraction of the \bgsbright sample. By having a larger gravitational potential, it can have weaker feedback.
    \item We find nearly zero sample variance cancellation in LRG and BGS samples. This is in part due to strong feedback present in these samples.
\end{itemize}
We stress that the factor-of-4 degradation in S/N caused by strong feedback cannot be recovered simply by using a more optimal filter from a more realistic feedback assumption, because it does not change the reality of strong feedback, and it is not the purpose of this paper. The work in this paper explores optimizing the measurement by using a more realistic feedback assumption. While we hardly move the needle for the $\fnl$ measurement by using realistic $P_{ge}^{\rm fid}(k)$, it on the other hand shows that the $\fnl$ measurement is robust against a suboptimal gas profile assumption. The improvement to the $\fnl$ constraint can however come from including cross-boundary pairs, as we demonstrate in this work, although this channel of improvement is mild in this realization. So the two approaches presented in this paper do not alleviate the degradation of the $\fnl$ measurement caused by strong feedback, and  $\fnl$ measurement from kSZ tomography remains challenging in the current era. 

Since what hinders the measurement is generally strong feedback, one might improve the measurement by using a tracer with weaker feedback and by optimally weighting the galaxies according to their feedback properties. Effort in these directions is currently ongoing.

The success of kSZ $\fnl$ measurement hinges on realization of sample variance cancellation when combined with the galaxy auto-power spectrum. We find nearly zero sample variance cancellation in this work. While the current measurement of $\fnl$ is not competitive, with the arrival of SO data and near-future LSS survey data, such as LSST \cite{LSST} and {\it SPHEREx} \cite{Dore2014}, there will be more opportunities for kSZ tomography to produce more competitive $\fnl$ measurements.
\appendix

\section{Converting $M_{\rm vir}$ to $M_{200c}$}\label[appendix]{sec:Mvir_to_M200c}
The \texttt{AbacusSummit} halos have an unconventional halo mass definition, but those halo masses are close to virial masses. We convert these masses to $M_{200c}$ before fitting a gas profile. This is done by solving for the concentration $c_{200c}$ corresponding to $R_{200c}$ using enclosed mass and assuming the NFW profile. The scale radius $r_s$ for the NFW profile is computed as $r_s=r_{v_{\rm circ, max}}/2.1626$, i.e. dividing the radius of maximum circular-velocity, as measured in the \texttt{AbacusSummit} halo catalog in Mpc/$h$, by 2.1626. We solve for $c_{200c}$ numerically in
\begin{equation}
    \frac{M_{\rm enc}(<R_{200c})}{\frac{4}{3}\pi R_{200c}^3}=200\rho_c,
\end{equation}
where $\rho_c$ is the critical density at the redshift of interest and
\begin{equation}
\begin{aligned}
    M_{\rm enc}(<r)&=\int_0^{r} 4\pi r'^2\rho_{\rm NFW}(r')dr'\\
    &= \int_0^{r} 4\pi r'^2\   \frac{\rho_s}{\left(\frac{r'}{r_s}\right)\left(1+\frac{r'}{r_s}\right)^2}dr',
\end{aligned}
\end{equation}
where $R_{200c}=c_{200c}r_s$. $M_{\rm vir}$ and $r_{\rm vir}$ are both measured in the \texttt{Abacus} halo catalog. The $M_{\rm enc}(<r)$ expression can be simplified to be
\begin{equation}
    M_{\rm enc}(<r)=4\pi\rho_sr_s^3\left[\ln(1+c)-\frac{c}{1+c}\right],
\end{equation}
where $c=r/r_s$, the concentration in general. For the $M_{\rm vir}-r_{\rm vir}$ pair, $c=c_{\rm vir}$. The density $\rho_s$ thus can be expressed in terms of known quantities $M_{\rm vir}$ and $r_s$. Once $c_{\rm 200c}$ is solved, we can get the $M_{200c}-R_{200c}$ pair: $R_{200c}=c_{200c} r_s$ and $M_{200c}=(4\pi/3)200\rho_c R_{200c}^3$.

\section{More BGS figures}\label[appendix]{sec:BGS_plots}

\subsection{HOD fits for BGS samples}
\begin{figure*}
    \centering
    \includegraphics[width=\linewidth]{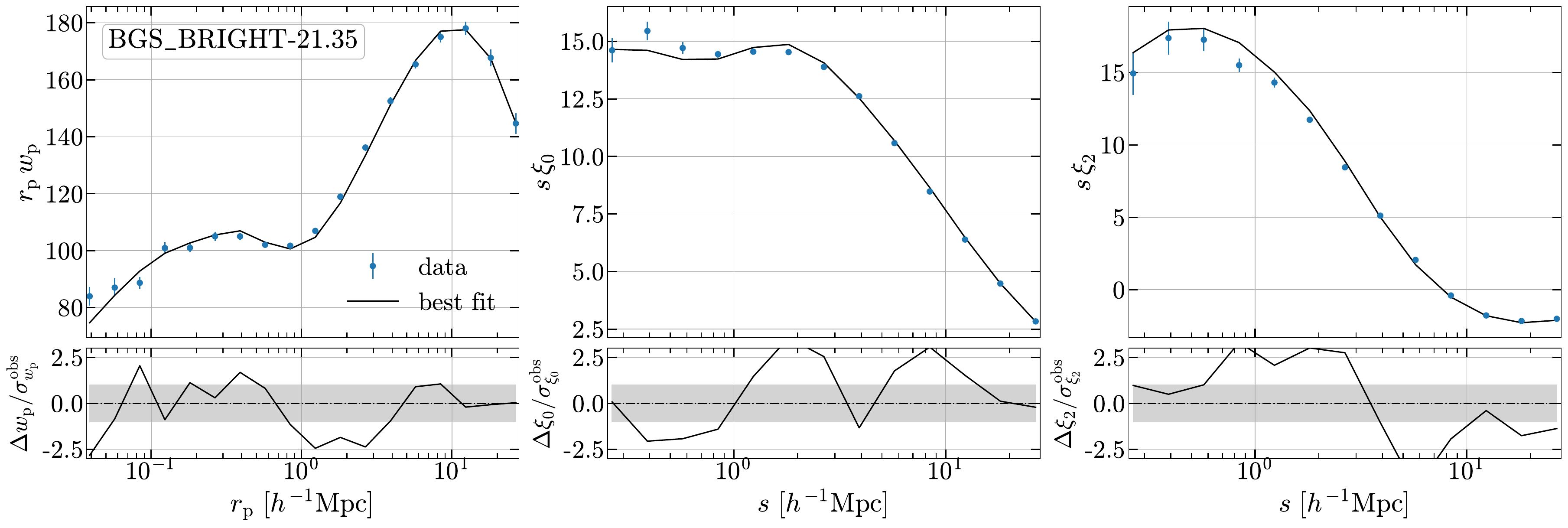}
    \includegraphics[width=\linewidth]{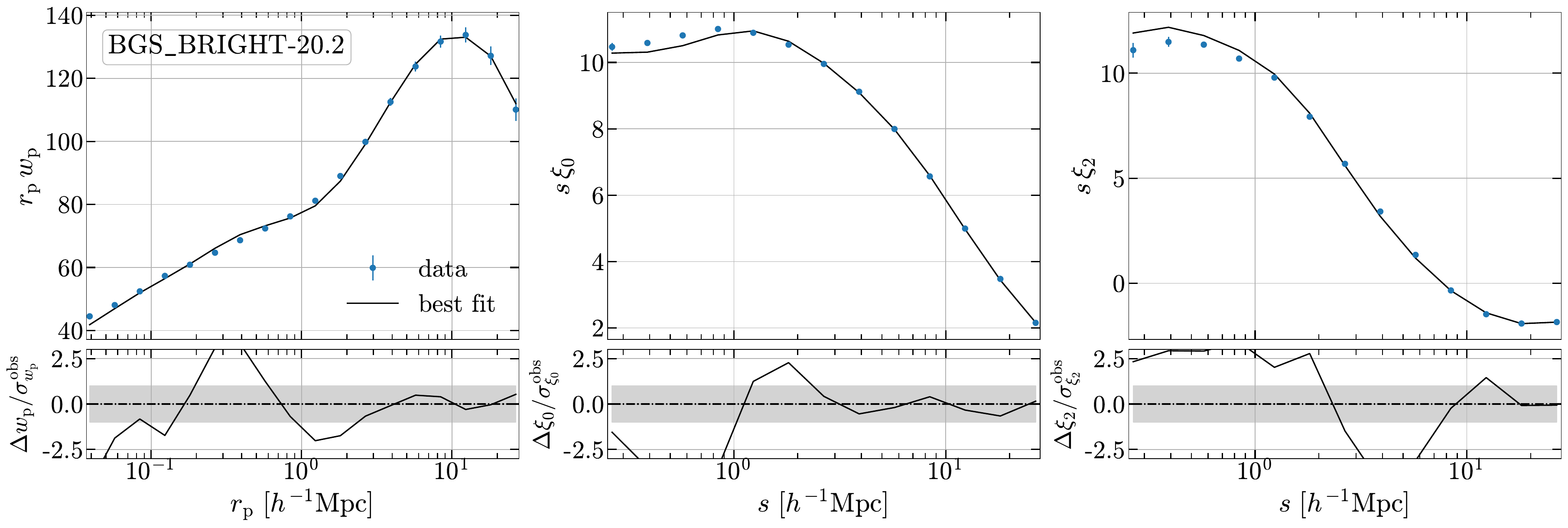}
    \includegraphics[width=\linewidth]{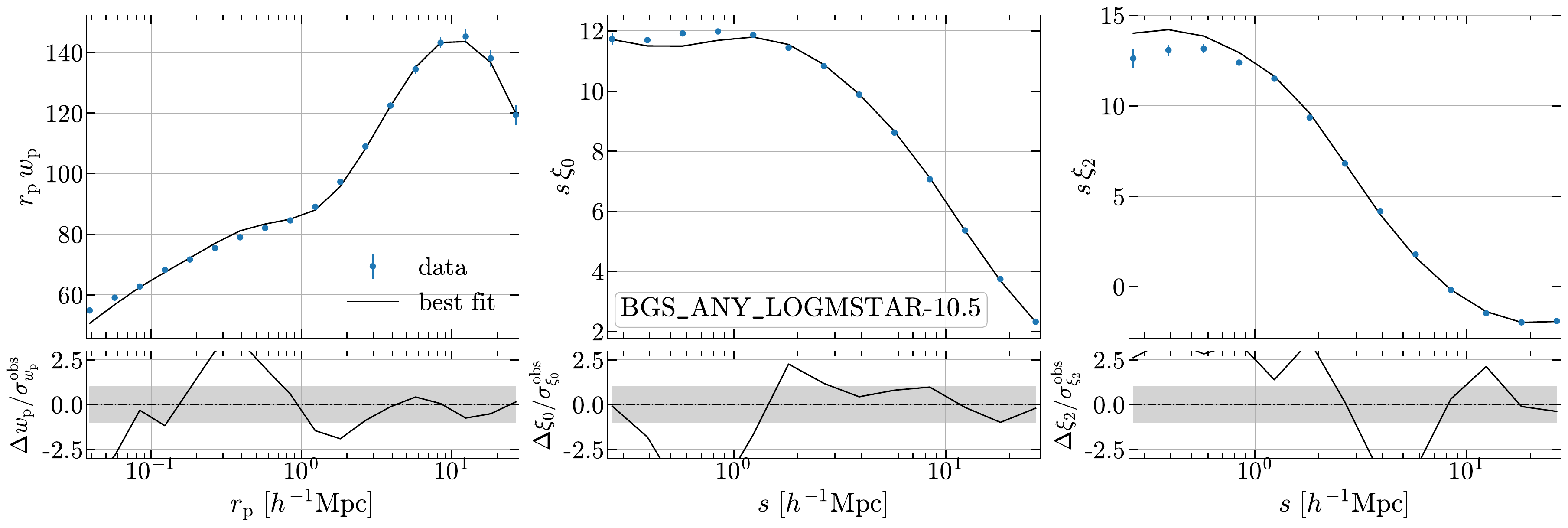}
    \caption{Best-fit projected and two-point correlation functions $w_p$, $\xi_0$ and $\xi_2$ for three BGS samples by fitting a HOD model. The upper panel shows the fitting curves for \bgsbrightbao, middle panel for \bgsbright, and the lower panel for \bgslogmstar. The blue data points are DESI DR2 data for each BGS sample.  }
    \label{fig:BGS_HOD_best_fit}
\end{figure*}

\label[appendix]{appx:BGS_HOD_fits}
We show in \cref{fig:BGS_HOD_best_fit} HOD fits for the three BGS samples. The best-fit parameters are summarized in \cref{tab:hod_fits} in the main text. The features are qualitatively the same as the LRG fitting results.

\subsection{$P_{gv}$ for BGS samples}\label[appendix]{appx:BGS_Pgv}

\begin{figure*}
    \centering
    \includegraphics[width=\linewidth]{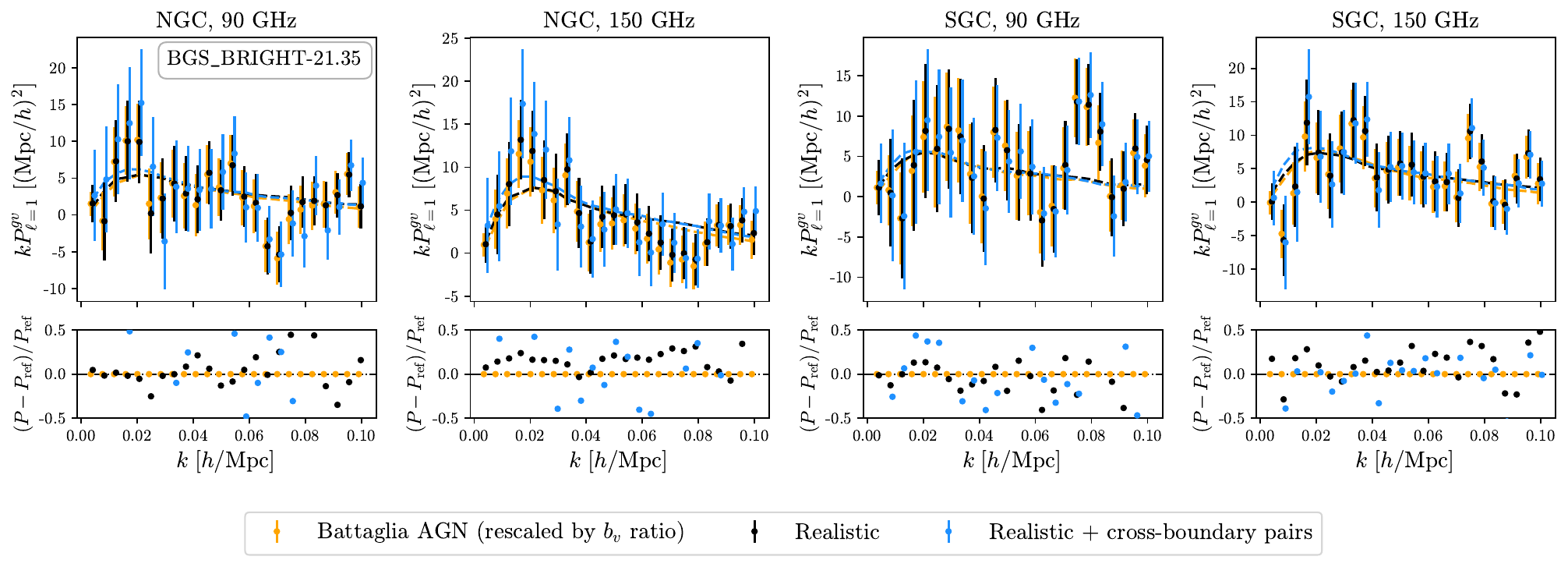}
    \includegraphics[width=\linewidth]{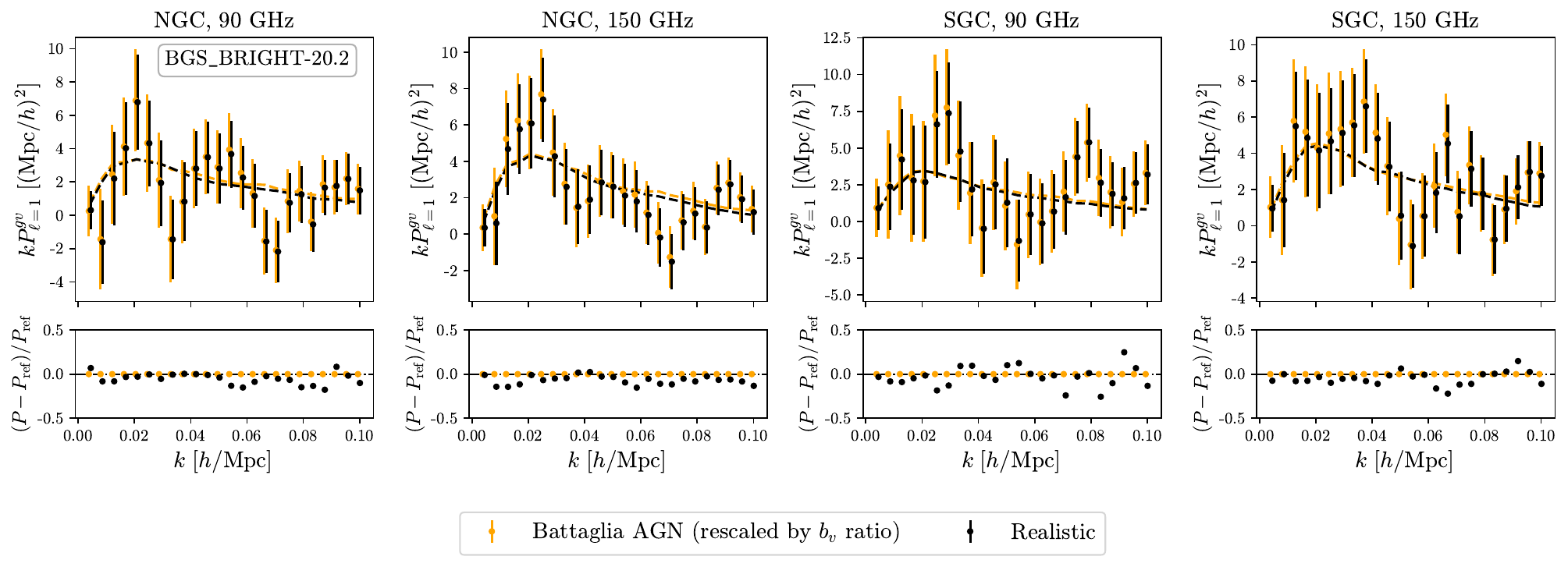}
    \includegraphics[width=\linewidth]{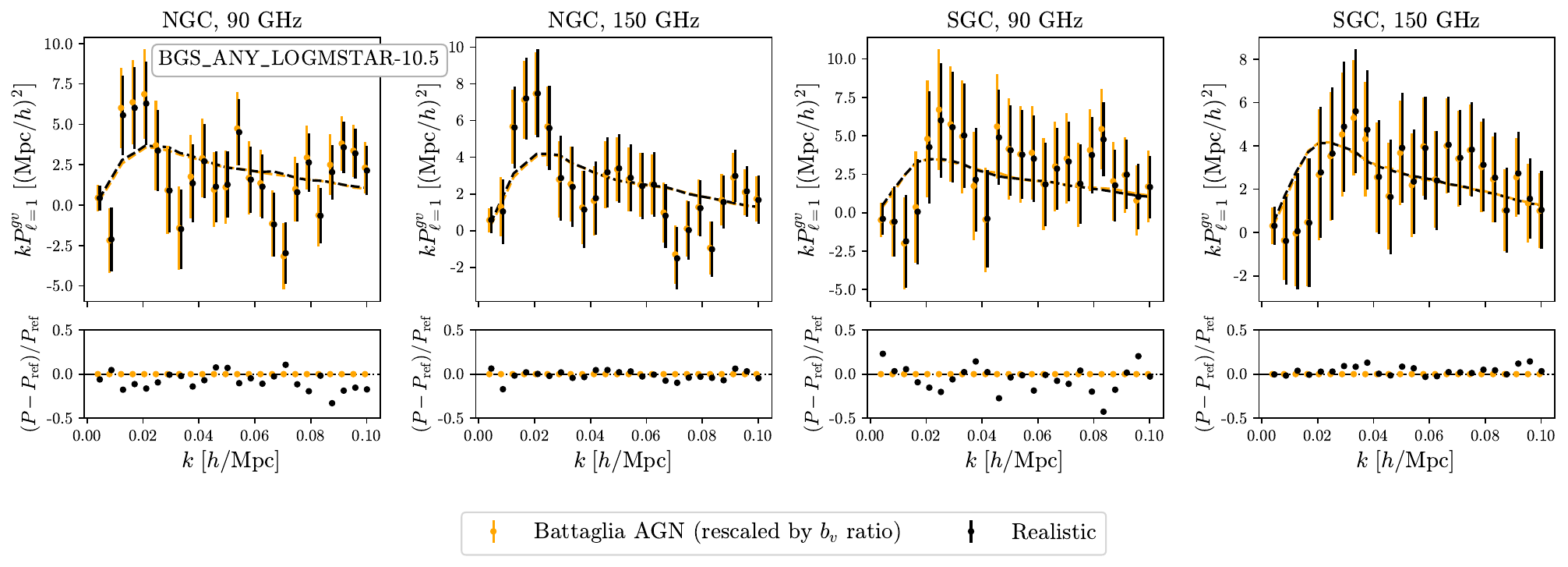}
    \caption{Measured $P^{gv}_{\ell=1}(k)$ for the three BGS samples (\bgsbrightbao in the upper panel, \bgsbright in the middle, and \bgslogmstar in the lower panel) for NGC, SGC and in 90 GHz and 150 GHz channels for the Battaglia AGN case (rescaled by the $b_v$ ratio) in orange, the realistic case in black, and the (realistic + cross-boundary pairs) case in blue (only for \bgsbrightbao). The Battaglia AGN and realistic cases are very close, but the (realistic + cross-boundary pairs) case shows visible differences, which leads to a slight improvement in $\fnl$ constraint in \bgsbrightbao. }
    \label{fig:BGS_Pgv}
\end{figure*}

We show in \cref{fig:BGS_Pgv} $P_{gv}(k)$ measurements for the three BGS samples, for the three cases: Battaglia AGN, realistic, and (realistic + cross-boundary pairs) (only for \bgsbrightbao). In \bgsbrightbao, Battaglia AGN and realistic cases are close, but (realistic + cross-boundary pairs) shows more visible differences from the other two cases. These differences result in the $\sim6\%$ improvement when including cross-boundary pairs over the realistic case, as discussed in \cref{sec:fnl_measurements}. 

\subsection{$\fnl$ and $b_v$ measurements for \bgsbright and \bgslogmstar}
\begin{figure*}
    \centering
    \includegraphics[width=0.9\linewidth]{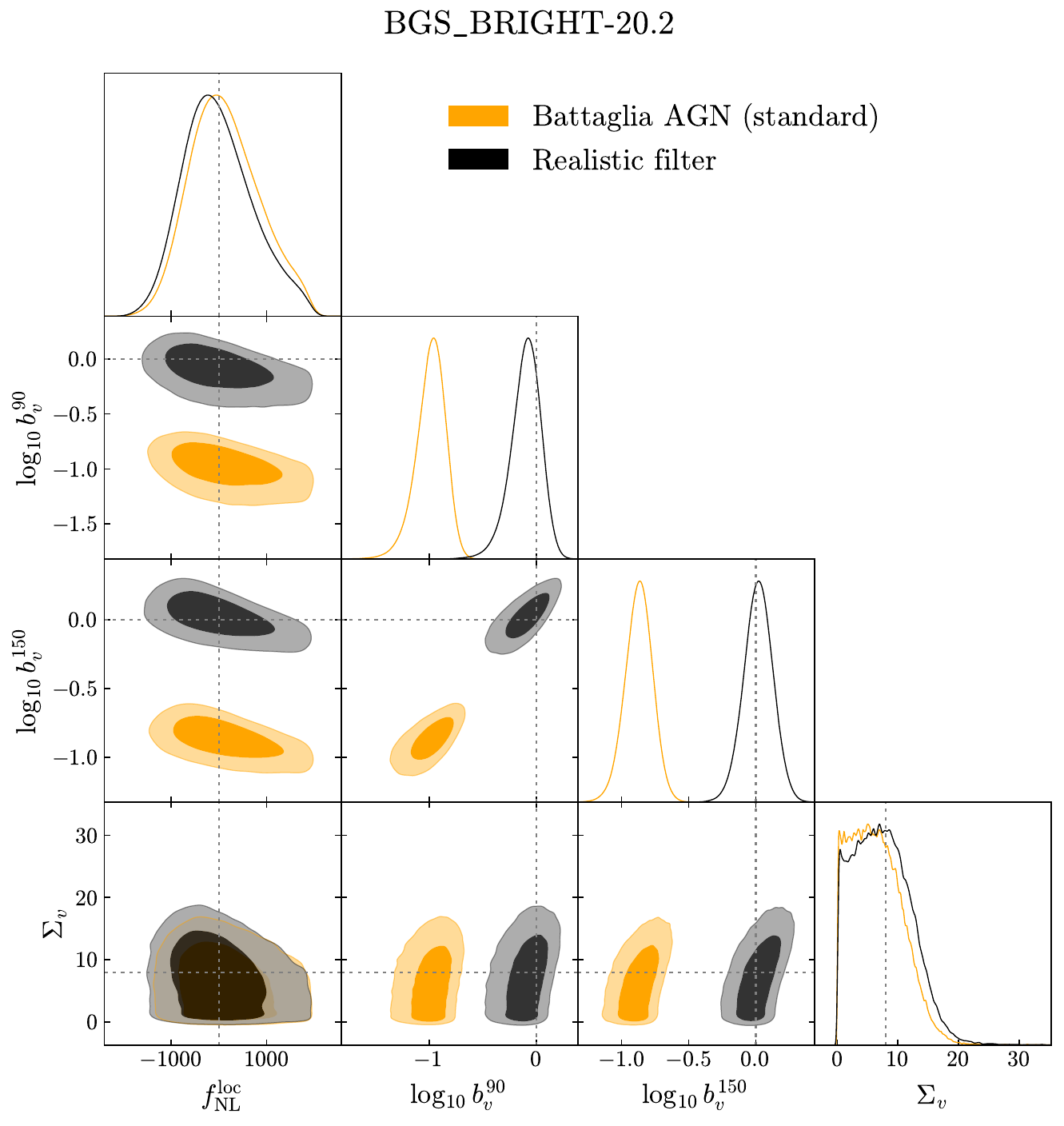}
    \caption{$\fnl$ and $b_v$ constraints from MCMC for the \bgsbright sample, with a filter using the standard Battaglia AGN profile (orange) and a realistic filter, which comes from fitting a gas profile to the stacking estimator measurement and fitting HOD to real DESI data clustering (black). The two profile cases give comparable $\fnl$ constraints. $\fnl$ is less constrained for this BGS sample, mainly because the galaxy bias $b_1$ value is lower.}
    \label{fig:BGS-20.2_fNL_contour}
\end{figure*}

\begin{figure*}
    \centering
    \includegraphics[width=0.9\linewidth]{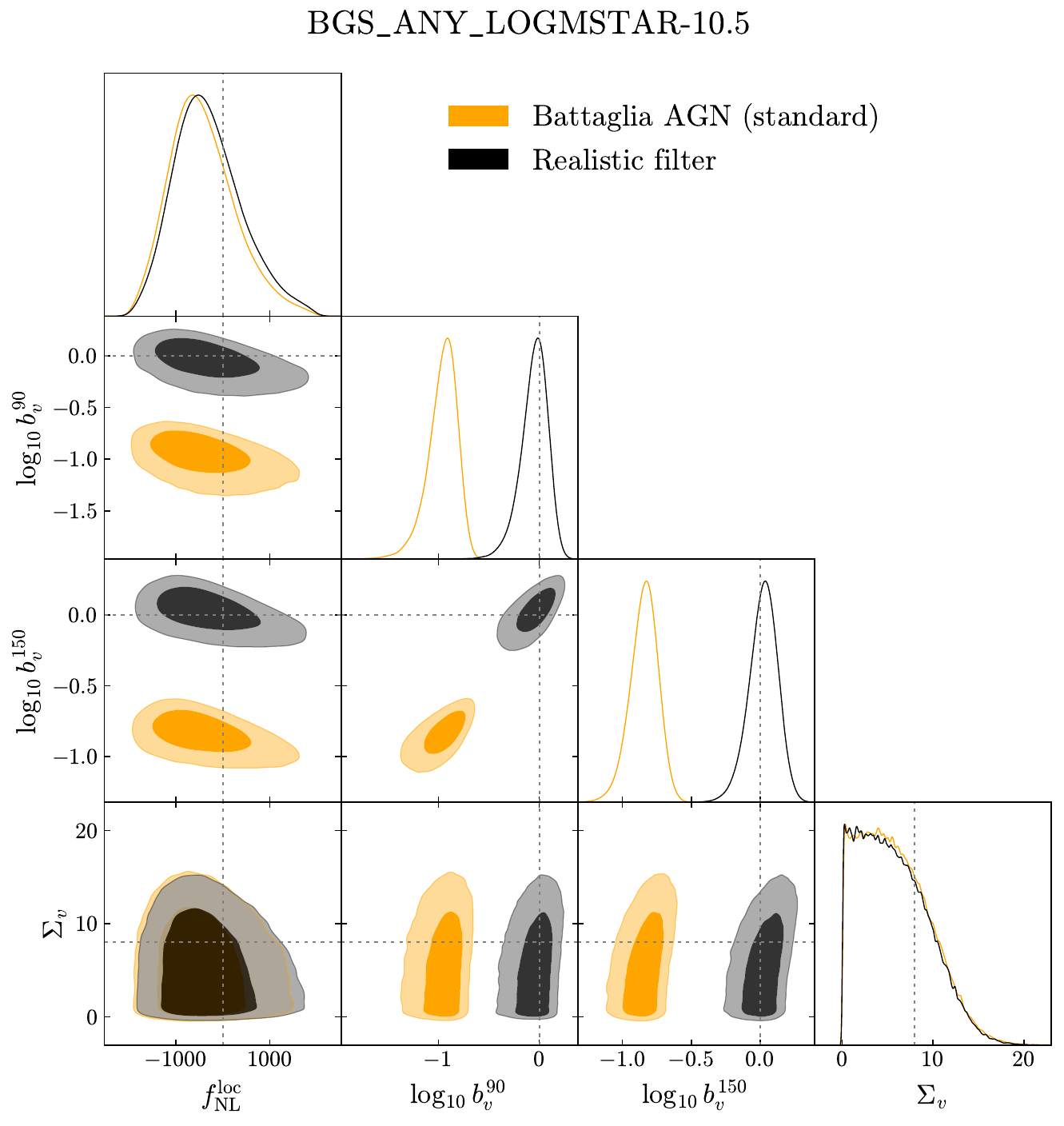}
    \caption{$\fnl$ and $b_v$ constraints from MCMC for the \bgslogmstar sample, with a filter using the standard Battaglia AGN profile (orange) and a realistic filter, which comes from fitting a gas profile to the stacking estimator measurement and fitting HOD to real DESI data clustering (black). Similar to \bgsbright, the two profile cases give comparable $\fnl$ constraints. $\fnl$ is also less constrained for this BGS sample, mainly because the $b_1$ value is lower.}
    \label{fig:BGS-logmstar_fNL_contour}
\end{figure*}

\label[appendix]{appx:two_bgs_contours}
We show the $\fnl$ and $b_v$ measurements in \bgsbright and \bgslogmstar in \cref{fig:BGS-20.2_fNL_contour,fig:BGS-logmstar_fNL_contour}. The parameter values are listed in \cref{tab:bgs_ksz_fnl}. These two samples are less constraining than \bgsbrightbao mainly because they have lower $b_1$ values. The $\fnl$ constraints in the Battaglia AGN and in the realistic case are comparable in these two cases.

\section{Battaglia AGN profile and the HOD model in \texttt{hmvec}}\label[appendix]{appx:hmvec}
The Battaglia AGN profile was tuned to match galaxy clusters with hydrodynamical simulations. The profile is fit to a generalized NFW profile, but each parameter itself has a mass and redshift scaling. Specifically, the Battaglia AGN profile is fit to\footnote{Note that the original expression, Eq. (A1) in \cite{Battaglia16}, has $-\gamma$ in the rightmost exponent. It should be $+\gamma$. The \texttt{hmvec} code together with the original forecast paper \cite{Smith2018} both use $+\gamma$. } 
\begin{equation}
    \bar{\rho}_{\rm fit}=\rho_0(x/x_c)^{\gamma}[1+(x/x_{c})^{\alpha}]^{-\left(\frac{\beta+\gamma}{\alpha}\right)},
\end{equation}
where $x=r/R_{\Delta}$ in general and we use $R_{\Delta}=R_{200c}$, the core scale $x_c$ is fixed to be $x_c=0.5$\footnote{Note that Eq.\ (B14) in Ref.~\cite{Smith2018} has $\frac{r}{2R_{200}}$. It should be $\frac{r}{0.5R_{200}}$.}, and $\gamma$ is fixed to be $\gamma=-0.2$. Each of $\rho_0$, $\alpha$, and $\beta$ is fit to 
\begin{equation}
    A=A_{0}^{x}\left(\frac{M_{\Delta}}{10^{14}M_{\odot}}\right)^{\alpha_{m}^{x}}(1+z)^{\alpha_z^{x}},
\end{equation}
where we use $M_{\Delta}=M_{200c}$. The superscript $x$ is for each of the parameters $\rho_0$, $\alpha$, and $\beta$. The AGN model fitting results are $\{A_0^{\rho_0},\alpha_m^{\rho_0},\alpha_z^{\rho_0}\}=\{4000,0.29,-0.66\}$, $\{A_0^{\alpha},\alpha_m^{\alpha},\alpha_z^{\alpha}\}=\{0.88,-0.03,0.19\}$, and $\{A_0^{\beta},\alpha_m^{\beta},\alpha_z^{\beta}\}=\{3.83,0.04,-0.025\}$. We note that these profile parameters are not directly comparable to the GNFW profile we fit in this work. We do not fit the amplitude parameter; we normalize the Fourier space profile, and the amplitude reflects in the $M_{\rm gas}$ parameter in the halo model. We do not use a fixed core scale, we fit $\gamma$ as well, and we use $h$ units.

For the distribution of galaxies, the \texttt{hmvec} procedure also adopts the HOD framework, but that HOD model is not tuned to match real galaxy sample clustering. It has a fixed set of HOD parameters with a stellar-mass threshold following the stellar-halo mass relation by \cite{Behroozi10}. Unlike in this work, where we tune the number of centrals, \texttt{hmvec} uses a fixed stellar-halo mass relation \cite{Leauthaud12,Behroozi10} with a scatter $\sigma_{\log_{10} M_{*}}$ and a threshold $M_{*,\rm threshold}$. The number of satellites is also obtained given the threshold. The number of centrals and satellites are
\begin{equation}
    \langle N_{\rm cent,hmvec}\rangle=\frac{1}{2}{\rm erfc} \left[\frac{\log_{10}M_{*,\rm threshold}-\log_{10}M_{*}(M)}{\sqrt{2}\sigma_{\log M_{*}}}\right],
\end{equation}
\begin{equation}
    \langle N_{\rm sat,hmvec}\rangle=\left(\frac{M}{M_{\rm sat}}\right)^{\alpha_{\rm sat}}\exp\left(-\frac{M_{\rm cut,hmvec}}{M}\right) \langle N_{\rm cent, hmvec}\rangle.
\end{equation}
Here $\alpha_{\rm sat}$, $M_{\rm sat}$ and $M_{\rm cut,hmvec}$ values are chosen following a model by \cite{Leauthaud11,Leauthaud12} and are dependent on $M_{*,\rm threshold}$. Note that $M_{\rm cut,hmvec}$ is a different quantity than $M_{\rm cut}$ in the HOD model we use for the realistic case.
The threshold can be solved given the number density of a galaxy sample. \texttt{Hmvec} takes an approximate number density for the galaxy sample and solves for the stellar-mass threshold so the model reproduces that number density via
\begin{equation}
    \bar{n}_{\rm g}=\int dM \frac{dn}{dM}[N_{\rm cent,hmvec}(M)+N_{\rm sat,hmvec}(M)],
\end{equation}
where $dn/dM$ is the halo mass function, and the Sheth-Tormen version \cite{Sheth99} is used.

\section{Combining $P_{gv}$ and $P_{gg}$}\label[appendix]{appx:Pgg_Pgv}

In this section, we examine sample variance cancellation \cite{Seljak09} in LRG and BGS by combining $P_{gv}(k)$ and $P_{gg}(k)$ constraints. We use the same $k$ range for $P_{gv}$ and $P_{gg}$ to test sample variance cancellation specifically, because it requires measurements of the same $k$ modes, but in real analysis, it is not necessary to cut $P_{gv}$ to the same $k$ range as in $P_{gg}$, which prevents the use of lower noise modes. In real analysis, one should use the full range of $P_{gv}$ to combine with $P_{gg}$, and sample variance cancellation will happen automatically where it can. For the same reason, we do not include cross-boundary pairs, even though (realistic + cross-boundary pairs) gives better $P_{gv}$ measurements. For $P_{gg}$, the measurements are also only in the ACT DESI overlap region.

\subsection{LRG}
LRG is one of the tracers used in DESI PNG Key Project \cite{PNG_KP}, which uses power spectra of DESI tracers to constrain $\fnl$. A specific $k$ range is determined for LRG $P_{gg}$, $0.006<k<0.080\ h/$Mpc, by the Key Project \cite{Chen26_imsys,PNG_KP}, considering imaging systematics and is extensively analyzed with a large number of unblinding tests. We use the same $k$ range here as in the Key Project for combining $P_{gv}$ and $P_{gg}$, except that we use a different $k$ bin width than the Key Project. We use $\Delta k =0.002\ h$/Mpc for $k<0.015\ h$/Mpc and 0.004 $h$/Mpc for $k>0.015\ h$/Mpc for both $P_{gg}$ and $P_{gv}$ in this analysis. So the $P_{gv}$ used in this analysis has a narrower $k$ range than presented earlier ($0.002<k<0.102\ h$/Mpc) and consequently worse constraints.

We find that there is no improvement over $P_{gg}$ alone, which we obtain $\sigma(\fnl)\sim 19.0$, by combining $P_{gg}$ and $P_{gv}$, for which we obtain $\sigma(\fnl)\sim 19.5$. Independent combination would result in $\sigma(\fnl)\sim 18.6$. 
The joint fit in this case fluctuates high.
So there is little sample variance cancellation.

\subsection{BGS}
For BGS, we focus on the \bgsbrightbao sample, since this is the most constraining one out of the 3 BGS samples we study. We use the realistic case $P_{gv}$ for this analysis but refit in the same $k$ range for $P_{gg}$. We use the $k$ range $0.008<k<0.096\ h$/Mpc (instead of $0.004<k<0.100\ h$/Mpc used earlier). Although there has not been a dedicated study on $k_{\rm min}$ for BGS, $k_{\rm min}=0.008\ h$/Mpc should still be a conservative choice. We use $k$-bin width equal to 0.004 $h$/Mpc for both $P_{gg}$ and $P_{gv}$.

In this case, we also do not obtain improvement by joint fit, which gives $\sigma(\fnl)\sim 159$, comparing to $\sigma(\fnl)\sim 153$ by $P_{gg}$ alone. The joint fit also fluctuates high here.
Given that BGS has the highest number density out of all DESI tracers, it is initially not obvious that BGS would not achieve strong sample variance cancellation. However, as shown in this paper, BGS samples also demonstrate strong feedback. The degraded $\fnl$ constraint from $P_{gv}$ is partly why sample variance cancellation is barely realized in BGS.

We stress that here we focus on testing sample variance cancellation, so we restrict to the DESI and ACT overlap region for $P_{gv}$ and $P_{gg}$, so that we have measurements of the same modes. At present, the measurements are still noise-dominated, so combining $P_{gv}$, including cross-boundary pairs, with $P_{gg}$ would yield better $\fnl$ results. When we are in the sample variance-dominated era, then the combination would focus on the overlap region. In practice, it is better to do the combination including cross-boundary pairs, regardless of whether we are noise-dominated or sample variance dominated. The overlap region will have available sample variance cancellation, however strong one can achieve, and the cross-boundary pairs still add more information. By the same token, lower $k$ bins for $P_{gv}$, where reconstruction noise is lower, should be included in the combination regardless.

\section{Bias in the stacking estimator measurement caused by biased velocity reconstruction} \label[appendix]{appx:velocity_slope}
We show below a derivation of how, when the bias of galaxy field reconstructed velocity is dependent on galaxy type, that velocity reconstruction leads to a biased stacking estimator measurement and consequently a biased $b_v$ measurement.

For galaxy field reconstructed velocity $v_{\rm rec,i}$ and true velocity $v_{\rm true,i}$, the stacking estimator can be written as

\begin{equation}
  \big\langle v_{{\rm rec},i}\, \Delta T_{{\rm kSZ},i}(R) \big\rangle
  \;\sim\;
  \big\langle v_{{\rm rec},i}\, \tau_i(R)\, v_{{\rm true},i} \big\rangle. 
\end{equation}
This is a $\langle Tgg\rangle$ estimator (one $g$ from $v_{\rm rec,i}$, the other $g$ from the galaxy-weighted average), so it works for both the stacking estimator and $b_v$.

Let us model $v_{\rm rec}$ as
\begin{equation}
  v_{{\rm rec},i} \;=\; \Ups\, v_{{\rm true},i} \;+\; {\rm noise},
\end{equation}
and model the $v_{\rm rec}$ vs $v_{\rm true}$ slope as 
\begin{equation}
\Ups = \bar{\Ups} + \delta\Ups.
\end{equation}
Then
\begin{equation}
\begin{aligned}
    \big\langle v_{{\rm rec},i} \tau_i(R) v_{{\rm true},i} \big\rangle &= \bar{\Ups}\big\langle v_{{\rm true},i}^{2} \tau_i(R) \big\rangle+\big\langle v_{{\rm true},i}^{2} \delta\Ups \tau_i(R) \big\rangle\\
  &= \big\langle v_{\rm true,i}^2 \big\rangle\left[\bar{\Ups}\big\langle \tau_i(R) \big\rangle + \big\langle\delta\Ups \tau_i(R) \big\rangle\right]\\
  &=\big\langle v_{\rm true,i}^2 \big\rangle \bar{\Ups}\big\langle \tau_i(R) \big\rangle \left[1+\frac{\langle\delta \Ups \tau_i(R)\rangle}{\bar{\Ups}\bar{\tau}(R)}\right].
\end{aligned}  
\end{equation}
The numerator in the square brackets can be written as $\langle\delta \Ups \tau_i(R)\rangle=\langle\delta \Ups (\tau_i(R)-\bar{\tau}(R))\rangle +\bar{\tau}(R)\langle\delta \Ups\rangle$. By construction $\langle\delta \Ups\rangle=0$. So $\langle\delta \Ups \tau_i(R)\rangle=\langle\delta \Ups \delta\tau(R)\rangle$. Then the fraction in the above expression can be written as
\begin{equation}
    \frac{\langle\delta \Ups \delta\tau(R)\rangle}{\bar{\Ups}\bar{\tau}(R)}=\big\langle \frac{\delta \Ups}{\bar{\Ups}} \frac{\delta\tau(R)}{\bar{\tau}(R)} \big\rangle = \mathrm{Cov}\!\left[
    \frac{\delta\Ups}{\bar{\Ups}},\, \frac{\delta\tau(R)}{\bar{\tau}(R)}
  \right].
\end{equation}
The last step holds when at least one factor has zero mean, and we have $\langle\delta \Ups\rangle=0$. 

Then we arrive at
\begin{widetext}
\begin{equation}
    \big\langle v_{{\rm rec},i}\, \Delta T_{{\rm kSZ},i}(R) \big\rangle\sim \big\langle v_{\rm true,i}^2 \big\rangle \bar{\Ups}\big\langle \tau_i(R) \big\rangle \left\{1+\mathrm{Cov}\!\left[
    \frac{\delta\Ups}{\bar{\Ups}},\, \frac{\delta\tau(R)}{\bar{\tau}(R)}
  \right]\right\}.
\end{equation}
\end{widetext}
Depending on the sign of the covariance,
\begin{itemize}
\item If $\mathrm{Cov}\!\left[\dfrac{\delta\Ups}{\bar{\Ups}},\,
      \dfrac{\delta\tau(R)}{\bar{\tau}(R)}\right] > 0$
      (steeper slope for galaxies with more gas):
      \[
        \text{signal}\uparrow
        \quad\Longrightarrow\quad
        \text{overestimate the stacking estimator and } b_v .
      \]
\item If $\mathrm{Cov}\!\left[\dfrac{\delta\Ups}{\bar{\Ups}},\,
      \dfrac{\delta\tau(R)}{\bar{\tau}(R)}\right] < 0$
      (shallower slope for galaxies with more gas):
      \[
        \text{signal}\downarrow
        \quad\Longrightarrow\quad
        \text{underestimate the stacking estimator and } b_v .
      \]
\end{itemize}
So if the slope is correlated with galaxy types, then the stacking estimator measurement will be biased.
\section*{Data availability}
The DESI data used in this analysis will be made public along with the DESI Data Release 2 (details in \url{https://data.desi.lbl.gov/doc/releases/}).

\begin{acknowledgements}
    XC is grateful for many illuminating discussions with Chris Hirata. XC would also like to thank Antón Baleato Lizancos and Alex Krolewski for serving as internal reviewers and providing useful feedback. Additionally, XC would like to thank Kendrick Smith, Matt Johnson, Peter Taylor, Nihar Dalal, Alex Krolewski, Alex Laguë, Gerrit Farren, Blake Sherwin, Fiona McCarthy, Uroš Seljak, Daniel Gruen, Julia Stadler, Nick Battaglia, Neal Dalal, Frank Qu, David Weinberg, Charuhas Shiveshwarkar for helpful conversations over the period of this work.  XC is supported by the U.S. Department of Energy and a CCAPP Fellowship.

    This material is based upon work supported by the U.S. Department of Energy (DOE), Office of Science, Office of High-Energy Physics, under Contract No. DE–AC02–05CH11231, and by the National Energy Research Scientific Computing Center, a DOE Office of Science User Facility under the same contract. Additional support for DESI was provided by the U.S. National Science Foundation (NSF), Division of Astronomical Sciences under Contract No. AST-0950945 to the NSF’s National Optical-Infrared Astronomy Research Laboratory; the Science and Technology Facilities Council of the United Kingdom; the Gordon and Betty Moore Foundation; the Heising-Simons Foundation; the French Alternative Energies and Atomic Energy Commission (CEA); the National Council of Humanities, Science and Technology of Mexico (CONAHCYT); the Ministry of Science, Innovation and Universities of Spain (MICIU/AEI/10.13039/501100011033), and by the DESI Member Institutions: \url{https://www.desi.lbl.gov/collaborating-institutions}. Any opinions, findings, and conclusions or recommendations expressed in this material are those of the author(s) and do not necessarily reflect the views of the U. S. National Science Foundation, the U. S. Department of Energy, or any of the listed funding agencies.

    The authors are honored to be permitted to conduct scientific research on I'oligam Du'ag (Kitt Peak), a mountain with particular significance to the Tohono O’odham Nation.
\end{acknowledgements}

\bibliographystyle{bibli_style}
\bibliography{bibli}

\end{document}